\documentclass[english,a4paper,reqno]{amsart}

\usepackage{fullpage}
\usepackage[T1]{fontenc}
\usepackage{inputenc}
\usepackage[hypertexnames=false]{hyperref}

\usepackage{amsmath,amsthm,amssymb,mathtools}
\usepackage{dsfont}
\usepackage{cancel}

\usepackage{braket}
\usepackage{comment}
\usepackage{appendix}

\makeatletter

\allowdisplaybreaks
\numberwithin{equation}{section}
\numberwithin{figure}{section}

\theoremstyle{plain} 
\newtheorem{theorem}{Theorem}[section]
\newtheorem*{theorem*}{Theorem}
\newtheorem{lemma}[theorem]{Lemma}
\newtheorem*{lemma*}{Lemma}
\newtheorem{corollary}[theorem]{Corollary}
\newtheorem*{corollary*}{Corollary}
\newtheorem{proposition}[theorem]{Proposition}
\newtheorem*{proposition*}{Proposition}

\newtheorem*{conjecture*}{Conjecture}

\theoremstyle{remark}

\newtheorem{remark}[theorem]{Remark}
\newtheorem*{remark*}{Remark}

\newtheorem*{remarks*}{Remarks}

\theoremstyle{definition} 

\newtheorem*{definition*}{Definition}

\newtheorem*{example*}{Example}

\newtheorem*{assumption*}{Assumption}

\DeclareMathOperator{\tr}{tr}

\DeclareMathOperator{\HS}{HS}
\DeclareMathOperator{\op}{op}

\def\nn{\nonumber}

\def\bA{\mathbb{A}}

\def\bR{\mathbb{R}}

\def\bZ{\mathbb{Z}}

\def\cA{\mathcal{A}}

\def\cC{\mathcal{C}}

\def\cE{\mathcal{E}}
\def\cF{\mathcal{F}}

\def\cH{\mathcal{H}}

\def\cK{\mathcal{K}}

\def\cN{\mathcal{N}}

\def\cW{\mathcal{W}}

\newcommand{\e}{\mathrm{e}}
\newcommand{\ii}{\mathrm{i}}

\newcommand{\dx}{\mathrm{d}x}
\newcommand{\dy}{\mathrm{d}y}
\newcommand{\dz}{\mathrm{d}z}
\newcommand{\dw}{\mathrm{d}w}

\newcommand{\dd}{\mathrm{d}}

\newcommand{\hc}{\mathrm{h.c.}}

\newcommand{\bfA}{\mathbf{A}}

\usepackage{graphicx,amssymb}

\newcommand{\ren}{\mathrm{ren}}
\newcommand{\CS}{Cauchy--Schwarz inequality}

\renewcommand{\paragraph}{\vspace{1em}\noindent\textbf}

\usepackage[dvipsnames]{xcolor}

\makeatother

\title{
Gross--Pitaevskii dynamics for almost-bosonic anyons
}

\author[1]{Jinyeop Lee}
\address[J. Lee]{Department of Applied Mathematics, Kyung Hee University,
1732 Deogyeong-daero, Yongin-si, Gyeonggi-do, Republic of Korea}
\email{\href{mailto:jinyeop.lee@khu.ac.kr}{jinyeop.lee@khu.ac.kr}}

\author[2]{Arnaud Triay}
\address[A. Triay]{Department of Mathematics, LMU Munich, Theresienstra{\ss}e 39, 80333 Munich, Germany.}
\email{\href{mailto:triay@math.lmu.de}{triay@math.lmu.de}}

\begin{document}

\begin{abstract}
	We derive the effective dynamics of almost-bosonic extended anyons in the Gross--Pitaevskii regime, i.e., the statistical parameter $\alpha_N=\beta/N$ and the radius $R_N=\e^{-\kappa N}$ for some $\kappa>0$ and fixed $\beta\in\bR$. Although the microscopic interaction is purely magnetic, the limiting dynamics is governed by the Chern--Simons--Schrödinger equation with an additional repulsive cubic nonlinearity with a coefficient $4\pi\beta\tanh(\beta\kappa)$ which is determined by a two-body scattering problem. For initially condensed states whose energy per particle converges to the effective energy, we prove propagation of complete condensation along this equation. The convergence of the one-particle reduced density matrices holds in trace norm, uniformly on bounded time intervals. As a consequence, we also obtain the same convergence from product initial states. 
\end{abstract}

\subjclass[2020]{81V27, 81V70, 35Q55}

\maketitle

\section{Introduction}

\hspace{5em}

Anyons are two-dimensional quantum particles whose exchange statistics is characterized by representations of the braid group \cite{Streater-70,Goldin-81,LeiMyr-77,Wilczek-82,Wilczek-82bis}. The idea that quantization may allow for more general particle statistics has even earlier roots, we refer to \cite{Lundholm-23} for a review. Mathematically, constructing a self-adjoint  Hamiltonian for anyonic systems is already non-trivial \cite{BakCanMulSun-93,DelFigTet-97,KorLanSch-99,CorOdD-18,CorFer-21}. In the abelian case, a convenient realization is given by the magnetic gauge representation where a magnetic flux is attached to each particle and the wave function is taken to be bosonic or fermionic. For large systems, stability and exclusion effects, including Lieb-Thirring and Hardy inequalities, have been investigated in \cite{LunSol-13,LunSol-14,LarLun-18,LunSei-18,GirRou-23}. Ground state properties and their effective descriptions have also received considerable attention \cite{LunRou-15,Lundholm-17,CorLunRou-17,LunSei-18,Gir-20,GirRou-21,RouYan-23,RouYan-24,AliDouGir-25,LevLunRou-26,Vis-26b}. Rigorous results on the many-body dynamics remain much scarcer. To our knowledge, the only previous derivation of an effective evolution equation for almost-bosonic anyon gas is \cite{GirLee-24}, where the authors derive the Chern--Simons--Schr\"odinger equation (CSS) for extended anyons. The Chern–Simons–Schrödinger model was introduced by Jackiw and Pi as a nonrelativistic field theory of point-like anyons \cite{JP1990PRD,JP1990PRL}. In the regime consider in \cite{GirLee-24}, the magnetic flux attached to each particle is smeared over a disc whose radius tends to zero only logarithmically with the particle number.

In this article, we also study the dynamics of an extended anyon gas in the almost bosonic setting, however in the more singular case where flux radius shrinks exponentially with the particle number. In this regime, the magnetic interaction produces a local repulsive term in the effective Chern--Simons--Schr\"odinger equation. We show that its coefficient is determined bu short-range pair scattering. In particular, we give a dynamical justification of the energy functional derived by Atei, Lundholm and Girardot \cite{AliDouGir-25} as an upper bound for the ground state energy.

\subsection{The model}

We consider a many-body evolution satisfies
\begin{equation}\label{eq:manybodySch}
	\ii\partial_t\Psi_N=H_N\Psi_N,
\end{equation}
where the Hamiltonian, acting on $(L^2(\bR^{2}))^{\otimes_{\mathrm{sym}}N}$, is given by
\begin{equation}\label{eq:def_HN}
	H_N=\sum_{j=1}^N\big(-\ii\nabla_{x_j}+\alpha\bA_j\big)^2,\qquad \bA_j=\sum_{k\ne j}\nabla^\perp w_R(x_j-x_k),
\end{equation}
with $\nabla^\perp w_R(x)=\frac{x^\perp}{|x|_R^2}$ where $|x|_R:=\max\{|x|,R\}$ and $x^\perp=(-x_2,x_1)$. 

We consider the almost-bosonic regime with for extended anyons where the extension parameter is exponentially small in the particle number,
\[
\alpha=\frac{\beta}{N},\qquad R=\e^{-\kappa N},
\]
for $\beta\in\bR$, $\kappa>0$. When a trapping potential is added to $H_N$, it is expected that low energy states exhibit Bose-Einstein condensation, that is, all but a negligible fraction of the particles are in the same one-body mode $\varphi\in L^2(\bR^2)$, as proven in \cite{Gir-20,LunRou-15,Vis-26b} for sub-exponential regimes. In such a setting, it is natural to expect the average field approximation to hold, namely each particle see the average field generated by the rest of the particles 
\begin{align} \label{eq:av_fi}
	\alpha \sum_{\substack{j = 1}}^N\nabla^\perp w_R(x-x_j) \simeq  \beta \bfA [|\varphi|^2](x)
\end{align}
where $\bfA[\rho] = (x^\perp |x|^{-2} )\ast \rho$.
In \cite{GirLee-24}, where the authors considered the extension of the anyons decays logarithmically in $N$, this approximation captures fully the leading order of the dynamics. Here, the effect of the exponential scaling can be seen in the diagonal term when expanding the squares in \eqref{eq:def_HN}. One finds that the expansion contains the two-body term
\begin{align}
	\label{eq:intro:two_body}
	\alpha^2\sum_{j\ne k}|\nabla^\perp w_R(x_j-x_k)|^2.
\end{align}
This interaction contains a singular core, indeed, for $0<R<1$, one finds
\[
\int_{|x|\le1}|\nabla^\perp w_R(x)|^2\,\dd x=\frac{\pi}{2}+2\pi\log\frac1R.
\]
Since $\alpha = \beta N^{-1}$, this contribution is negligible when $|\log R|=o(N)$, but not when $R=\e^{-\kappa N}$. This is a purely many-body effect, that one cannot see directly from inserting the average field approximation \eqref{eq:av_fi} in the many-body dynamics \eqref{eq:manybodySch}. In \cite{AliDouGir-25}, the authors consider exponentially small extended as well as point-like anyons and propose trial states for the ground state energy of the system where the diagonal magnetic term and the kinetic energy of the pair correlations together contribute
\begin{align*}
	2\pi \beta \tanh(\beta \kappa) \int_{\bR^2}|\varphi|^4
\end{align*}
to the limiting energy per particle. In this article, we prove the validity of this Ansatz for the many-body dynamics.

\subsection{The effective equation and main result}

Let $w(x)=\log|x|$ and $\bfA[f]=\nabla^\perp w*f$. We define the effective energy by
\begin{equation}\label{eq:CSS-energy}
	\cE_{\beta,\kappa}[\varphi]=\int_{\bR^2}\left|\big(-\ii\nabla+\beta\bfA[|\varphi|^2]\big)\varphi\right|^2\,+2\pi\beta\tanh(\beta\kappa)\int_{\bR^2}|\varphi|^4\,.
\end{equation}
The corresponding Hamiltonian equation is the Chern-Simons-Schrödinger equation
\begin{align}
	\ii\partial_t\varphi_t
	&=\big(-\ii\nabla+\beta\bfA[|\varphi_t|^2]\big)^2\varphi_t\nn\\
	&\quad-\beta\Big(\nabla^\perp w*\big(2\beta\bfA[|\varphi_t|^2]|\varphi_t|^2+\ii(\varphi_t\nabla\overline{\varphi_t}-\overline{\varphi_t}\nabla\varphi_t)\big)\Big)\varphi_t\nn\\
	&\quad+4\pi\beta\tanh(\beta\kappa)|\varphi_t|^2\varphi_t.
	\label{eq:CSSR}
\end{align}
The global well-posedness of \eqref{eq:CSSR} in the energy space $H^1(\bR^2)$ has been established by Lim \cite{Lim-18}.
Let us comment on the local cubic term in \eqref{eq:CSSR}, note that it is already present in the product-state approximation but however with a wrong coupling factor. Indeed, for a fixed $\varphi\in H^1(\bR^2)$ with $\|\varphi\|_2=1$, a direct computation gives 
\begin{equation}\label{eq:product-state-energy}
	\lim_{N\to\infty}\frac1N\langle\varphi^{\otimes N},H_N\varphi^{\otimes N}\rangle=\int_{\bR^2}\left|\big(-\ii\nabla+\beta\bfA[|\varphi|^2]\big)\varphi\right|^2+2\pi\beta^2\kappa\int_{\bR^2}|\varphi|^4,
\end{equation}
where $2\pi \beta^2 \kappa$ is obtained by retaining only the first order in the Born approximation of the two-body potential \eqref{eq:intro:two_body}.

For a normalized many-body state, we denote by
\[
\gamma_{\Psi_N}^{(1)}:=\tr_{2,\ldots,N}|\Psi_N\rangle\langle\Psi_N|
\]
its one-particle reduced density matrix, normalized to have trace one. As previous works \cite{BreSch-19,JebLeoPic-19,BreKro-25}, we consider initial data that exhibit condensation and that have the correct energy. Our main result shows that condensation is preserved and that the evolution of the condensate wave function is governed by the Chern-Simons-Schrödinger equation. 

\begin{theorem}\label{thm:main}
	Let $\alpha_N=\frac{\beta}{N}$ and $R_N=\e^{-\kappa N}$, where $\kappa>0$ is fixed and $\beta\in\bR$. Let $\varphi_0\in H^4(\bR^2)$ with $\|\varphi_0\|_2=1$, and let $\Psi_{N,0}\in H^1_{\mathrm{sym}}(\bR^{2N})$ be normalized. Define 
	\begin{align}
		\epsilon_{1,N}
		&:= \tr\left|\gamma_{\Psi_{N,0}}^{(1)}-|\varphi_0\rangle\langle\varphi_0|\right|, \label{eq:initial-condensation}\\
		\epsilon_{2,N}
		&:=\bigg| \frac1N\langle\Psi_{N,0},H_N\Psi_{N,0}\rangle - \cE_{\beta,\kappa}[\varphi_0]\bigg|.\label{eq:initial-energy}
	\end{align}
	The energy expectation is understood in the quadratic-form sense. Denote by $\Psi_{N,t}$ the solution of \eqref{eq:manybodySch} and by $\varphi_t$ the global solution of \eqref{eq:CSSR} with initial datum $\varphi_0$. Then, there exists a constant $c_{\varphi_0}$, depending only on $\|\varphi_0\|_{H^4}$ (and on $\beta$, $\kappa$) such that for all $N\ge2$ and $t\geq 0$
	\[
	1- \langle \varphi_t, \gamma_{\Psi_{N,t}}^{(1)} \varphi_t \rangle \leq c_{\varphi_0}\exp(\exp(c_{\varphi_0}t)) (\epsilon_{1,N} + \epsilon_{2,N} + N^{-1}\log N).
	\]
\end{theorem}
Let us comment on our main result.
First, note that the condensate depletion controls the trace norm difference
\[
\tr\left|\gamma_{\Psi_{N,t}}^{(1)}-|\varphi_t\rangle\langle\varphi_t|\right|\leq2\sqrt{1-\braket{\varphi_t,\gamma_{\Psi_{N,t}}^{(1)}\varphi_t}}.
\]
This follows from the fact that $\gamma_{\Psi_{N,t}}^{(1)} -|\varphi_t\rangle\langle\varphi_t|$ has at most one negative eigenvalue and zero trace.

Interestingly, we can also deal with pure product states, even though they do not have the correct energy.
\begin{corollary}[Fully tensorized initial data]\label{cor:product-initial-states}\label{rem:initial-trial-states}
	Let $\kappa>0$, $\beta\in\bR$ and $\varphi_0\in H^4(\bR^2)$ with $\|\varphi_0\|_2=1$. Set $\alpha_N=\beta/N$, $R_N=\e^{-\kappa N}$ and
	\[
	\Psi_{N,t}=\e^{-\ii tH_N}\varphi_0^{\otimes N}.
	\]
	Let $\varphi_t$ solve \eqref{eq:CSSR} with initial datum $\varphi_0$. There exists $c_{\varphi_0}>0$, depending only on $\|\varphi_0\|_{H^4}$, $\beta$ and $\kappa$, such that for all $t\ge0$ and $N\ge2$,
	\[
	\tr\left|\gamma_{\Psi_{N,t}}^{(1)}-|\varphi_t\rangle\langle\varphi_t|\right| \le c_{\varphi_0}\exp(\exp(c_{\varphi_0}t)) \sqrt{\frac{\log N}{N}}.
	\]
\end{corollary}

\begin{proof}
	We may thus assume $\beta>0$ throughout the proofs.
	The claim follows from a norm approximation of the initial data $\varphi_0^{\otimes N}$ by a correlated state with the correct energy. Indeed, let us consider the trial state defined in \cite{AliDouGir-25}
	\begin{equation}\label{eq:initial-trial-state}
		\Psi_{N,0}^{\mathrm{trial}}=\frac{\displaystyle\prod_{i<j}f_N(x_i-x_j)\varphi_0^{\otimes N}}{\displaystyle\bigg\|\prod_{i<j}f_N(x_i-x_j)\varphi_0^{\otimes N}\bigg\|_2},
	\end{equation}
	where, for all sufficiently large $N$, $f_N$ was defined as
	\[
	f_N(x)=
	\begin{cases}
		\displaystyle\frac{\cosh\!\left(\alpha\log\frac{\max\{|x|,R\}}{R}\right)}{\cosh\!\left(\alpha\log\frac{b}{R}\right)},& |x|\le b,\\[0.5em]
		1,& |x|>b,
	\end{cases}
	\]
	for $b >0$. For $H^4$ data, the tail in \cite[Eq.~(3.35)]{AliDouGir-25} is bounded using $\sup_x\int_{|x-y|>b}|x-y|^{-2}|\varphi_0(y)|^2\,\dy\le 2\pi\|\varphi_0\|_\infty^2|\log b|+1$. Following the energy estimate in \cite[Section~3.7, Eq.~(3.39)]{AliDouGir-25} and taking $b = N^{-3}$, we arrive at
	\begin{align*}
		\bigg| \frac1N\langle\Psi_{N,0}^{\mathrm{trial}} ,H_N\Psi_{N,0}^{\mathrm{trial}}\rangle - \cE_{\beta,\kappa}[\varphi_0]\bigg| \leq C \frac{\log N}{N}
	\end{align*}
	
	Now, using that $0\le f_N\le1$ and $f_N(x)=1$ when $|x|\geq N^{-3}$, we find
	\[
	\bigg\|\Big(\prod_{i<j}f_N(x_i-x_j)-1\Big)\varphi_0^{\otimes N}\bigg\|_2^2\le\sum_{i<j}\int_{\bR^{2N}}\mathds{1}_{\{|x_i-x_j|\le N^{-3}\}}\prod_{\ell=1}^N|\varphi_0(x_\ell)|^2\,\dd x_1\cdots\dd x_N\le C N^{-4}.
	\]
	Normalization therefore gives $\|\Psi_{N,0}^{\mathrm{trial}}-\varphi_0^{\otimes N}\|_2\le C N^{-2}$. 
	Let $\Psi_{N,t}^{\mathrm{trial}}=\e^{-\ii tH_N}\Psi_{N,0}^{\mathrm{trial}}$. Unitarity and the contraction of the trace norm under partial trace give
	\[
	\sup_{t\in\bR}\tr\left|\gamma_{\Psi_{N,t}^{\mathrm{trial}}}^{(1)}-\gamma_{\Psi_{N,t}}^{(1)}\right|\le C N^{-2}.
	\]
	Theorem~\ref{thm:main} and the trace-norm bound following it give $c_{\varphi_0}\exp(\exp(c_{\varphi_0}t))\sqrt{\log N/N}$. The triangle inequality proves the estimate for the product evolution.
\end{proof}

\medskip

\begin{remark}
	The CSS equation \eqref{eq:CSSR} has a simpler form in its covariant formulation. Denoting $A=(A_1,A_2)=\beta\bfA[|\varphi_t|^2]$ and 
	\[
	\mathbf J_A(\varphi_t):=\Re\big(\overline{\varphi_t}(-\ii\nabla+A)\varphi_t\big),\qquad A_0:=-2\beta\nabla^\perp w*\mathbf J_A(\varphi_t),
	\]
	together with $\mathbf D_t:=\partial_t+\ii A_0$ and $\mathbf D_j:=\partial_j+\ii A_j$, we can rewrite equation \eqref{eq:CSSR} as
	\begin{equation}\label{eq:CSSR-covariant}
		\ii\mathbf D_t\varphi_t=- (\mathbf D_1^2 + \mathbf D_2^2)\varphi_t+4\pi\beta\tanh(\beta\kappa)|\varphi_t|^2\varphi_t.
	\end{equation}
\end{remark}

\begin{remark}
	In the sub-exponential regime, e.g., as studied in \cite{GirLee-24}, there is no cubic term in  the effective equation \eqref{eq:CSSR}, which in our case is recovered by taking $\kappa \to 0$.
\end{remark}

\begin{remark}[Angular decomposition]
	In our proof, we are led to controlling the current term
	\begin{align*}
		\sum_{j=1}^N \big((-\ii \nabla_{x_j}) \cdot \alpha \mathbb{A}_{j}   + \alpha \mathbb{A}_j \cdot (-\ii \nabla_{x_j})\big) = \alpha \sum_{i\neq j} (-\ii\nabla_{x_i} + \ii \nabla_{x_j})\cdot \nabla^\perp w_{R}(x_i-x_j).
	\end{align*}
	Note that $[\nabla,\nabla^\perp w_{R}] =0$, which we used to write the right-hand side. Another useful observation is that
	\begin{align*}
		(-\ii\nabla_{x_i} + \ii \nabla_{x_j})\cdot \nabla^\perp w_{R}(x_i-x_j) = \frac{-2\ii \partial_{\theta_{ij}}}{|x_i-x_j|_R^2}
	\end{align*}
	where $\theta_{ij}$ is the angle of the relative variable $x_i-x_j$ in polar coordinates. As already noticed in \cite{LunSol-13}, the angular momentum restricted to symmetric functions has spectrum $2\bZ$, which allows to bound the current term by $(|\beta|/2) \sum_{j=1}^N -\Delta_{x_j}$. This would enough for our result when $|\beta| < 2$.
\end{remark}

\begin{remark}[Many-body Hardy inequality]
	The key ingredient that allows to cover all $\beta \in \bR$ is a Hardy type inequality.  Namely, we show that for all $\Psi\in H^1_{\rm sym}(\bR^{2N})$,
	\begin{align*}
		\label{eq:uniform-bare_intro}
		\langle\Psi , H_N \Psi \rangle\geq \frac{C(1-2|\alpha|)}{1+\alpha^2N^2} \int_{\bR^{2N}} \sum_{j=1}^N|\nabla_{x_j} \Psi|^2 + \frac{C\alpha^2}{1+\alpha^2N^2}\int_{\bR^{2N}}\sum_{1\leq j \neq k \leq N } |\nabla^\perp w_{R}(x_j-x_k)|^2 |\Psi|^2
	\end{align*}
	uniformly in $N\geq 1$ and $R,\alpha>0$. This inequality has to be compared with the one of \cite[Theorem 4]{LunSol-13} that reads
	\begin{align*}
		\int_{\bR^{2N}} \sum_{j=1}^N |(-\ii\nabla_{x_j} + \alpha \mathbb{A}_{j}^{R=0})\Psi|^2 \geq \frac{4C_{\alpha,N}^2}{N} \int_{\bR^{2N}} \sum_{1\leq j < k \leq N } \frac{|\Psi|^2}{|x_j-x_k|^{2}}
	\end{align*}
	where $C_{\alpha,N} = \min_{p\in \{ 0,1,\dots N-2\} } \min_{q\in \bZ} |(2p+1)\alpha-2q|$.
\end{remark}

\subsection{Related results}

Our result connects the average-field description of almost-bosonic anyons with the theory of dilute Bose gases, where short-range correlations determine the effective nonlinearity. We review these connections and the methods on which our proof builds.

The average-field approximation for the ground states of almost-bosonic extended anyons was established by Lundholm--Rougerie \cite{LunRou-15}, and subsequently extended to include external magnetic fields by Girardot \cite{Gir-20}. Both results allow the flux-tube radius to shrink polynomially with $N$, with restrictions on the exponent. Visconti \cite{Vis-26b} later extended this description to arbitrary polynomial rates and to stretched-exponential radii $R_N=\e^{-N^\eta}$, $0<\eta<1$. In all these regimes, the limiting functional contains no additional local quartic term. At the exponential scale considered here, Ataei--Lundholm--Girardot \cite{AliDouGir-25} identified the contribution of short-range correlations by computing the limiting energy of a family of Jastrow trial states. This yields the functional \eqref{eq:CSS-energy}, including its local quartic term, and establishes an upper bound for the ground-state energy. Their analysis also covers point anyons, corresponding to $R=0$. A matching ground-state energy lower bound remains open.

The dynamical average-field approximation was established in \cite{GirLee-24} for initially factorized states. For sufficiently small $|\beta|$ and radii tending to zero with $R_N\gtrsim(\log N)^{-1/2+\varepsilon}$, where $0<\varepsilon<1/2$, they proved convergence of the reduced density matrices on a finite time interval to the evolution governed by the CSS equation without the additional cubic term. Their argument uses the counting method developed by Knowles--Pickl \cite{KnoPik-10}. Our result addresses the much smaller exponential scale, at which correlations modify the effective equation through a local cubic nonlinearity.

The appearance of a coupling constant depending logarithmically on the scattering length has a close counterpart in dilute two-dimensional Bose gases. Lieb--Yngvason \cite{LieYng-01} established the leading-order ground-state energy in this regime, identifying its dependence on the two-body scattering length. For trapped gases, Lieb--Seiringer--Yngvason \cite{LieSeiYng-01} derived the corresponding two-dimensional Gross--Pitaevskii energy functional, whose coupling constant depends logarithmically on the scattering length and the density. On the dynamical side, Kirkpatrick--Schlein--Staffilani \cite{KirSchSta-11} derived the two-dimensional defocusing cubic NLS equation for short-range repulsive interactions using the BBGKY hierarchy. The Gross--Pitaevskii regime, in which scattering correlations determine the effective coupling, was subsequently treated by Jeblick--Leopold--Pickl \cite{JebLeoPic-19}. Beyond the leading-order description, Caraci--Cenatiempo--Schlein \cite{CarCenSch-21,CarCenSch-23} obtained quantitative results on condensation and the excitation spectrum; further developments are discussed in Caraci's thesis \cite{Car-20}.

Related questions have also been studied for attractive
two-dimensional Bose gases. Lewin--Nam--Rougerie
\cite{LewNamRou-16,LewNamRou-17} established stability and mean-field limits, while Junge--Visconti \cite{JunVis-26} extended the attractive theory to every polynomial interaction scale and certain subexponential scales. On the dynamical side, Chen--Holmer \cite{CheHol-17} derived the two-dimensional cubic focusing NLS equation. Bo\ss{}mann--Dietze--Nam \cite{BosDieNam-23} treated interactions of the form $N^{2\eta-1}w(N^\eta x)$ for $0<\eta<3/2$, proving convergence up to the blow-up time of the effective solution.

A further connection arises from the nonlocal three-body interaction produced by expanding the magnetic square in \eqref{eq:CSSR}. Effective dynamics for bosonic systems with three-body interactions in mean-field regimes were derived by Chen--Holmer \cite{CheHol-17b}, Chen \cite{Che-12}, and in \cite{Lee-21}.
For the three-dimensional Gross--Pitaevskii regime, the quintic equation with a coupling constant determined by the three-body scattering hypervolume was derived in \cite{NamRicTri-23,TriVis-26}. For the stationary problem with simultaneous two-body and three-body interactions, Visconti \cite{Vis-26} established the leading-order thermodynamic ground-state energy in terms of the corresponding scattering parameters.

The role of short-range correlations in determining the effective nonlinear coupling is central to the derivation of Gross--Pitaevskii dynamics, as established in three dimensions by Erd\H{o}s--Schlein--Yau \cite{ErdSchYau-10}. Our proof draws directly on methods developed for the dynamics of dilute Bose gases. We use the renormalized-number method of Brennecke--Kroschinsky \cite{BreKro-25}, which simplifies the approach of Brennecke--Schlein \cite{BreSch-19} by adapting to the dynamical setting techniques introduced by Brooks \cite{Brooks-25} for the excitation spectrum. We formulate the argument in the excitation representation developed by
Lewin--Nam--Serfaty--Solovej \cite{LewNamSerSol-15}, using its time-dependent implementation due to Lewin--Nam--Schlein
\cite{LewNamSch-15}.

\subsection{Strategy of the proof}

Our aim is to propagate a bound on the number $\cN_+$ of particles outside
the condensate.
When differentiating $\langle\cN_+\rangle$, we see contributions from the generator that do not commute and that are not controlled by $\cN_+$. This is because of the singular scaling we are considering $R=\e^{-\kappa N}$, where two excitations can carry a large kinetic and interaction energy concentrated at short distances. These terms are however small when tested on the evolved state due to the short-range correlation structure it carries. Therefore, we need to propagate this information, and we do so by controlling  the growth of \emph{renormalized} kinetic $\cK_{\ren}$ and potential operators $\cW_{2B}^{(4),\ren}$, obtained after quotienting out the singular two-body correlations. Let us explain in more detail.

\subsubsection*{Excitations and the singular pair term}
Let $Q_t=1-|\varphi_t\rangle\langle\varphi_t|$. The excitation map
of \cite{LewNamSerSol-15,LewNamSch-15} removes the particles in
$\varphi_t$ and gives a unitary map
\[
U_t:L^2_{\rm sym}(\bR^{2N})\longrightarrow
\cF_{+}^{\le N}:=\bigoplus_{n=0}^N(\varphi_t^\perp)^{\otimes_s n}.
\]
Writing $\Phi_N(t)=U_t\Psi_{N,t}$ and $b_x=a(Q_t\delta_x)$, we have
$\cN_+=\int\!\dx\, b_x^*b_x$ and
\[
1-\langle\varphi_t,\gamma_{\Psi_{N,t}}^{(1)}\varphi_t\rangle
=N^{-1}\langle\Phi_N(t),\cN_+\Phi_N(t)\rangle .
\]
The generator of the excitation vector $\Phi_N(t)$ is
$\cH_N=U_tH_NU_t^*+(\ii\partial_tU_t)U_t^*$.
We write $\cN_0=N-\cN_+$ for the number of condensate particles. Note that in this picture the vacuum corresponds to the uncorrelated condensate $U^*_t \Omega = \varphi_t^{\otimes N}$

Expanding the 
square as in \eqref{eq:expand_HN} gives four types of terms: the kinetic operator, a two-body magnetic term, a three-body scalar interaction
term, and the positive two-body scalar interaction term
$\alpha^2\sum_{j\ne k}|\nabla^\perp w_R(x_j-x_k)|^2$.
This last term is responsible for the short-range correlation structure. In this excitation picture, it can turn two condensate particles into two excitations with high energy. The contribution to $U_tH_NU_t^*$ responsible for this is
\begin{equation}\label{eq:intro:quad_approx}
	\alpha^2\iint\!\dx\dy\, |\nabla^\perp w_R(x-y)|^2\varphi_t(x)\varphi_t(y)
	b_x^*b_y^*\sqrt{\cN_0(\cN_0-1)}+\hc
\end{equation}
The kinetic and two-body excitation energies are
\[
\cK_+=\int\!\dx\,(\nabla b_x)^*\!\cdot\nabla b_x ,\qquad
\cW_{2B}^{(4)}=\alpha^2\iint\!\dx\dy\, |\nabla^\perp w_R(x-y)|^2 b_y^*b_x^*b_xb_y\,.
\]
A Cauchy--Schwarz estimate for the commutator of
\eqref{eq:intro:quad_approx} with $\cN_+$ uses $\cW_{2B}^{(4)}$ and
costs, in addition, a scalar of order
\[
\alpha^2N^2\iint |\nabla^\perp w_R(x-y)|^2
|\varphi_t(x)|^2|\varphi_t(y)|^2\,\dx\dy
\simeq |\log R|\simeq N .
\]
The $|\log R|$ comes from $|\nabla^\perp w_R(x)|^2=|x|^{-2}$ for $|x|>R$.
A similar issue appears with a linear term (in $b^*_x$ and $b_x$). In the mean-field setting, as in \cite{GirLee-24}, the linear term in $U_t H_N U^*$ is canceled out in the fluctuation generator by $\ii\partial_t U_t U_t^*$. This is not quite the case in our scaling, since the linear term appearing in $\cH_N$ that comes from the mean-field approximation \eqref{eq:product-state-energy} differs from the coupling in the CSS equation \eqref{eq:CSSR}. Both the linear and the quadratic contributions will be controlled by resolving the short-range correlations.

\subsubsection*{The scattering equation}
To encode the short-distance correlation, we consider $f=1-\omega$ the solution to
\[
(-\Delta+\alpha^2|\nabla^\perp w_R|^2\mathds{1}_{\{|x|\le b/2\}})f=0
\quad\text{in }B_{2b},\qquad f|_{\partial B_{2b}}=1 ,
\]
where $b>0$ is a cut-off parameter. It has the same role as the function $f_N$ in the Jastrow trial state \eqref{eq:initial-trial-state} from \cite{AliDouGir-25}. Note that for $b/2\le r\le 2b$ we have
$f(r)=\log(r/\mathfrak a)/\log(2b/\mathfrak a)$, where $\mathfrak a$
is the scattering length of the truncated potential. Integrating the
equation and using Lemma~\ref{lem:scat} gives
\[
N\alpha^2\int_{|x|\le b/2}|\nabla^\perp w_R(x)|^2f(x)\,\dx
=\frac{2\pi N}{\log(2b/\mathfrak a)}
\underset{N\to\infty}\longrightarrow 2\pi\beta\tanh(\beta\kappa).
\]
This is the quartic coefficient in \eqref{eq:CSS-energy}. 
The limit holds for $b\to0$ with $|\log b|=o(N)$. In the fluctuation
estimates we take $b=N^{-\gamma}$ with fixed $\gamma\geq 1$, as in
Proposition~\ref{prop:global_estimates}. This choice retains the whole
leading correlation energy, as the part $b/2<|x|<1$ contributes only $O(\log N)$, compared with order $N$ for $|x|\le b/2$.

To define the renormalized operators, we will use the pair kernel
\[
k_t=Q_t^{\otimes2}\!\left[
N\omega_N(x-y)\varphi_t(x)\varphi_t(y)\right],
\qquad \omega_N(x)=\chi(x/b)\omega(x),
\]
with a radial cutoff $\chi$ as in Lemma~\ref{lem:scat_modif}. Its two
relevant bounds are $\|k_t\|_{\rm HS}\lesssim b$ and
$\|\nabla_1 k_t\|_{\rm HS}^2\lesssim N$. The first makes the correction
to the number operator small, while the second explains why the energy of the
same correlation must be kept in the leading-order calculation.

A Bogoliubov transformation generated by $k_t$ would incorporate these pairs into the fluctuation dynamics, as in the three-dimensional GP analysis of Brennecke and Schlein \cite{BreSch-19}. 
We follow Brennecke and Kroschinsky
\cite{BreKro-25} and incorporate them directly into the observables via the use of the renormalized fields $c_x=b_x+b^*(k_t(x,\cdot))$ and $d_{xy}=b_xb_y+k_t(x,y)$. The resulting $\cN_{\ren} \simeq \int\!\dx\, c^*_x c_x$ differs from $\cN_+$ by a pair-creation term
and its adjoint, with
\[
\pm(\cN_{\ren}-\cN_+)\le Cb(\cN_++1).
\]
The renormalized kinetic and potential energies are defined as
\[
\cK_{\ren}=\int\!\dx\,(\nabla_x c_x)^*\!\cdot\nabla_x c_x\,,\qquad
\cW_{2B}^{(4),\ren}=\alpha^2\iint\!\dx\dy\, |\nabla^\perp w_R(x-y)|^2 d_{xy}^*d_{xy}\,.
\]
and are such that when expanded, the Laplacian acting on $\omega_N$
combines with the singular pair term \eqref{eq:intro:quad_approx} by the
scattering equation. The scalar part then contains the missing $2\pi\beta N\tanh(\beta\kappa)\int|\varphi_t|^4$. The use of the renormalized field in the cubic contribution of $\alpha^2\sum_{j\ne k}|\nabla^\perp w_R(x_j-x_k)|^2$ will create the correct interaction term in the linear term
$4\pi\beta\tanh(\beta\kappa)|\varphi_t|^2\varphi_t$. Together with the already present
mean-field terms, this yields the cancellation of the leading linear
term against the one from $(\ii\partial_tU_t)U_t^*$.

\subsubsection*{Closing the Gr\"onwall estimate}
Using the renormalized fields brings out the correct condensate energy in the phase of the fluctuation generator
\[
s_N(t)=N\cE_{\beta,\kappa}[\varphi_t]
-N\langle\ii\partial_t\varphi_t,\varphi_t\rangle.
\]
More precisely, we show in Proposition \ref{prop:global_estimates} that
\begin{align*}
	\cH_N \simeq s_N(t)+\cK_\ren+\cW_{2B}^{(4),\ren}+\cW_\nabla^{(4)}+\cW_{3B}^{(6)}.
\end{align*}
For the static lower bound we keep $\cW_\nabla^{(4)}+\cW_{3B}^{(6)}$ and use Proposition~\ref{prop:uniform-bare} to estimate them. The remaining error satisfies \eqref{eq:error:prop_global_0}. We then apply Gr\"onwall's inequality to the expectation of
\[
\cA(t)=\cH_N-s_N(t)+Q_{2,\ren}
+\cC(t)(\cN_{\ren}+1+\log N),
\]
with $\cC(t) = c_{\varphi_0}\e^{c_{\varphi_0}t}$ for some $c_{\varphi_0}>0$ depending on $\|\varphi\|_{H^4(\bR^2)}$. 
Using Lemma~\ref{lem:Nren} to controls the
time derivatives of $Q_{2,\ren}$ and $\cN_{\ren}$, we obtain
\[
\frac{\dd}{\dd t}\langle\cA(t)\rangle_{\Phi_N(t)}
=\big\langle\partial_t\cA(t)+\ii[\cH_N,\cA(t)]\big\rangle_{\Phi_N(t)}
\le \mathcal{C}(t)\langle\cA(t)\rangle_{\Phi_N(t)} .
\]
Finally, pairing the Grönwall inequality with the estimate at initial time
$\langle\cA(0)\rangle_{\Phi_N(0)}
\le C(N\epsilon_{1,N}+N\epsilon_{2,N}+1+\log N)$,
concludes the proof.

\subsubsection*{Comparison with the scalar two-dimensional Gross--Pitaevskii regime}
In the derivation of the Gross--Pitaevskii equation in \cite{LieYng-01,JebLeoPic-19}, the interaction potential is short-range, while in our case $|\nabla^\perp w_R(x)|^2$ it decays like $|x|^{-2}$. Hence, not only the exponentially small core contributes the scattering but we also need to include the effect from of the long range tail up to distances of order $b$ with $\log b = o(N)$. For more detail, see e.g. Section \ref{app:scattering} where we explain how the factor $\tanh(\beta\kappa)$ is computed.

\section{The scattering problem}

\subsection{Definitions}

Let $b>2R$ and $\omega$ be the unique radial solution, positive for $|x|<2b$, of
\begin{equation}\label{eq:scattering-omega}
	-\Delta \omega=\alpha^2|\nabla^\perp w_R|^2\mathds{1}_{|x|\leq b/2}(1-\omega),
\end{equation}
subject to the boundary condition $\omega(2b)=0$. 
Since the right-hand side vanishes on $\{|x|\ge b/2\}$, the function $\omega$ is harmonic on this region. Therefore, for $|x| \geq b/2$
\begin{equation}\label{eq:omega-outside}
	\omega(x)=\frac{\log(|x|/2b)}{\log(\mathfrak a/2b)},
\end{equation}
which defines the scattering length $\mathfrak a$. Integrating \eqref{eq:scattering-omega} over the disk $\{|x|\le b/2\}$ and using \eqref{eq:omega-outside}, we obtain
\begin{equation}\label{eq:scattering-flux}
	\alpha^2 \int_{|x|\le b/2} |\nabla^\perp w_R(x)|^2(1-\omega(x))\,\dd x
	= -\int_{|x|=b/2}\partial_r\omega\,\dd S
	= -2\pi\frac b2\,\omega'(b/2) = \frac{2\pi}{\log(2b/\mathfrak a)}.
\end{equation}

The flux in \eqref{eq:scattering-flux}, multiplied by $N$, tends to $2\pi\beta\tanh(\beta\kappa)$. Twice this limit is the cubic coefficient in \eqref{eq:CSSR}.

\begin{lemma}
	\label{lem:scat}
	Let $\alpha=\frac{\beta}{N}$ and $R=\e^{-\kappa N}$ for some fixed $\beta,\kappa>0$. Assume that $2R<b<\e^{-1}$ and
	\[
	|\log b|=o(N).
	\]
	For all sufficiently large $N$,
	\begin{align}\label{eq:est_a}
		\left| \log\frac{2b}{\mathfrak a}
		- \frac{N}{\beta}\coth(\beta\kappa) \right|
		\le C|\log b|.
	\end{align}
	Moreover, for every $1\le p\le\infty$ and $h\in W^{2,p}(\bR^2)$,
	\[
	\left\|N\alpha^2|\nabla^\perp w_R|^2
	\mathds{1}_{\{|x|\le b/2\}}(1-\omega)*h
	-2\pi\beta\tanh(\beta\kappa)h\right\|_{L^p}
	\le Cb^2\|\nabla^2h\|_{L^p}
	+C\frac{|\log b|}{N}\|h\|_{L^p}.
	\]
	Here $C$ depends only on $\beta$ and $\kappa$.
\end{lemma}

The proof of Lemma~\ref{lem:scat} is given in Appendix~\ref{app:scattering}.

\begin{remark}
	From Lemma~\ref{lem:scat}, we know that the size of the scattering length is
	\[
	\mathfrak a
	=\exp\left(-\frac{N}{\beta}\coth(\beta\kappa)
	+O(|\log b|)\right).
	\]
\end{remark}

\bigskip

\subsection{The modified scattering equation}

Since we only want to resolve the short range correlation structure, we introduce the truncated scattering solution
\[
\omega_{\chi,R,b} := \omega\,\chi(\cdot/b),
\]
where $\chi\in C_c^\infty(\mathbb R^2)$ is a fixed radial function and satisfies
\[
0\le \chi\le1,
\qquad
\chi(x)=1 \ \text{for } |x|\le \frac 12,
\qquad
\chi(x)=0 \ \text{for } |x|\ge 2.
\]
For conciseness, we will simply use the notation $\omega_{\chi} = \omega_{\chi,R,b}$. The modified scattering equation satisfied by $\omega_\chi$ is analysed in the following lemma.
\begin{lemma}\label{lem:scat_modif}
	We have
	\begin{align} \label{eq:scat_eq_modif}
		-\Delta\omega_\chi =& \alpha^2 |\nabla^\perp w_R|^2 \mathds{1}_{|x|\le b/2} (1-\omega) +E_b
	\end{align}
	with $E_b$ satisfying
	\begin{equation}
		|E_b(x)| \lesssim \frac{1}{b^2|\log(\mathfrak a/2b)|} \mathds{1}_{\{b/2\le |x|\le 2b\}}. \label{eq:est_Eb1}
	\end{equation}
	In particular,
	\begin{equation}\label{eq:Eb-Lp-bounds}
		\|E_b\|_{L^1} \lesssim \frac{1}{\log(2b/\mathfrak a)}
		\qquad\text{and}\qquad
		\|E_b\|_{L^2} \lesssim \frac{1}{b\log(2b/\mathfrak a)}.
	\end{equation}
\end{lemma}
In the scaling regime $\alpha=\frac{\beta}{N}$, $R=\e^{-\kappa N}$, one has
\begin{equation}\label{eq:Eb-L1-scaling}
	|E_b(x)| \lesssim  \frac1N \frac{1}{|x|^2}\mathds{1}_{\{\frac{b}{2}\le |x|\le 2b\}}.
\end{equation}

\begin{proof}
	Using the product rule, we have
	\[
	-\Delta\omega_\chi = (-\Delta\omega)\chi(\cdot/b) - 2\nabla\omega\cdot\nabla\chi(\cdot/b) - \omega\,\Delta\chi(\cdot/b).
	\]
	Recall that for $\frac{b}{2}\leq |x| \leq b$,
	\[
	\nabla\omega(x) = \frac{x}{|x|^2} \frac1{\log(\mathfrak a/2b)}
	\qquad\text{and}\qquad
	\Delta\chi(\cdot/b) = \frac{\chi''(|x|/b)}{b^2} + \frac{\chi'(|x|/b)}{b|x|},
	\]
	and since $\nabla \chi(\cdot/b)$ vanishes outside of $\{\frac{b}{2}\leq |x| \leq 2b\}$, we obtain
	\begin{equation*}
		-\Delta\omega_\chi(x)
		= (-\Delta\omega)(x)\chi(x/b) - \frac{\chi'(|x|/b)} {b|x|\log(\mathfrak a/2b)} \Bigl( 2+\log(|x|/2b) \Bigr) - \frac{\chi''(|x|/b)}{b^2} \frac{\log(|x|/2b)} {\log(\mathfrak a/2b)}.
	\end{equation*}
	Finally, using the scattering equation \eqref{eq:scattering-omega}, we obtain the modified scattering equation \eqref{eq:scat_eq_modif} with
	\begin{equation}
		E_b(x):=
		-\frac{\chi'(|x|/b)} {b|x|\log(\mathfrak a/2b)} \Bigl( 2+\log(|x|/2b) \Bigr)  - \frac{\chi''(|x|/b)}{b^2} \frac{\log(|x|/2b)} {\log(\mathfrak a/2b)}. \label{eq:def_Eb}
	\end{equation}
	
	Since $\mathds{1}_{|x|\le b/2} \leq \chi(\cdot/b) \leq \mathds{1}_{|x|\leq 2b}$ the error term $E_b$ is supported in the annulus $\frac b2\le |x|\le 2b$, the estimate \eqref{eq:est_Eb1} and \eqref{eq:Eb-Lp-bounds} follows.
\end{proof}

\subsection{Bounds on the scattering function}

For later use, we provide estimates on the truncated scattering
correlation. We assume throughout that $0<R<b/2$.

\begin{lemma}[Bounds on the scattering correlation]\label{lem:omega-kernel-bounds}
	There exists $C>0$, depending only on the fixed cutoff $\chi$, such that
	\begin{align}
		\|\omega_\chi\|_{L^1}
		&\le C\left(\frac{b^2}{\log(2b/\mathfrak a)}+R^2\right),
		& \|\omega_\chi\|_{L^2}
		&\le C\left(\frac b{\log(2b/\mathfrak a)}+R\right),
		\label{eq:omega-Lp-bounds}\\
		\|\nabla\omega_\chi\|_{L^1}
		& \le C\frac b{\log(2b/\mathfrak a)},
		& \|\nabla\omega_\chi\|_{L^2}
		&\le C\left(\alpha^2+\frac{\sqrt{1+\log(b/R)}}{\log(2b/\mathfrak a)}\right).
		\label{eq:omega-gradient-bounds}
	\end{align}
	Moreover, $0\le\omega_\chi\le\mathds{1}_{\{|x|\le2b\}}$ and, for
	$R\le r\le2b$,
	\begin{equation}\label{eq:omega-pointwise-bound}
		\omega_\chi(r)
		\le \frac{\log(2b/r)}{\log(2b/\mathfrak a)}.
	\end{equation}
	For $\alpha=\beta/N$, $R=\e^{-\kappa N}$ and $|\log b|=o(N)$, we also have
	\begin{align*}
		| \nabla\omega_\chi(x)| \lesssim \frac{|\log(R/b)|}{N^2} \frac{\mathds{1}_{|x|\leq 2b}}{|x|} \lesssim\frac{1}{N}\frac{\mathds{1}_{|x|\leq 2b}}{|x|} .
	\end{align*}
\end{lemma}

\begin{proof}
	Set $f=1-\omega$ and $g(r)=rf'(r)=-r\omega'(r)$. The radial scattering equation gives
	\[
	g'(r)
	= \alpha^2\frac{r^3}{\max\{r^4,R^4\}}f(r)\mathds{1}_{r\le b/2}
	\ge 0.
	\]
	The maximum principle and regularity at the origin give $0\le f\le1$ on $[0,2b]$ and $g(0)=0$. Matching to the harmonic solution at $r=b/2$ gives
	\[
	g(b/2)=\frac1{\log(2b/\mathfrak a)}.
	\]
	Thus,
	\[
	0\le g(r)\le\frac1{\log(2b/\mathfrak a)},
	\qquad 
	g(r)\le\frac{\alpha^2r^4}{2R^4}\quad(0\le r\le R).
	\]
	Integration from $r$ to $b/2$, together with the explicit harmonic formula, gives \eqref{eq:omega-pointwise-bound}. Polar integration then
	gives, for $p=1,2$,
	\[
	\int_R^{2b} \left(\frac{\log(2b/r)}{\log(2b/\mathfrak a)}\right)^p r\,\dd r \le C_p\frac{b^2}{\log(2b/\mathfrak a)^p},
	\]
	while the disk $r<R$ contributes at most $CR^2$. This proves
	\eqref{eq:omega-Lp-bounds}.
	
	Since $|\omega'(r)|=g(r)/r$, the preceding bounds imply
	\[
	\int_0^{2b}|\omega'(r)|r\,\dd r
	\le C\frac b{\log(2b/\mathfrak a)},
	\qquad
	\int_0^{2b}|\omega'(r)|^2r\,\dd r
	\le C\left( \alpha^4+ \frac{1+\log(b/R)}{\log(2b/\mathfrak a)^2} \right).
	\]
	On the support of $\nabla\chi(\cdot/b)$, the harmonic formula also gives
	\[
	|\omega| \le \frac{C}{\log(2b/\mathfrak a)}.
	\]
	Applying the product rule to $\omega_\chi=\omega\chi(\cdot/b)$ proves
	\eqref{eq:omega-gradient-bounds}.
\end{proof}

\section{Fluctuation dynamics}
\label{sec:FluctuationDynamcis}

\subsection{Excitation space}
\label{sec:exc_space}	
We use $Q_t=1-|\varphi_t\rangle\langle\varphi_t|$ and $\cN_0=N-\cN_+$.

To describe the evolution of fluctuations around the condensate $\varphi_t$, we use the excitation map from \cite{LewNamSerSol-15} 
\[
U : L^2(\bR^2)^{\otimes_s N} \to \cF_+
\]
that maps the $N$-body Hilbert space to the \emph{excitation Fock space} $\cF_+^{\leq N}$.  
The latter is the truncated Fock space built over the orthogonal complement of the condensate,
\[
\cF_+^{\leq N} := \bigoplus_{n=0}^N L^2_\perp(\bR^2)^{\otimes_s n},
\qquad
L^2_\perp(\bR^2) := \{ f \in L^2(\bR^2) : \braket{\varphi_t,f} = 0 \}.
\]
The action $U$ on $H_N$ is obtained via the following relations
\begin{align}
	U a^*(f) a(\varphi_t) U^* &= a^*(f)\sqrt{N -\mathcal{N}_+},\label{eq:exc_1} \\
	U a^*(\varphi_t) a(f) U^* &= \sqrt{N -\mathcal{N}_+}\,a(f),\label{eq:exc_1adj} \\
	U a^*(f) a(g) U^* &= a^*(f) a(g),\label{eq:exc_2} \\
	U a^*(\varphi_t) a(\varphi_t) U^* &= N-\mathcal{N}_+ \label{eq:exc_3}
\end{align}
for all $f,g \in \varphi_t^\perp$ and where we have denoted $\mathcal{N}_+= \oplus_{n=0}^N n$ the excitation number operator. In view of these relations, we define
\begin{align*}
	b(f) := a(Qf), \qquad b^*(f) := a^*(Qf),
\end{align*}
that satisfy the commutation relations:
\begin{align}
	[b(f),b^*(g)] = \braket{Qf,g} = \braket{f,Qg},
	\qquad
	[b(f),b(g)] = [b^*(f),b^*(g)] = 0. \label{eq:CCR_b}
\end{align}
We also write, in position representation,  $b_x := b(\delta_x)$ and $b_x^* := b^*(\delta_x)$. With these notations, we have
\begin{align}\label{def:N+}
	\mathcal{N}_{+} =\int\! \dd x\, b_{x}^{*}b_{x}\,,
\end{align}
and we also define
\begin{align}
	\label{eq:K_+}
	\cK_+ := \int\! \dd x \, b^*_x (-\Delta_x)b_x.
\end{align}
We compute products and commutators on $\cF(Q_tL^2)$ before restricting their forms to $\cF_+^{\le N}$. For positive forms $X^*X$, we keep all sectors of $X\Psi$.
In occupation factors we use $m_+=\max\{m,0\}$ and $\sqrt{m_+(m-1)_+\cdots(m-j+1)_+}$.

\subsection{The generator of the fluctuation dynamics} \label{sec:gen_fluc}
The dynamics of the fluctuation vector $\Phi_N = U\Psi_N$ satisfies
\begin{equation} 
	\ii \partial_t \Phi_N = \mathcal{H}_N \Phi_N \, ,
\end{equation}
where the generator $\mathcal{H}_N$ is given by
\begin{equation}\label{eq:def_cHN}
	\mathcal{H}_N = (\ii\partial_t U)U^* + U H_N U^*.
\end{equation}
As computed in \cite{LewNamSch-15}, we have
\begin{equation}\label{eq:iUtU}
	(\ii\partial_t U)U^*
	= a^*(\varphi_t)\,b(\ii\partial_t\varphi_t)
	- \sqrt{N-\cN_+}\,b(\ii\partial_t\varphi_t)
	- b^*(\ii\partial_t\varphi_t)\sqrt{N-\cN_+}
	- \braket{\ii\partial_t\varphi_t,\varphi_t}(N-\cN_+).
\end{equation}
The first term in \eqref{eq:iUtU} has zero form on the excitation space, but is needed in the vector equation. In form identities, $\cH_N$ denotes the remaining part.
Differentiating $U_t^*A_tU_t$ gives
\[
\frac{\dd}{\dd t}\langle\Phi_N,A_t\Phi_N\rangle
=\langle\Phi_N,(\partial_tA_t+\ii[\cH_N,A_t])\Phi_N\rangle.
\]
To compute $U H_N U^*$, we first write it in second quantized form and later apply the rules \eqref{eq:exc_1}--\eqref{eq:exc_3}. Expanding the squares in the definition of $H_N$ \eqref{eq:def_HN}, we find
\begin{align}
	H_N 
	&= \sum_{j=1}^N (-\Delta_j)
	+ \alpha \sum_{j\ne k} \Big(-\ii\nabla_j\!\cdot\!\nabla^\perp w_R(x_j-x_k)
	- \nabla^\perp w_R(x_j-x_k)\!\cdot\!\ii\nabla_j\Big) \nonumber \\
	&\quad + \alpha^2 \sum_{\substack{j,k,l\\ \text{pairwise distinct}}} \nabla^\perp w_R(x_j-x_k)\cdot\nabla^\perp w_R(x_j-x_l)
	+ \alpha^2 \sum_{j\ne k} \big|\nabla^\perp w_R(x_j-x_k)\big|^2. \label{eq:expand_HN}
\end{align}
Defining
\begin{align}\label{eq:def_K}
	\cK 
	&:= \int\!\dx\, a^*_x (-\Delta)_x a_x, \\
	\cW_{\nabla}
	&:= 2 \alpha\int\!\dx\dy\,a_{x}^{\dagger}a_{y}^{\dagger}(-\ii\nabla_{x}) \cdot\nabla^{\perp}w_{R}(x-y)a_{y}a_{x}, \label{eq:def_Wnabla}\\
	\cW_{2B}
	&:= \alpha^{2}\int\!\dx\dy\,a_{x}^{\dagger}a_{y}^{\dagger}\left|\nabla^{\perp}w_{R}(x-y)\right|^{2}a_{y}a_{x}, \label{eq:def:W2B}\\
	\cW_{3B}
	&:= \alpha^{2}\int\!\dx\dy\dz\,a_{x}^{\dagger}a_{y}^{\dagger}a_{z}^{\dagger} W_{3,R}^{\rm sym}(x,y,z)a_{z}a_{y}a_{x} \label{eq:def:W3B}
\end{align}
with
\begin{align}
	W_{3,R}^{\rm sym}(x,y,z)
	&:=\frac13 \bigg( \nabla^{\perp}w_{R}(x-y)\cdot\nabla^{\perp}w_{R}(x-z)\nn\\
	&\hspace{2cm} +\nabla^{\perp}w_{R}(y-x)\cdot\nabla^{\perp}w_{R}(y-z)+\nabla^{\perp}w_{R}(z-x)\cdot\nabla^{\perp}w_{R}(z-y)\bigg), \label{eq:def:W3bsym}
\end{align}
we can write the operator identity on $(L^2(\bR^{2}))^{\otimes_{\mathrm{sym}}N}$
\begin{align*}
	H_N &= \cK + \cW_\nabla + \cW_{3B} + \cW_{2B}.
\end{align*}
To see that $\cW_{\nabla}$, written as in \eqref{eq:def_Wnabla}, corresponds to the second term in \eqref{eq:expand_HN}, note that $\nabla\cdot\nabla^\perp w_R=0$.

\subsection{Renormalized quantities}
\label{sec:renorm}
For the $N$-dependent parameters $R=R_N$ and $b=b_N$, we set
\[
\omega_N:=\omega_{\chi,R_N,b_N}.
\]
Let us define the kernel
\begin{equation}\label{eq:def-k-and-ktilde}
	\widetilde{k}_t(x,y) := N \omega_N(x-y)\varphi_t(x)\varphi_t(y),
	\qquad 
	{k}_t = Q_t^{\otimes 2} \widetilde{k}_t.
\end{equation}
With this, we define the renormalized creation and annihilation operators
\begin{align}
	c_{x} &:=b_{x}+  b^{*}(k_t(x,\cdot)), \label{eq:def_cx}\\
	d_{xy} &:= b_xb_y + k_t(x,y). \label{eq:def_d_xy}
\end{align}
We also define the renormalized excitation number operator
\begin{equation}\label{def:N+ren}
	\mathcal{N}_{\ren} := \mathcal N_+ + \int\! \dd x \dd y\, k_t(x,y)b_{x}^{*}b_{y}^{*}+\hc \,.
\end{equation}
For a symmetric kernel $f$, write
\[
B^*(f)=\int\!\dx\dy f(x,y)b_x^*b_y^*\,,\qquad B(f)=B^*(f)^*.
\]
The renormalized version of the kinetic and interaction potential operators are defined as
\begin{align}\label{def:K+ren}
	\mathcal{K}_{\ren} 
	&:=\int\! \dx\, c_{x}^{*}(-\Delta_{x})c_{x}, \\
	\cW_{2B}^{(4),\ren} 
	&:= \alpha^2 \int\! \dx\dy\, |\nabla^\perp w_R (x-y)|^2 d^*_{xy} d_{xy}.\label{def:W+ren}
\end{align}
We also define 
\begin{align}\label{eq:def_Q2ren}
	Q_{2,\ren} := \frac{1}2\int\! \dx\dy\, \ii \partial_tk_t (x,y) b_x^{*} b_y^{*} + \hc \, .
\end{align}

\subsection{Estimates on the pairing kernel}

In this section, we collect estimates on the pairing kernel $k(x,y) = (Q^{\otimes 2}\widetilde{k})(x,y)$ defined in \eqref{eq:def-k-and-ktilde}. For later purpose, we define $p_t(x,y)$ by
\begin{equation} \label{eq:pointwisebound-k}
	k_t(x,y)=N\varphi_t(x)\varphi_t(y)\omega_N(x-y) + N\varphi_t(x)\varphi_t(y) p_t(x,y)
\end{equation}
that is
\begin{equation}
	p_t(x,y) 
	:= - (\omega_N*|\varphi_t|^2)(x) -(\omega_N*|\varphi_t|^2)(y) +\iint\omega_N(u-v)|\varphi_t(u)|^2|\varphi_t(v)|^2\,\dd u\dd v \label{eq:def_p}.
\end{equation}
By Lemma~\ref{lem:omega-kernel-bounds}, we find the point-wise bound
\begin{equation}\label{eq:pointwisebound-ktilde}
	\begin{aligned}
		|\widetilde k_t(x,y)| \le N|\varphi_t(x)\varphi_t(y)| \Bigg( \mathds{1}_{\{|x-y|<R\}} +\frac{\log(2b/|x-y|)}{\log(2b/\mathfrak a)} \mathds{1}_{\{R\le |x-y|\le 2b\}} \Bigg).
	\end{aligned}
\end{equation}
and also using the H\"older and Sobolev inequalities
\begin{equation} \label{eq:est_p_Linfty}
	\|p_t\|_{L^\infty(\bR^4)}+\|\partial_t p_t\|_{L^\infty(\bR^4)} \leq C_{\varphi_t}\left(\frac{b^2}{\log(2b/\mathfrak a)}+R^2\right).
\end{equation}
For $R=\e^{-\kappa N}$ and $b=N^{-\gamma}$ with fixed $\kappa,\gamma>0$, we therefore have
\begin{equation}\label{eq:projected-k-pointwise}
	|k_t(x,y)|\lesssim |\varphi_t(x)\varphi_t(y)|\left(N\mathds{1}_{\{|x-y|<R\}}+\log\frac{2b}{|x-y|}\mathds{1}_{\{R\leq|x-y|\leq2b\}}+b^2\right).
\end{equation}
In particular,
\begin{align}
	\int|k_t(x,y)|^2\,\dd y&\lesssim b^2|\varphi_t(x)|^2,\label{eq:k-row-weighted}\\
	\int|\nabla^\perp w_R(x-y)||k_t(x,y)|^2\,\dd x&\lesssim (N^2R+b)|\varphi_t(y)|^2.\label{eq:k-magnetic-weighted}
\end{align}
To prove the second estimate, we split the integral into $|x-y|<R$ and $R\leq|x-y|\leq2b$ and use $\int_0^{2b}\log^2(2b/r)\,\dd r=4b$. The term containing $b^2$ is bounded using $\||\nabla^\perp w_R|*|\varphi_t|^2\|_\infty\lesssim1$. The same bounds hold for $\widetilde k_t$.

\begin{lemma}\label{lem:pair-kernel-time-regularity}
	Assume \eqref{eq:CSS-growth}, $R=\e^{-\kappa N}$ and $b=N^{-\gamma}$, for fixed $\beta,\kappa,\gamma>0$ and all sufficiently large $N$, independently of $t$. Then, for $j=0,1$ and $\ell=1,2$, we have
	\begin{align}
		\|\partial_t^jk_t\|_{\HS}+\|\partial_t^j\widetilde k_t\|_{\HS}&\le C_{\varphi_t}b,\label{eq:time-k-HS}\\
		\|\partial_t^jk_t\|_{\op}+\|\partial_t^j\widetilde k_t\|_{\op}&\le C_{\varphi_t}b^2,\label{eq:time-k-op}\\
		\sup_x\int\left(|\partial_t^jk_t(x,y)|^2+|\partial_t^j\widetilde k_t(x,y)|^2\right)\,\dd y&\le C_{\varphi_t}b^2,\label{eq:time-k-row}\\
		\|\nabla_\ell\partial_t^jk_t\|_{\HS}+\|\nabla_\ell\partial_t^j\widetilde k_t\|_{\HS}&\le C_{\varphi_t}\sqrt N,\label{eq:time-k-gradient-HS}\\
		\|\nabla_\ell\partial_t^jk_t\|_{\op}+\|\nabla_\ell\partial_t^j\widetilde k_t\|_{\op}&\le C_{\varphi_t}b,\label{eq:time-k-gradient-op}\\
		\sup_x\int\left(|\nabla_2\partial_t^jk_t(x,y)|^2+|\nabla_2\partial_t^j\widetilde k_t(x,y)|^2\right)\,\dd y&\le C_{\varphi_t}N,\label{eq:time-k-gradient-row}
	\end{align}
	where $C_{\varphi_t}$ is independent of $N$ but depends polynomially on $\|\varphi_t\|_{H^4(\bR^2)}$.
	Moreover,
	\begin{equation}\label{eq:time-k-second-HS}
		\|\partial_t^2k_t\|_{\HS}+\|\partial_t^2\widetilde k_t\|_{\HS}\le C_{\varphi_t}b.
	\end{equation}
	The same bounds hold with $\partial_tk_t$ replaced by $Q_t^{\otimes2}\partial_tk_t$.
\end{lemma}

\subsection{Notations, typical estimates and tricks}

Before throwing us into the battle, we would like to set some notational rules and discuss some observations that are common in the estimate of many error terms.
\begin{enumerate}
	\item We will denote by $C>0$ a constant that is independent of $N$ and on $\varphi_t$, its value will change from line to line. We will denote by $C_{\varphi_t}$ a constant that satisfies $$C_{\varphi_t} \leq C \|\varphi_t\|_{H^{4}(\bR^2)}^k,$$ for some $k\geq 0$. We say that it depends polynomially on $ \|\varphi_t\|_{H^{4}(\bR^2)}$. Constants may also depend on the fixed parameters $\beta,\kappa,\gamma$.
	
	\item We will use the notation $\cE$ (possibly with subscripts when we want to refer to some specific terms) for error terms that satisfy the estimates 
	\begin{align}\label{eq:error:global}
		\pm\cE,\quad \pm \bigg(\partial_t\cE + \ii[\cE,Q_{2,\ren}]\bigg),\quad \pm\ii[\cE,\cN_{\ren}]
		\leq\eta(\cK_\ren+\cW_{2B}^{(4),\ren})+C_{\eta}(\cN_++|\log b|).
	\end{align}
	where $\eta>0$ and $C_{\eta}>0$ does not depend on $N$ and depends polynomially on $\|\varphi_t\|_{H^{4}(\bR^2)}$. In particular, its value will change from line to line.
	
	\item  We will also often write, for $A$ and $B$ self-adjoint operators on $\cF$
	\begin{align*}
		A\lesssim B, \qquad \textrm{ for } \quad 
		A \leq C_{\varphi_t} B \, ,
	\end{align*}
	where $C_{\varphi_t}$ only depends polynomially on  $\|\varphi_t\|_{H^{4}(\bR^2)}$.

	\item Note that on $\mathcal F_+$, we have
	\begin{align}
		\partial_t b_x
		=-\varphi_t(x)b(\partial_t\varphi_t).
		\label{eq:pt_bx}
	\end{align}
	We use the adjoint after restriction on the other side. In particular, $\partial_t\cN_+=0$ as a form on the excitation space.
	\item The quadratic shift $Q_{2,\ren}$ allows to control time derivative of some error terms expressed with the renormalized variables. Its role, which is only apparent in Lemma \ref{lem:W_2b}, is to cancel out the contribution from $\partial_t k_t$ in the renormalized variables, namely
	\begin{align*}
		\partial_t c_x + i[c_x,Q_{2,\ren}] \simeq 
		\partial_t d_{xy}+\ii[d_{xy},Q_{2,\ren}] \simeq 0.
	\end{align*}
\end{enumerate}

\subsection{Apriori estimates on renormalized quantities}

Recall the definition of $\cK_\ren \!=\! \int\!\dx\, c^*_x (-\Delta_x) c_x$ in \eqref{def:K+ren}, where $c^*_x = b^*_x + b(k_t(x,\cdot))$, expanding the product $c^*_xc_x$, we obtain
\begin{align}
	\mathcal K_+ = \mathcal K_{\ren} &+ \int\! \dd x\dd y\, (\Delta_1 k_t)(x,y)b_x^*b_y^* +\hc \nn\\
	& - \int\! \dd x\, b^*(\nabla_1k_t(x,\cdot)) b(\nabla_1k_t(x,\cdot)) - \|Q_t\nabla_1k_t\|_{\HS}^2.
	\label{eq:K-ren-exact}
\end{align}
Recall the definition of $\cW_{2B}^{(4),\ren}$ is defined in \eqref{def:W+ren}. We have
\begin{align}
	\cW_{2B}^{(4),\ren} 
	= \cW_{2B}^{(4)} &+ \alpha^2 \int\! \dd x\dd y\, |\nabla^\perp w_R(x-y)|^2 k_t(x,y)b_x^*b_y^* +\hc \nn\\
	& + \alpha^2 \int |\nabla^\perp w_R(x-y)|^2 |k_t(x,y)|^2\,\dd x\dd y.
	\label{eq:W4-ren-exact}
\end{align}
Using $\widetilde k_t=N\omega_N\varphi_t\otimes\varphi_t$ and $k_t=Q_t^{\otimes2}\widetilde k_t$, we write
\begin{align*}
	\mathcal K_+ 
	= \mathcal K_\ren &+ N\int\!\dd x\dd y\,(\Delta\omega_N)(x-y)\varphi_t(x)\varphi_t(y)b_x^*b_y^*+\hc\\
	&+N^2\int \big((\Delta\omega_N)\omega_N\big)(x-y)|\varphi_t(x)|^2|\varphi_t(y)|^2\,\dd x\dd y+\mathcal E_{\mathcal K_\ren}
\end{align*}
with
\begin{align}\label{eq:E_K_ren}
	\mathcal E_{\mathcal K_\ren}
	&=-\int\!\dd x\,b^*(\nabla_1k_t(x,\cdot))b(\nabla_1k_t(x,\cdot))\nn\\
	&\quad+N\int\!\dd x\dd y\,\bigg(2(\nabla\omega_N)(x-y)\cdot\nabla\varphi_t(x)+\big(\omega_N(x-y)+p_t(x,y)\big)\Delta\varphi_t(x)\bigg)\varphi_t(y)b_x^*b_y^*+\hc\nn\\
	&\quad+N^2\int p_t(x,y)(\Delta\omega_N)(x-y)|\varphi_t(x)|^2|\varphi_t(y)|^2\,\dd x\dd y\nn\\
	&\quad-N^2\int\big(\omega_N(x-y)+p_t(x,y)\big)^2|\nabla\varphi_t(x)|^2|\varphi_t(y)|^2\,\dd x\dd y.
\end{align}
Here $\nabla_1$ acts on the first variable and $p_t$ is defined in \eqref{eq:def_p}. We used $b^*(\varphi_t)=0$ and $\int(\omega_N(x-y)+p_t(x,y))|\varphi_t(y)|^2\,\dd y=0$.
Note the last term coming from $[b_x,b^*_y] = Q(x,y) = \delta_{x,y} - \varphi_t(x)\overline{\varphi_t(y)}$. Similarly, we have
\begin{align}
	\cW_{2B}^{(4)} = \cW_{2B}^{(4),\ren} 
	& - \alpha^2 N \int\! \dd x \dd y\, |\nabla^\perp w_R (x-y)|^2 \omega_N(x-y) \varphi_t(x)\varphi_t(y) b^*_xb^*_y + \hc \nn \\
	& - \alpha^2 N^2 \int |\nabla^\perp w_R (x-y)|^2 (\omega_N (x-y))^2 |\varphi_t(x)|^2 |\varphi_t(y)|^2 \dd x \dd y + \cE_{\cW^{(2B,\ren)}_4} \, ,\label{eq:def:W_2b_ren}
\end{align}
where
\begin{align}
	\cE_{\cW^{(2B,\ren)}_4} 
	&= - \alpha^2 N \int\! \dd x \dd y\, |\nabla^\perp w_R (x-y)|^2 p_t(x,y) \varphi_t(x)\varphi_t(y) b^*_xb^*_y + \hc \nn \\
	&\quad + \alpha^2 N^2 \int |\nabla^\perp w_R (x-y)|^2 |\varphi_t(x)|^2 |\varphi_t(y)|^2 (-|p_t(x,y)|^2- 2 \omega_N (x-y) p_t(x,y)) \dd x \dd y.\label{eq:def_E_W4ren}
\end{align}

\begin{lemma}[Renormalized-number comparison]\label{lem:Nren}
	Assume $R=\e^{-\kappa N}$ and $b=N^{-\gamma}$, for some $\kappa,\gamma>0$, then
	\begin{align}
		&\pm(\cN_{\ren}-\cN_+) \leq C(\|\varphi_0\|_{H^1}) b (\cN_++1) \label{eq:Nren-comparison-sharp1} \\
		& \pm Q_{2,\ren},\, \pm\partial_tQ_{2,\ren},\, \pm\partial_t\cN_{\ren}\le C_{\varphi_t}b(\cN_++1),\label{eq:Nren-comparison-sharp2}
	\end{align}
	where $C(\|\varphi_0\|_{H^1})$ only depends on $\|\varphi_0\|_{H^1}$ and $C_{\varphi_t}$ depends polynomially on $\|\varphi_t\|_{H^4(\bR^2)}$.
\end{lemma}

\begin{proof}[Proof of Lemma~\ref{lem:Nren}]
	We have
	\begin{align*}
		\pm(\mathcal N_{\ren}-\mathcal N_+)
		&=\pm\iint\!\dx\dy\, k_t(x,y)b_x^*b_y^*+\hc
		\le C\|k_t\|_{\HS}(\cN_++1).
	\end{align*}
	Young's inequality and Proposition~\ref{prop:CSS-H1} give
	\[
	\|k_t\|_{\HS}\le N\|\omega_N\|_2\|\varphi_t\|_4^2\le C(\|\varphi_0\|_{H^1})b.
	\]
	The other bounds follow similarly from \eqref{eq:pt_bx} and Lemma~\ref{lem:pair-kernel-time-regularity}.
\end{proof}

\begin{lemma}\label{lem:apriori}
	Assume $R=\e^{-\kappa N}$ and $b=N^{-\gamma}$, for some $\kappa,\gamma>0$, then on $\cF^{\leq N}_+$, it holds
	\begin{align}
		\cK_+& \lesssim \cK_{\ren}  + N ,\label{eq:apriori_3}\\
		\cW_{2B}^{(4)} &\lesssim \cK_\ren + \cW_{2B}^{(4),\ren} + N.\label{eq:apriori_1} 
	\end{align}
	Moreover, for all $\eta>0$, 
	\begin{align}
		\frac{\cN_+-1}{N}\cK_+ &\leq \Big(1+\eta + \frac{1}{N}\Big)\cK_{\ren} + C_{\varphi_t}(1+\eta^{-1})(\cN_++1) \label{eq:apriori_2} 
	\end{align}
\end{lemma}

\begin{proof}
	We start with \eqref{eq:apriori_3}. From \eqref{eq:K-ren-exact}, we integrate by part
	\[
	\int\!\dd x \dd y\, (\Delta_1 k_t)(x,y)b_x^*b_y^* = - \int\!\dd x \dd y\, \nabla_1 k_t(x,y)\nabla_xb^*_x b^*_y 
	\]
	and use the Cauchy--Schwarz inequality, to obtain
	\begin{equation*}
		\cK_+ \leq \cK_{\ren} + \frac{1}{2} \cK_+ + C\int\!\dd x\, b(\nabla_1k_t(x,\cdot))b^*(\nabla_1k_t(x,\cdot))
	\end{equation*}
	from which we have
	\begin{align*}
		\cK_+ 
		&\leq 2 \cK_{\ren} + C\int\!\dd x \big(\|\nabla_1k_t(x,\cdot)\|_{L^2(\bR^2)}^2+ b^*(\nabla_1k_t(x,\cdot))b(\nabla_1k_t(x,\cdot))\big)  \\
		&\leq 2\cK_{\ren} + C\|\nabla_1 k_t\|_{\rm HS}^2  + \|\nabla_1k_t\|_{\op}^2 \cN_+ \\
		&\lesssim \cK_{\ren} + N \, ,
	\end{align*}
	where we used the estimates on $k_t$ from Lemma~\ref{lem:pair-kernel-time-regularity}.
	
	Let us prove \eqref{eq:apriori_1}, recall the expression of $\cW_{2B}^{(4),\ren}$ from \eqref{eq:W4-ren-exact}. From the \CS, we obtain
	\begin{align*}
		\cW_{2B}^{(4)} & \leq C \cW_{2B}^{(4),\ren} + C\alpha^2
		\int |\nabla^\perp w_R(x-y)|^2 |k_t(x,y)|^2\,\dd x\dd y
	\end{align*}
	The second term is bounded by $C_{\varphi_t}N$ using \eqref{eq:projected-k-pointwise} and Lemma~\ref{lem:KR2-Linfty}.
	
	We now prove \eqref{eq:apriori_2}. Using $\cN_+ b_x^* = b_x^*(\cN_++1)$, we have
	\[
	\frac{\cN_+-1}{N}\cK_+ = \int\!\dd x\, (\nabla b_x)^* \frac{\cN_+}{N} \nabla b_x\,.
	\]
	Thus, for every $\delta>0$,
	\begin{align}
		\frac{\cN_+-1}{N}\cK_+
		&\le (1+\delta) \int\!\dd x\, (\nabla c_x)^* \frac{\cN_+}{N} \nabla c_x + (1+\delta^{-1}) \int\!\dd x\, b(\nabla_1k_t(x,\cdot)) \frac{\cN_+}{N} b^*(\nabla_1k_t(x,\cdot)) \,.
		\label{eq:weighted-kinetic-completion}
	\end{align}
	The second term above can be rewritten using $b_x\cN_+=(\cN_++1)b_x$ and the CCR \eqref{eq:CCR_b} and bounded as
	
	\[
	\int\!\dx\, b(\nabla_1k_t(x,\cdot))\frac{\cN_+}{N}b^*(\nabla_1k_t(x,\cdot))
	\le C_{\varphi_t}(\cN_++1),
	\]
	where we used the estimates on $k_t$ from Lemma~\ref{lem:pair-kernel-time-regularity} to obtain the last inequality.
	It remains to control the first term in \eqref{eq:weighted-kinetic-completion}. We note that $c_x\cF^{\le N}\subset\cF^{\le N+1}$ and obtain
	\begin{equation}\label{eq:weighted-c-ren}
		\int\!\dx\,(\nabla c_x)^*\frac{\cN_+}{N}\nabla c_x\le\frac{N+1}{N}\cK_{\ren}.
	\end{equation}
	The same argument without the number weight gives
	\begin{equation}\label{eq:kinetic-over-N}
		\frac{\cK_+}{N}\le\frac2N\cK_{\ren}+C_{\varphi_t}(\cN_++1).
	\end{equation}
\end{proof}

\subsection{Uniform estimates on $\cK_+$ and $\cW_{2B}$}

\begin{proposition}\label{prop:uniform-bare}
	Let $H_n$ be the $n$-particle Hamiltonian in \eqref{eq:def_HN}, and let
	\[
	\cK_n=\sum_{i=1}^n(-\Delta_{x_i}),\qquad
	\cW_{2B,n}=\alpha^2\sum_{i\ne j}|\nabla^\perp w_R(x_i-x_j)|^2.
	\]
	There exists $C>0$ such that, for all $n\ge1$, $R>0$ and $\alpha\in\bR$,
	\begin{equation}\label{eq:uniform-bare}
		\bigg(\frac12-|\alpha|\bigg)\cK_n+\cW_{2B,n}\le C(1+\alpha^2n^2)H_n
	\end{equation}
	as quadratic forms on $H^1_{\rm sym}(\bR^{2n})$.
\end{proposition}

\begin{proof}
The idea of the proof is to separate the
contribution of isolated pairs in the vector potential before expanding
the magnetic square. This allows us to control the isolated-pair current
by relative angular momentum and the remaining singular terms by
three-body estimates combined with the diamagnetic inequality. 

For $i\ne j$, let $\rho_{ij}=x_i-x_j$, $\zeta_{ij}=(x_i+x_j)/2$ and
	\[
	\chi_{ij}=\prod_{\ell\ne i,j}\mathds{1}\big(|x_\ell-\zeta_{ij}|>2|\rho_{ij}|\big).
	\]
	If $\chi_{ij}=1$, then $|x_\ell-x_i|>3|\rho_{ij}|/2$ for every $\ell\ne i,j$. Thus $x_j$ is the unique nearest neighbor of $x_i$, and $\sum_{j\ne i}\chi_{ij}\le1$.
	
	Let $H_{n,\rm iso}$ be the quadratic form obtained by replacing $\nabla^\perp w_R(\rho_{ij})$ by $\chi_{ij}\nabla^\perp w_R(\rho_{ij})$ in \eqref{eq:def_HN}. Since $\chi_{ij}\chi_{ik}=0$ for $j\ne k$, expanding the squares gives
	\[
	H_{n,\rm iso}=\cK_n+\cW_{\nabla,\rm iso}
	+\alpha^2\sum_{i\ne j}\chi_{ij}|\nabla^\perp w_R(\rho_{ij})|^2,
	\]
	where $\cW_{\nabla,\rm iso}$ is the first-order term. We first show that
	\begin{equation}\label{eq:W_nabla_iso_est}
		\pm\cW_{\nabla,\rm iso}\le|\alpha|\cK_n.
	\end{equation}
	Let $\theta_{ij}$ be the angular variable of $\rho_{ij}$. At fixed $\zeta_{ij}$ and $x_\ell$, $\ell\ne i,j$, the cutoff $\chi_{ij}$ is independent of $\theta_{ij}$. Exchanging $x_i$ and $x_j$ sends $\theta_{ij}$ to $\theta_{ij}+\pi$. Hence a symmetric $\Psi$ has only angular modes $m\in2\bZ$, for which $2|m|\le m^2$. Symmetrizing in $i,j$, we obtain
	\begin{align*}
		|\langle\cW_{\nabla,\rm iso}\rangle_\Psi|
		&\le |\alpha|\sum_{i\ne j}\left|\int\frac{\chi_{ij}}{|\rho_{ij}|_R^2}
		\overline{\Psi}\,(-2\ii\partial_{\theta_{ij}})\Psi\right|\\
		&\le |\alpha|\sum_{i\ne j}\int\chi_{ij}\frac{|\partial_{\theta_{ij}}\Psi|^2}{|\rho_{ij}|^2}
		\le |\alpha|\sum_{i\ne j}\int\chi_{ij}|\nabla_{\rho_{ij}}\Psi|^2.
	\end{align*}
	Since $\nabla_{\rho_{ij}}=(\nabla_{x_i}-\nabla_{x_j})/2$ and $\chi_{ij}=\chi_{ji}$,
	\[
	\sum_{i\ne j}\int\chi_{ij}|\nabla_{\rho_{ij}}\Psi|^2
	\le \sum_i\int|\nabla_{x_i}\Psi|^2\sum_{j\ne i}\chi_{ij}
	\le \langle\cK_n\rangle_\Psi.
	\]
	This proves \eqref{eq:W_nabla_iso_est}, and hence
	\begin{equation}\label{eq:H_Niso_K}
		H_{n,\rm iso}\ge (1-|\alpha|)\cK_n
		+\alpha^2\sum_{i\ne j}\chi_{ij}|\nabla^\perp w_R(\rho_{ij})|^2.
	\end{equation}
	
	We now estimate the contribution from $1-\chi_{ij}$. By the Cauchy--Schwarz inequality,
	\[
	H_{n,\rm iso}\le 2H_n+2\alpha^2\sum_i
	\bigg|\sum_{j\ne i}(1-\chi_{ij})\nabla^\perp w_R(\rho_{ij})\bigg|^2.
	\]
	If $\chi_{ij}=0$, then $|\rho_{ik}|\le3|\rho_{ij}|$ for some $k\ne i,j$. Using $|\nabla^\perp w_R(\rho_{ij})|\le|\rho_{ij}|^{-1}$, we find
	\[
	(1-\chi_{ij})|\nabla^\perp w_R(\rho_{ij})|^2
	\le 3\sum_{k\ne i,j}\frac{1}{|\rho_{ij}||\rho_{ik}|}.
	\]
	This bounds the diagonal terms in the square. The terms with $j\ne k$ are bounded by $1/(|\rho_{ij}||\rho_{ik}|)$. Combining these estimates with \eqref{eq:H_Niso_K}, we obtain
	\[
	(1-|\alpha|)\cK_n+\cW_{2B,n}
	\le 2H_n+C\alpha^2\sum_{\substack{i,j,k\\\rm distinct}}\frac{1}{|\rho_{ij}||\rho_{ik}|}.
	\]
	
	For fixed $x_i$, the fractional Hardy inequality in $x_j$ and $x_k$ gives
	\[
	\frac{1}{|\rho_{ij}||\rho_{ik}|}
	\le C|\nabla_{x_j}||\nabla_{x_k}|
	\le C(-\Delta_{x_j}-\Delta_{x_k})
	\]
	as quadratic forms. Applying this bound to $|\Psi|$ and summing over $i,j,k$, we find
	\[
	\sum_{\substack{i,j,k\\\rm distinct}}\int\frac{|\Psi|^2}{|\rho_{ij}||\rho_{ik}|}
	\le Cn^2\langle\cK_n\rangle_{|\Psi|}
	\le Cn^2\langle H_n\rangle_\Psi,
	\]
	where the last inequality follows from the diamagnetic inequality. This proves \eqref{eq:uniform-bare}.
\end{proof}

For $\alpha=\beta/N$ and $n\le N$, we have $\alpha^2n^2\le\beta^2$. Hence, for each fixed $\beta\in\bR$ and all sufficiently large $N$, \eqref{eq:uniform-bare} gives
\[
H_n\ge c_\beta(\cK_n+\cW_{2B,n})
\]
on $(Q_t L^2(\bR^2))^{\otimes_{\rm sym}n}$, with $c_\beta>0$ independent of $n$, $N$ and $R$.

\section{Proof of Theorem~\ref{thm:main}}

\begin{proposition}\label{prop:global_estimates}
	Let $\beta\in\bR$, $\varphi_0\in H^4(\bR^2)$, $R=\e^{-\kappa N}$ and $b=N^{-\gamma}$ for some $\kappa>0$ and $\gamma\geq1$. We have, for all sufficiently large $N$, 
	\begin{align} \label{eq:main:prop}
		\cH_N 
		= N\cE_{\beta,\kappa}[\varphi_t]-N\braket{\ii\partial_t\varphi_t,\varphi_t}+\cK_\ren+\cW_{2B}^{(4),\ren}+\cE,
	\end{align}
	where $\cE$ satisfies
	\begin{align}\label{eq:error:prop_global}
		\pm\cE,\quad \pm \bigg( \partial_t\cE + \ii[\cE,Q_{2,\ren}]\bigg),\quad
		\pm\ii[\cE,\cN_{\ren}] &\leq C_{\varphi_t}(\cK_\ren+\cW_{2B}^{(4),\ren}+\cN_++1+\log N),
	\end{align}
	For each $\eta>0$ and all sufficiently large $N$, we also have on $\cF_+^{\le N}$
	\begin{equation}\label{eq:error:prop_global_0}
		\pm\big(\cE-\cW_\nabla^{(4)}-\cW_{3B}^{(6)}\big)
		\le \eta\big(\cK_\ren+\cW_{2B}^{(4),\ren}\big)+C_{\eta,\varphi_t}(\cN_++1+\log N).
	\end{equation}
	
	Moreover, for all $t\geq 0$,
	\begin{align}
		&\pm\bigg(\partial_t\big(\cH_N-N\cE_{\beta,\kappa}[\varphi_t]+N\braket{\ii\partial_t\varphi_t,\varphi_t}\big)+\ii[\cH_N,Q_{2,\ren}]\bigg)
		\nonumber \\
		&\qquad\qquad\qquad\qquad\qquad\qquad\qquad\qquad\qquad\qquad \leq C_{\varphi_t}(\cK_\ren+\cW_{2B}^{(4),\ren}+\cN_++1+\log N), \label{eq:prop:comm1}
	\end{align}
	and
	\begin{align} 
		\pm\ii[\cH_N,\cN_\ren]
		\leq C_{\varphi_t}(\cK_\ren+\cW_{2B}^{(4),\ren}+\cN_++1+\log N). \label{eq:prop:comm2}
	\end{align}
\end{proposition}

The proof of Proposition~\ref{prop:global_estimates} is given in Section~\ref{sec:AnalysisFluctuations}. We use it to prove Theorem~\ref{thm:main}.

We first prove the estimate for smooth initial states and then extend it to the stated initial data by approximation in the quadratic-form norm of $H_N$.

The main argument is to apply the Grönwall lemma on the expectation value of this quantity
\begin{equation}\label{eq:main-A}
	\cA(t):=\cH_N-N\cE_{\beta,\kappa}[\varphi_t]+N\braket{\ii\partial_t\varphi_t,\varphi_t}+Q_{2,\ren}+\mathcal{C}(t)(\cN_\ren+1+\log N),
\end{equation}
which, by the above proposition, controls $\cN_+$, $\cK_\ren$ and $\cW_{2B}^{(4),\ren}$ for a well chosen function $\mathcal{C}(t)$. Indeed, let us first recall that, from Lemma~\ref{lem:Nren} with $b=N^{-1}$, we have
\begin{align}\label{eq:main-number-comparison}
	\pm(\cN_\ren-\cN_+) &\leq \frac{C(\|\varphi_0\|_{H^1})}{N}(\cN_++1) \\ 
	\pm Q_{2,\ren} &\leq\frac{C_{\varphi_t}}{N}(\cN_++1).
\end{align}

On the $n$-excitation sector, the quadratic form of $H_n$ with $\alpha=\beta/N$ is given by
\[
\cK_++\cW_{2B}^{(4)}+\cW_\nabla^{(4)}+\cW_{3B}^{(6)}.
\]
Since $\alpha^2n^2\le\beta^2$, Proposition~\ref{prop:uniform-bare} gives, for all sufficiently large $N$,
\[
\cW_\nabla^{(4)}+\cW_{3B}^{(6)}
\ge -(1-c_\beta)\big(\cK_++\cW_{2B}^{(4)}\big),
\]
where $0<c_\beta<1$ is independent of $n$ and $N$. On the other hand, by \eqref{eq:est_W_nabla} and $\cW_{3B}^{(6)}\ge0$, we have on the same sector
\[
\cW_\nabla^{(4)}+\cW_{3B}^{(6)}\ge -\frac{|\beta|n}{2N}\cK_+.
\]
Let $f(n)=\min\{1-c_\beta,|\beta|n/(2N)\}$ for $n\ge0$. Since all four terms commute with $\cN_+$ and $\cW_{2B}^{(4)}\ge0$, the two bounds give
\[
\cW_\nabla^{(4)}+\cW_{3B}^{(6)}
\ge -f(\cN_+)\big(\cK_++\cW_{2B}^{(4)}\big).
\]

We now estimate the right-hand side using \eqref{eq:def_cx} and \eqref{eq:def_d_xy}. Moving $f(\cN_+)$ past the annihilation operators, we find
\begin{align*}
	f(\cN_+)\cK_+
	&=\int\!\dx\,(\nabla b_x)^*f(\cN_++1)\nabla b_x,\\
	f(\cN_+)\cW_{2B}^{(4)}
	&=\alpha^2\int\!\dx\dy\,|\nabla^\perp w_R(x-y)|^2(b_xb_y)^*f(\cN_++2)b_xb_y.
\end{align*}
We insert $b_x=c_x-b^*(k_t(x,\cdot))$ and $b_xb_y=d_{xy}-k_t(x,y)$. Using $f\le1-c_\beta$ for the terms containing $c_x$ and $d_{xy}$, we obtain, for every $\eta>0$,
\begin{align*}
	f(\cN_+)\big(\cK_++\cW_{2B}^{(4)}\big)
	&\le (1+\eta)(1-c_\beta)\big(\cK_\ren+\cW_{2B}^{(4),\ren}\big)\\
	&\quad +(1+\eta^{-1})f(\cN_++2)\bigg(\int\!\dx\,b(\nabla_1k_t(x,\cdot))b^*(\nabla_1k_t(x,\cdot))\\
	&\hspace{46mm}+\alpha^2\int\!\dx\dy\,|\nabla^\perp w_R(x-y)|^2|k_t(x,y)|^2\bigg).
\end{align*}
Here the kinetic error also carries $f(\cN_++2)$ because $f(\cN_++1)b^*(g)=b^*(g)f(\cN_++2)$. By the CCR and \eqref{eq:time-k-gradient-HS}--\eqref{eq:time-k-gradient-op}, the first integral is bounded by
\[
\|\nabla_1k_t\|_{\HS}^2+\|\nabla_1k_t\|_{\op}^2\cN_+
\le C_{\varphi_t}(N+b^2\cN_+).
\]
The second integral, including $\alpha^2$, is bounded by $C_{\varphi_t}N$ as in the proof of Lemma~\ref{lem:apriori}. Since $\cN_+\le N$ and $Nf(\cN_++2)\le |\beta|(\cN_++2)/2$, we conclude that
\[
f(\cN_+)\big(\cK_++\cW_{2B}^{(4)}\big)
\le (1+\eta)(1-c_\beta)\big(\cK_\ren+\cW_{2B}^{(4),\ren}\big)+C_{\eta,\varphi_t}(\cN_++1).
\]

Combining this with \eqref{eq:main:prop} and \eqref{eq:error:prop_global_0}, the coefficient of $\cK_\ren+\cW_{2B}^{(4),\ren}$ in the lower bound is
\[
1-\eta-(1+\eta)(1-c_\beta)=c_\beta-\eta(2-c_\beta).
\]
Choosing $\eta>0$ such that $\eta(2-c_\beta)\le c_\beta/2$ and using \eqref{eq:main-number-comparison} in \eqref{eq:main-A}, we obtain
\begin{equation}\label{eq:main-energy-lower}
	\cA(t)\ge \frac{c_\beta}{2}\big(\cK_\ren+\cW_{2B}^{(4),\ren}\big)
	+\bigg(\mathcal C(t)\bigg(1-\frac{C(\|\varphi_0\|_{H^1})}{N}\bigg)-C_{\eta,\varphi_t}\bigg)(\cN_++1+\log N).
\end{equation}
Thus, for $N$ sufficiently large, we choose $\mathcal C(t)$ such that
\begin{equation}\label{eq:cond_Ct}
	\mathcal C(t)\ge \frac{1+C_{\eta,\varphi_t}}{1-N^{-1}C(\|\varphi_0\|_{H^1})}.
\end{equation}
It follows from \eqref{eq:main-energy-lower} that
\begin{equation}\label{eq:main-energy-control}
	\cK_\ren+\cW_{2B}^{(4),\ren}+\cN_++1+\log N\le \frac{2}{c_\beta}\cA(t).
\end{equation}
In particular, $\langle\cA(t)\rangle_{\Phi_N}\ge0$.

\medskip

We now compute its  time derivative, using the form differentiation identity after \eqref{eq:iUtU}, we obtain
\begin{align*}
	\frac{\dd}{\dd t}\braket{\cA(t)}_{\Phi_N}
	&=\braket{\partial_t\cA(t)+\ii[\cH_N,\cA(t)]}_{\Phi_N}\\
	&=\left\langle\partial_t\big(\cH_N-N\cE_{\beta,\kappa}[\varphi_t]+N\braket{\ii\partial_t\varphi_t,\varphi_t}\big)+\ii[\cH_N,Q_{2,\ren}]\right\rangle_{\Phi_N}\\
	&\quad +\mathcal{C}(t)\braket{\partial_t\cN_\ren+\ii[\cH_N,\cN_\ren]}_{\Phi_N} +\braket{\partial_tQ_{2,\ren}}_{\Phi_N} \\
	&\quad + \mathcal{C}'(t) \braket{\cN_\ren + 1 + \log N}_{\Phi_N}
\end{align*}
The first and second expectations are controlled using Proposition~\ref{prop:global_estimates} and Lemma~\ref{lem:Nren} for the expectations of $\partial_t \cN_\ren$ and $\partial_t Q_{2,\ren}$. For the last line, we use again \eqref{eq:main-number-comparison} to bound $\cN_{\ren}$ in terms of $\cN_+$, we find
\begin{align*}
	\frac{\dd}{\dd t}\braket{\cA(t)}_{\Phi_N}
	&\leq C_{\varphi_t} (1+\mathcal{C}(t) + \mathcal{C}'(t))\braket{\cK_\ren+\cW_{2B}^{(4),\ren}+\cN_++1+\log N}_{\Phi_N}\\
	&\leq C_{\eta} C_{\varphi_t} (1+\mathcal{C}(t) + \mathcal{C}'(t))  \braket{\cA(t)}_{\Phi_N}.
\end{align*}
Now we use that for some $k\geq 1$, $C_{\varphi_t} \leq C \|\varphi_t\|_{H^4(\bR^2)}^k \leq c_{\varphi_0}\e^{c_{\varphi_0} t}$ which follows from Proposition~\ref{prop:CSS-growth}. The constant $c_{\varphi_0}$ may change from line to line but depends on $\varphi_0$ only through its $H^4$ norm. Therefore, taking $\mathcal{C}(t)$ of the form $c_{\varphi_0}\e^{c_{\varphi_0} t}$, we have that \eqref{eq:cond_Ct} is satisfied for $N$ large enough and find that
\begin{align}\label{eq:main-gronwall}
	\braket{\cA(t)}_{\Phi_N} \leq c_{\varphi_0} \exp(\exp(c_{\varphi_0}t))\braket{\cA(0)}_{\Phi_{N,0}} .
\end{align}

\medskip

It remains to estimate $\braket{\cA(0)}_{\Phi_{N,0}}$ in terms of $\epsilon_{1,N}$ and $\epsilon_{2,N}$. Using \eqref{eq:iUtU} in \eqref{eq:main-A}, we find
\begin{align*}
	\braket{\cA(0)}_{\Phi_{N,0}}
	&=\braket{H_N}_{\Psi_{N,0}}-N\cE_{\beta,\kappa}[\varphi_0]-2\Re\braket{b^*(\ii\partial_t\varphi_0)\sqrt{\cN_0}}_{\Phi_{N,0}}\\
	&\quad+\braket{\ii\partial_t\varphi_0,\varphi_0}\braket{\cN_+}_{\Phi_{N,0}}+\braket{Q_{2,\ren}(0)}_{\Phi_{N,0}}+\mathcal C(0)\braket{\cN_\ren(0)+1+\log N}_{\Phi_{N,0}},
\end{align*}
where $\partial_t\varphi_0$ denotes $\partial_t\varphi_t|_{t=0}$. Here we used that $a^*(\varphi_0)b(\ii\partial_t\varphi_0)$ has zero expectation in $\Phi_{N,0}$.

The excitation number is bounded by $\epsilon_{1,N}$: by the definition of the excitation map and $Q_0\varphi_0=0$, we have
\begin{align*}
	\braket{\cN_+}_{\Phi_{N,0}}
	&=N\tr\big(Q_0\gamma_{\Psi_{N,0}}^{(1)}\big)\\
	&=N\tr\big(Q_0(\gamma_{\Psi_{N,0}}^{(1)}-|\varphi_0\rangle\langle\varphi_0|)\big)\leq N\epsilon_{1,N}.
\end{align*}
For the linear term, \eqref{eq:exc_1} and the definition of the one-particle density matrix give
\begin{align*}
	\left|\braket{b^*(\ii\partial_t\varphi_0)\sqrt{\cN_0}}_{\Phi_{N,0}}\right|
	&=N\left|\braket{\varphi_0,\gamma_{\Psi_{N,0}}^{(1)}Q_0\ii\partial_t\varphi_0}\right|\\
	&=N\left|\braket{\varphi_0,(\gamma_{\Psi_{N,0}}^{(1)}-|\varphi_0\rangle\langle\varphi_0|)Q_0\ii\partial_t\varphi_0}\right|\\
	&\leq N\|\partial_t\varphi_0\|_2\epsilon_{1,N}.
\end{align*}
Moreover, by \eqref{eq:main-number-comparison} and $\cN_+\leq N$,
\[
\left|\braket{Q_{2,\ren}(0)}_{\Phi_{N,0}}\right|\leq\frac{C_{\varphi_0}}N\big(\braket{\cN_+}_{\Phi_{N,0}}+1\big)\leq C_{\varphi_0}.
\]
Combining these estimates with \eqref{eq:initial-condensation}, \eqref{eq:initial-energy} and the comparison of $\cN_\ren+1$ with $\cN_++1$, we obtain
\begin{equation}\label{eq:main-initial}
	\braket{\cA(0)}_{\Phi_{N,0}}\leq C_{\varphi_0}N\left(\epsilon_{1,N}+\epsilon_{2,N}+\frac{\log N}{N}\right).
\end{equation}
Hence, combining \eqref{eq:main-gronwall} and  \eqref{eq:main-energy-control}, we obtained the desired estimate
\begin{align*}
	1 - \braket{\varphi_t,\gamma_{\Psi_{N,t}}^{(1)} \varphi_t} = \left \langle \frac{\cN_+}{N}\right \rangle_{\Phi_{N,t}} \leq c_{\varphi_0} \exp(\exp(c_{\varphi_0}t)) \left(\epsilon_{1,N}+\epsilon_{2,N}+\frac{\log N}{N}\right)
\end{align*}
Since $1-\braket{\varphi_t,\gamma_{\Psi_{N,t}}^{(1)}\varphi_t}\le1$, increasing $c_{\varphi_0}$ gives the same bound for the remaining finitely many $N\ge2$.

\qed

\bigskip

\section{Analysis of fluctuations}
\label{sec:AnalysisFluctuations}
This section is devoted to the proof of Proposition~\ref{prop:global_estimates}, that is, we analyse the generator of the fluctuation dynamics $\mathcal{H}_N = (\ii\partial_t U)U^* + U H_N U^*$. Following the decomposition $H_N = \cK + \cW_\nabla + \cW_{3B} + \cW_{2B}$, we will estimate the action of $U$ on each term in different subsections. Finally, in subsection~\ref{sec:proof_prop_global}, we collect all estimates and prove Proposition~\ref{prop:global_estimates}.

\subsection{Analysis of \texorpdfstring{$\cW_{\nabla}$}{Wnabla}}

Recall that
\begin{equation*}
	\cW_{\nabla}
	= 2 \alpha\int\!\dx\dy\,a_{x}^{\dagger}a_{y}^{\dagger}(-\ii\nabla_{x}) \cdot\nabla^{\perp}w_{R}(x-y)a_{y}a_{x}.
\end{equation*}

Using \eqref{eq:exc_1}--\eqref{eq:exc_3}, we can write
\begin{align*}
	U \cW_{\nabla} U^* =: \sum_{j=0}^4 \cW_{\nabla}^{(j)}
\end{align*}
with 
\begin{align} \label{eq:w_nabla_0}
	\cW_{\nabla}^{(0)} 
	&= 2 \alpha \cN_0 (\cN_0-1)  \int (-\ii\nabla \varphi_t(x)) \overline{\varphi_t(x)} |\varphi_t(y)|^2 \cdot\nabla^{\perp}w_{R}(x-y)\,\dx\dy\\
	\cW_\nabla^{(1)}
	&=2\alpha\int\!\dx\dy\,\Big((-\ii\nabla\varphi_t(x))\overline{\varphi_t(x)} \varphi_t(y)\\
	&\hspace{3cm}-|\varphi_t(x)|^2(-\ii\nabla\varphi_t(y))\Big)\cdot\nabla^\perp w_R(x-y)b_y^*(\cN_0-1)\sqrt{\cN_0}+\hc\\
	\intertext{where we used the $x,y$ symmetry and we integrated by parts $\nabla_y$ using that $\nabla_y\cdot\nabla^\perp w_R(x-y)=0$.}
	\cW_{\nabla}^{(2)} 
	&= 2 \alpha \cN_0 \int\!\dx\dy\, \nabla^\perp w_R(x-y)\cdot\Big( (-\ii\nabla \varphi_t(x)) \overline{\varphi_t(x)} b_y^*b_y - |\varphi_t(x)|^2 b_y^*((-\ii\nabla_y)b_y)\Big) \label{eq:W_nabla_2dir}\\
	&\quad + 2 \alpha \cN_0 \int\!\dx\dy\, (-\ii \nabla \varphi_t(x)) \overline{\varphi_t(y)} \cdot \nabla^\perp w_R(x-y) b^*_{x} b_{y} + \hc \label{eq:W_nabla_2exc}\\
	&\quad + 2 \alpha \int\!\dx\dy\, (-\ii \nabla \varphi_t(x))\varphi_t(y) \cdot \nabla^\perp w_R(x-y) b^*_x b^*_y \sqrt{\cN_0}\sqrt{\cN_0-1}  + \hc \label{eq:W_nabla_2pair}\\
	&=: \cW_{\nabla,\mathrm{Dir}}^{(2)}+ \cW_{\nabla,\mathrm{Exch}}^{(2)} + \cW_{\nabla,\mathrm{Pair}}^{(2)}.\\
	\intertext{We also have}
	\cW_{\nabla}^{(3)}
	&= 2 \alpha  \int\!\dx\dy\, (-\ii \nabla\varphi_t(x)) \cdot \nabla^\perp w_R(x-y)  b^*_xb^*_yb _y\sqrt{\cN_0} +\hc \nn\\
	&\quad +2\alpha\int\!\dx\dy\, {\varphi_t(x)}\nabla^\perp w_R(x-y)\cdot b^*_x\big((-\ii\nabla_y)b^*_y\big) b_y \sqrt{\cN_0}+\hc \label{eq:W_nabla_3}\\
	\intertext{and}
	\cW_{\nabla}^{(4)} 
	&= \alpha\int\!\dx\dy\,b_{x}^{\dagger}b_{y}^{\dagger}(-\ii(\nabla_{x} - \nabla_y))\cdot\nabla^{\perp}w_{R}(x-y)b_{y}b_{x} \\
	&= 2 \alpha\int\!\dx\dy\,b_{x}^{\dagger}b_{y}^{\dagger}(-\ii\nabla_{x}) \cdot\nabla^{\perp}w_{R}(x-y)b_{y}b_{x}. \label{eq:W_nabla_4}
\end{align}
\begin{lemma}\label{lem:W_nab}
	Let $R=\e^{-\kappa N}$ and $b=N^{-\gamma}$ with fixed $\kappa>0$ and $\gamma\geq1$.
	Set
	\[
	g_{\nabla,R}=2\beta\nabla^\perp w_R[|\varphi_t|^2]\cdot(-\ii\nabla\varphi_t)
	-2\beta\big(\nabla^\perp w_R*\operatorname{Im}(\overline{\varphi_t}\nabla\varphi_t)\big)\varphi_t,
	\qquad \nabla^\perp w_R[f]=\nabla^\perp w_R*f.
	\]
	Then
	\begin{align*}
		U\cW_\nabla U^*=\cW_\nabla^{(0)}+\cW_\nabla^{(4)}
		+b^*(g_{\nabla,R})\sqrt{\cN_0}+\hc+\cE.
	\end{align*}
	where $\cE$ is such that for all $\eta>0$, there is some $C_{\eta}>0$ such that on $\cF_+^{\leq N}$
	\begin{align}\label{eq:error:lemW_nab}
		\pm \cE, \pm \partial_t \cE, \pm\ii [\cE, \cN_\ren], \pm\ii [\cE,Q_{2,\ren}]  &\leq \eta \cK_\ren + C_{\eta} (\cN_+ + 1).
	\end{align}
	Moreover, for all $\eta>0$, we have
	\begin{align*}
		&\pm\cW_\nabla^{(4)}\le \frac{|\beta|}{2}\frac{n}{N}\cK_+ \\
		&\pm \partial_t \cW_{\nabla}^{(4)}, \pm\ii [\cW_{\nabla}^{(4)}, \cN_\ren], \pm\ii [\cW_{\nabla}^{(4)}, Q_{2,\ren}] \leq \eta \cK_\ren + C_{\eta} (\cN_+ + 1).
	\end{align*}
\end{lemma}

\smallskip

\begin{proof}[Proof of Lemma~\ref{lem:W_nab}] \phantom{ }\\
	
	\noindent$\bullet$ \emph{Analysis of $\cW_{\nabla}^{(1)}$.}
	Since $\cN_0=N-\cN_+$,
	\[
	\cW_\nabla^{(1)}=b^*(g_{\nabla,R})\sqrt{\cN_0}
	-\frac1N b^*(g_{\nabla,R})(\cN_++1)\sqrt{\cN_0}+\hc.
	\]
	The convolution bounds give $\|g_{\nabla,R}\|_2+\|\partial_tg_{\nabla,R}\|_2\le C_{\varphi_t}$.
	The remainder and its time derivative are bounded by $C_{\varphi_t}(\cN_++1)$.
	Its pair commutators are bounded by $C_{\varphi_t}Nb(\cN_++1)$, using the pair bound and the finite differences of $(n+1)\sqrt{(N-n)_+}$.
	Since $Nb\le1$, this proves \eqref{eq:error:lemW_nab}.
	
	\medskip
	
	\noindent$\bullet$ \emph{Analysis of $\cW_{\nabla,\mathrm{Dir}}^{(2)}$.}
	We claim that $\cW_{\nabla,\mathrm{Dir}}^{(2)}$ satisfies \eqref{eq:error:lemW_nab}, i.e. is an admissible error term.
	Following \eqref{eq:W_nabla_2dir}, we decompose $\cW_{\nabla,\mathrm{Dir}}^{(2)}=X_1+X_2$. We focus on the term $X_2$, which is more singular than $X_1$ due to the gradient term. The first term $X_1$ can be estimated in the same way.
	We substitute $b_y=c_y-b^*(k_t(y,\cdot))$ and its adjoint, and integrate by parts before applying Cauchy--Schwarz. The kinetic term is $\int\!\dy\,(\nabla c_y)^*\nabla c_y$. Using $\|k_t\|_{\HS}\|\nabla_1k_t\|_{\HS}\le C_{\varphi_t}b\sqrt N$, we obtain
	\[
	\pm X_2\le\eta\cK_\ren+C_\eta(\cN_++1),
	\]
	for all $\eta>0$ and where we used that $\||\varphi_t|^2*|\nabla^\perp w_R|\|_\infty\lesssim1$ and the estimates on $k_t$.
	Similar computations, using \eqref{eq:pt_bx}, show the corresponding estimate for $\partial_t\cW_{\nabla,\mathrm{Dir}}^{(2)}$.
	
	Moreover, using that $\cW_{\nabla,\mathrm{Dir}}^{(2)}$ commutes with $\cN_+$, we estimate its pair commutators in the same way.
	The product rule also differentiates $\cN_0$. Its contribution is controlled by the pair bound, \eqref{eq:apriori_2} and \eqref{eq:kinetic-over-N}.
	Finally, the commutator with $Q_{2,\ren}$ is estimated in the same way.
	
	\medskip
	
	\noindent$\bullet$ \emph{Analysis of $\cW_{\nabla,\mathrm{Exch}}^{(2)}$.}
	This term is dealt similarly as the first term in $\cW_{\nabla,\mathrm{Dir}}^{(2)}$ and one easily finds that is an admissible error term satisfying \eqref{eq:error:lemW_nab}.

	\medskip
	
	\noindent$\bullet$ \emph{Analysis of $\cW_{\nabla,\mathrm{Pair}}^{(2)}$.}
	We claim that $\cW_{\nabla,\mathrm{Pair}}^{(2)}$ is also an admissible error term satisfying \eqref{eq:error:lemW_nab}. 
	We first use the definition of $c_x$ to write
	\begin{align*}
		\cW_{\nabla,\mathrm{Pair}}^{(2)}
		&=2\alpha\int\!\dx\dy\,(-\ii\nabla \varphi_t(x))\varphi_t(y)\cdot\nabla^\perp w_R(x-y)c_x^*b_y^*\sqrt{\cN_0(\cN_0-1)}+\hc\\
		&\quad-2\alpha\int\!\dx\dy\,(-\ii\nabla \varphi_t(x))\varphi_t(y)\cdot\nabla^\perp w_R(x-y)b(k_t(x,\cdot))b_y^*\sqrt{\cN_0(\cN_0-1)}+\hc\\
		&=:X_1+X_2.
	\end{align*}
	By the Cauchy--Scwharz inequality, we find
	\begin{align*}
		\pm X_2 
		&\lesssim \bigg(\int |\nabla \varphi_t(x)|^2 (|\nabla^\perp w_R|^2 \ast |\varphi_t|^2)(x)\,\dx\bigg)^{1/2}\|k\|_{L^2} (\cN_++1) \\
		&\lesssim b |\log R|^{1/2} (\cN_++1) \lesssim \cN_++1
	\end{align*}
	on $\cF_+^{\leq N}$.
	
	For the first term $X_1$, we take $\zeta \in C^{\infty}_c$ with $\zeta(x-y) = 1$ when $|x-y| \leq 1$ and decompose it into short range and long range parts. For the short-range term, we integrate by part using that $\nabla\cdot\nabla^\perp w_R=0$. From the Cauchy--Schwarz inequality, we find
	\begin{align*}
		\pm X_1 
		&\leq \eta \int\!\dx\, (\nabla c_x)^*\nabla c_x + \eta^{-1} \left(\int |\nabla \varphi_t(x)|^2 |\varphi_t(y)|^2 (\zeta  w_R (x-y))^2\dx\dy\right) \left(\mathcal N_+ +1\right) \\
		&\qquad + \left(\int |\nabla \varphi_t(x)|^2 |\varphi_t(y)|^2 (|\nabla \zeta|  w_R (x-y))^2\dx\dy\right) \left(\mathcal N_+ +1\right)   \\
		&\qquad + \left(\int |\nabla \varphi_t(x)|^2 |\varphi_t(y)|^2 ((1- \zeta)  |\nabla w_R (x-y)|)^2\dx\dy\right) \left(\mathcal N_+ +1\right)   \\
		&\lesssim \eta \mathcal K_{\ren} + (1+\eta^{-1} )\left(\mathcal N_++ 1\right),
	\end{align*}
	for all $\eta>0$. We used that $\|w_R \zeta\|_{L^2}\leq C $ since  $w_R (x) = (\pi R^2)^{-1} \log |\cdot| \ast 1_{B_R}$ and that $\|(1-\zeta)\nabla^\perp w_R\|_{L^\infty} \leq C$.
	
	The time derivative is estimated similarly using \eqref{eq:pt_bx}. For the pair commutators, the product rule, the CCR and
	\begin{align*}
		\big|\sqrt{(m+2)(m+1)}-\sqrt{m(m-1)_+}\big|&\le\sqrt6,\qquad m\ge0,\\
		\big\|(-\ii\nabla\varphi_t(x))\varphi_t(y)\cdot\nabla^\perp w_R(x-y)\big\|_{\HS}&\le C_{\varphi_t}\sqrt N
	\end{align*}
	give $C_{\varphi_t}b\sqrt N(\cN_++1)$, since $\|k_t\|_{\HS}\le C_{\varphi_t}b$ and $\cN_+\le N$.
	The same argument applies with $Q_t^{\otimes2}\partial_tk_t$ in place of $k_t$.
	
	\medskip
	
	\noindent$\bullet$ \emph{Analysis of $\cW_{\nabla}^{(3)}$.}
	We claim that $\cW_{\nabla}^{(3)}$ is an admissible error term satisfying \eqref{eq:error:lemW_nab}.
	First, from \eqref{eq:W_nabla_3}, we decompose $\cW_{\nabla}^{(3)}=X_1+X_2$. The term $X_2$ is the second, singular term in \eqref{eq:W_nabla_3}. The first term $X_1$, where the gradient acts on $\varphi_t$, is less singular.
	Using \eqref{eq:def_cx}, we rewrite this term using in $c$-variables, we have
	\begin{align*}
		X_2 
		&=  - 2 \alpha \sqrt{\cN_0} \int\!\dx\dy\, \overline{\varphi_t(x)}\nabla^\perp w_R(x-y)\cdot c^*_y b_x(-\ii\nabla_y)c_y +\hc\\
		&\quad + 2 \alpha \sqrt{\cN_0} \int\!\dx\dy\dw\, \overline{\varphi_t(x)}\nabla^\perp w_R(x-y)\cdot \overline{k_t(y,w)}b_w b_x(-\ii\nabla_y)c_y +\hc\\
		&\quad + 2 \alpha \sqrt{\cN_0} \int \!\dx\dy\dz\,\overline{\varphi_t(x)}\nabla^\perp w_R(x-y)\cdot (-\ii\nabla_yk_t)(y,z)c^*_y b_x b^*_z +\hc\\
		&\quad - 2 \alpha \sqrt{\cN_0} \int \!\dx\dy\dz\dw\,\overline{\varphi_t(x)}\nabla^\perp w_R(x-y)\cdot \overline{k_t(y,w)}(-\ii\nabla_yk_t)(y,z)b_w b_x b^*_z +\hc \\
		&=:Y_1 + Y_2 + Y_3 + Y_4.
	\end{align*}
	Set $F=\sqrt{\cN_0/N}$. Moving $F$ through $\nabla c_y$, using its two-step difference bound $\sqrt{2/N}$ and the CCR, we obtain
	\[
	F\cK_\ren F\le 2\cK_\ren+\frac{4}{N}\big(\|\nabla_1k_t\|_{\HS}^2+\|\nabla_1k_t\|_{\op}^2\cN_+\big)\le 2\cK_\ren+C_{\varphi_t}.
	\]
	For $Y_1$, we integrate by parts in $y$ and apply the Cauchy--Schwarz inequality to obtain
	\begin{align*}
		\pm Y_1 
		&\lesssim \eta F\cK_\ren F + \eta^{-1} \alpha \int\!\dx\dy\, |\nabla^\perp w_R|(x-y) c^*_y b^*_x b_x c_y \\
		&\lesssim \eta (\cK_{\ren}+1) + \eta^{-1} \left( \varepsilon \int\!\dy\,\nabla_y c^*_y \nabla_y c_y + C_\varepsilon \int\!\dx\, c^*_x c_x \right)
	\end{align*}
	for all $\eta, \varepsilon>0$, where we used that $|\nabla^\perp w_R(x-y)| \leq \varepsilon (-\Delta_y) + C_{\varepsilon}$ for some constant $C_\varepsilon>0$ and that $|\alpha|\cN_+\leq|\beta|$ on $\cF^{\leq N}_+$. Optimizing over $\eta,\varepsilon>0$, we obtain the desired bound.
	
	For $Y_2$, the Cauchy--Schwarz inequality gives
	\begin{align*}
		\pm Y_2 
		&\lesssim \eta \alpha^2 \int\!\dx\dy\, \nabla_y c^*_y b^*_x (\cN_0+1)b_x \nabla_y c_y + \eta^{-1} \int\!\dx\dy\, |\varphi_t(x)|^2 |\nabla^\perp w_R(x-y)|^2 b(k_t(\cdot,y))b^*(k_t(\cdot,y))  \\
		&\lesssim \eta \cK_{\ren} + \eta^{-1} (b^2|\log R|+ b^4 |\log R|\cN_+),
	\end{align*}
	where we used that $\||\varphi_t|^2 \ast |\nabla^\perp w_R|^2\|_{L^\infty(\mathbb{R}^2)} \lesssim |\log R|$, $\|k\|_{L^2(\mathbb{R}^4)}^2 \lesssim b^2$ and that $\|k_t\|_{\op}^2\leq b^4$. Now, from our choice of $R$ and $b$, we have $b^4 |\log R| \lesssim 1$.
	
	For $Y_3$, we integrate by parts before normal ordering.  Using again $\nabla_y\cdot\nabla^\perp w_R(x-y)=0$, we obtain
	\begin{align*}
		\pm Y_3=
		&\mp2\alpha\sqrt{\cN_0}\int\!\dx\dy\dz\, \overline{\varphi_t(x)}\nabla^\perp w_R(x-y)\cdot (-\ii\nabla_y)c_y^*\,b_z^*b_x k_t(y,z)+\hc \\
		&\quad \mp2\alpha\sqrt{\cN_0}\int\!\dx\dy\, \overline{\varphi_t(x)}\nabla^\perp w_R(x-y)\cdot (-\ii\nabla_y)c_y^*\, k_t(y,x)+\hc \\
		&\lesssim \eta F\cK_\ren F + \eta^{-1} \alpha \cN_0 \int\!\dx\dy\dz\, |\nabla^\perp w_R(x-y)| |k(y,z)|^2 b^*_x b_x\\
		&\quad + \eta^{-1} \alpha \cN_0  \int |\nabla^\perp w_R(x-y)| |k(y,x)|^2\,\dx\dy + C_{\varphi_t}\eta^{-1} \\
		&\lesssim \eta (\cK_\ren+1) + \eta^{-1} (\cN_++1),
	\end{align*}
	where we split $N=\cN_0+\cN_+$ in the last two integrals. By \eqref{eq:k-row-weighted} and \eqref{eq:k-magnetic-weighted}, their $\alpha\cN_+$ contributions before the factor $\eta^{-1}$ are bounded by $C_{\varphi_t}(Nb^2+N^2R+b)$. For the first term we used $\alpha(\cN_++1)\le\alpha(N+2)$ on the range of $\nabla c_yF$ and $\||\nabla^\perp w_R|*|\varphi_t|^2\|_\infty\lesssim1$.

	It remains to estimate $Y_4$. Normal ordering $b_wb_xb_z^*=b_z^*b_wb_x+Q_t(x,z)b_w+Q_t(w,z)b_x$ produces a cubic term $Z_1$ and two linear terms $Z_2$ and $Z_3$.
	We have
	\begin{align*}
		Z_1 
		&= - 2 \alpha \sqrt{\cN_0} \int\!\dx\dy\, \overline{\varphi_t(x)}\nabla^\perp w_R(x-y)\cdot b^*(-\ii \nabla_y k(y,\cdot))  b(k(y,\cdot)) b_x +\hc \\
		&\lesssim  \| |\varphi_t|^2 \ast |\nabla^\perp w_R|\|_{L^\infty(\bR^2)} \|(\nabla_{1}k)\|_{\op}^2 \cN_+ + \alpha^2 \cN_0  \| \|k(z,\cdot)\|_{L^2(\bR^2,\dd z)}^2 \ast |\nabla^\perp w_R|\|_{L^\infty(\bR^2)}  \cN_+^2 \\
		&\lesssim \cN_+ ,
	\end{align*}
	where we used that $\alpha^2\cN_0\cN_+\leq\beta^2/4$ on $\cF^{\leq N}_+$, that $\|\nabla_1 k_t\|_{\op} \lesssim b$ 
	by \eqref{eq:time-k-gradient-op}, and that $ \|k(z,x)\|_{L^2(\bR^2,\dd z)}^2 \leq C |\varphi_t(x)|^2$.
	The linear terms are bounded as follows. We have
	\begin{align*}
		\pm Z_2
		&=\mp2\alpha\sqrt{\cN_0}\int\!\dx\dy\,\overline{\varphi_t(x)}\nabla^\perp w_R(x-y)\cdot(-\ii\nabla_yk_t)(y,x)b(k(y,\cdot))+\hc\\
		&\lesssim\varepsilon\alpha^2\cN_0\big\||\varphi_t|^2*|\nabla^\perp w_R|^2\big\|_\infty\|k\|_{L^2(\bR^4)}^2\cN_+
		+\varepsilon^{-1}\|\nabla_1k_t\|_{L^2(\bR^4)}^2\\
		&\lesssim\cN_++\alpha|\log R|^2b^2\lesssim\cN_++1,
	\end{align*}
	where we used that $|\alpha|\cN_0\le|\beta|$, $\|k_t\|_{\HS}\lesssim b$ and
	$\big\||\varphi_t|^2*|\nabla^\perp w_R|^2\big\|_\infty+\|\nabla_1k_t\|_{\HS}^2\lesssim|\log R|$, and optimized over $\varepsilon>0$.
	For $l=k_t$, $\partial_tk_t$ or $Q_t^{\otimes2}\partial_tk_t$, the row and Hilbert--Schmidt bounds give
	\[
	\left\|\int\overline{k_t(\cdot,z)}\nabla_1l(\cdot,z)\,\dz\right\|_{L^1\cap L^4}
	\le C_{\varphi_t}b\sqrt N.
	\]
	Splitting $\nabla^\perp w_R$ at distance one gives the same bound for its convolution in $L^\infty$. This proves $\pm Z_3\le C_{\varphi_t}b(\cN_++1)$.
	The estimate also holds with a time derivative on the first factor, since $\partial_t\varphi_t\in H^2$ and $\nabla\partial_t\varphi_t\in L^4$.
	
	The term $\partial_t\cW_\nabla^{(3)}$ is bounded similarly, using \eqref{eq:pt_bx} and the preceding convolution bound.
	The term $[\cN_+,\cW_\nabla^{(3)}]$ is bounded similarly as $\cW_\nabla^{(3)}$ using the relation $(\cN_+-1)b_x^*=b_x^*\cN_+$.
	After integration by parts, write
	\begin{align*}
		\cW_\nabla^{(3)}&=2\alpha\sqrt{\cN_0}T+\hc,\\
		T&=\iint\!\dx\dy\,\overline{\varphi_t(x)}\nabla^\perp w_R(x-y)\cdot b_y^*(-\ii\nabla_x+\ii\nabla_y)(b_xb_y).
	\end{align*}
	For $l=k_t$ or $Q_t^{\otimes2}\partial_tk_t$, the product rule gives
	\begin{equation}\label{eq:magnetic-cubic-occupation}
		\ii[\cW_\nabla^{(3)},B^*(l)+B(l)]
		=2\ii\alpha\sqrt{\cN_0}[T,B^*(l)+B(l)]
		+2\ii\alpha[\sqrt{\cN_0},B^*(l)+B(l)]T+\hc.
	\end{equation}
	The first term is estimated as above using \eqref{eq:k-row-weighted}--\eqref{eq:k-magnetic-weighted}, with the projections retained in the field variables.
	For the occupation term, $|\sqrt{(m+2)_+}-\sqrt{m_+}|\le\sqrt2$ and Cauchy--Schwarz give
	\begin{align*}
		\|[\sqrt{\cN_0},B^*(l)+B(l)]\Psi_n\|&\le C_{\varphi_t}b(n+1)\|\Psi_n\|,\\
		\|T\Psi_n\|&\le C_{\varphi_t}\sqrt N(n+1)\|\cK_+^{1/2}\Psi_n\|.
	\end{align*}
	Thus
	\begin{align*}
		\pm\ii[\cW_\nabla^{(3)},B^*(l)+B(l)]
		&\le\varepsilon\frac{\cN_++1}{N}\cK_+
		+C_{\varepsilon,\varphi_t}\big(1+N^2R+b+(Nb)^2\big)(\cN_++1)\\
		&\le\eta\cK_\ren+C_\eta(\cN_++1).
	\end{align*}
	Here we use $b^2(n+1)^3\le C(Nb)^2(n+1)$, \eqref{eq:apriori_2} and \eqref{eq:kinetic-over-N}.
	The same estimates apply to $\ii(B^*(l)-B(l))/2$, and hence to $Q_{2,\ren}$.
	
	\medskip
			
	\noindent$\bullet$ \emph{Analysis of $\cW_{\nabla}^{(4)}$.}
	Recall that
	\begin{equation*}
		\cW_{\nabla}^{(4)} = \alpha\int\!\dx\dy\,b_{x}^{\dagger}b_{y}^{\dagger}(-\ii(\nabla_{x} - \nabla_y))\cdot\nabla^{\perp}w_{R}(x-y)b_{y}b_{x},
	\end{equation*}
	where $\nabla^{\perp}w_{R}(x-y)= (x-y)^\perp/|x-y|^2_R$. For $x,y\in\bR^2$, denote $\rho = x-y, \zeta = (x+y)/2$ the relative and center of mass coordinates and $\rho = |\rho|(\cos \theta,\sin \theta)$ in polar coordinates. With these notations, we have
	\begin{equation*}
		\pm (-\ii(\nabla_{x} - \nabla_y))\cdot \frac{(x-y)^\perp}{|x-y|^2_R} = \frac{\mp 2 \ii \partial_\theta}{|\rho|_R^2} \leq \frac{-\partial_\theta^2}{|\rho|^2} \leq -\Delta_\rho = \frac{1}{4}(\ii\nabla_x-\ii\nabla_y)^2,
	\end{equation*}
	where we used that  the spectrum of $\ii \partial_\theta$ restricted to symmetric functions of $x$ and $y$ is $2\bZ$  and that the radial part of $-\Delta_\rho$ is nonnegative.

	Let $\Phi^{(n)}$ be an $n$-particle excitation. Applying the angular estimate above to each ordered pair in \eqref{eq:W_nabla_4}, we find
	\begin{align*}
		\left|\braket{\Phi^{(n)},\cW_\nabla^{(4)}\Phi^{(n)}}\right|
		&\le \frac{|\alpha|}{4}\sum_{j\ne\ell}\|(\nabla_{x_j}-\nabla_{x_\ell})\Phi^{(n)}\|^2\\
		&=\frac{|\alpha|}{2}\bigg(n\sum_{j=1}^n\|\nabla_{x_j}\Phi^{(n)}\|^2
		-\bigg\|\sum_{j=1}^n\nabla_{x_j}\Phi^{(n)}\bigg\|^2\bigg).
	\end{align*}
	Since $\alpha=\beta/N$, we obtain on the $n$-particle sector
	\begin{equation}\label{eq:est_W_nabla}
		\pm\cW_\nabla^{(4)}\le \frac{|\beta|}{2}\frac{n}{N}\cK_+.
	\end{equation}

	We now estimate $\partial_t \cW_{\nabla}^{(4)}$. In view of \eqref{eq:pt_bx}, we have on $\cF^{\leq N}_+$
	\begin{align*}
		\partial_t \cW_{\nabla}^{(4)} 
		&= - 2 \alpha\int\!\dx\dy\,b^{\dagger}(\partial_t \varphi_t)b_{y}^{\dagger}\overline{(-\ii\nabla\varphi_t(x))} \cdot\nabla^{\perp}w_{R}(x-y)b_{y}b_{x} + \hc\\ 
		&\quad - 2 \alpha\int\!\dx\dy\,b_{x}^{\dagger}b^{\dagger}(\partial_t \varphi_t)(-\ii\nabla_{x}) \overline{\varphi_t(y)}\cdot\nabla^{\perp}w_{R}(x-y)b_{y}b_{x} + \hc \\
		&= X_1 + X_2.
	\end{align*}
	As before, the second term $X_2$ above is more singular because of the free $\ii \nabla_x$. Therefore, we focus on this term, as the other one can be controlled in the same way. We replace $b_x$ by $c_x$ using \eqref{eq:def_cx}, use the CCR \eqref{eq:CCR_b} and find
	\begin{align*}
		X_2 
		&= - 2 \alpha \int\!\dx\dy\,c_{x}^{\dagger}b^{\dagger}(\partial_t \varphi_t)(-\ii\nabla_{x}) \overline{\varphi_t(y)}\cdot\nabla^{\perp}w_{R}(x-y)b_{y}c_{x} + \hc \\
		&\quad + 2 \alpha \int\!\dx\dy\,c_{x}^{\dagger}b^{\dagger}(\partial_t \varphi_t)(-\ii\nabla_{x}) \overline{\varphi_t(y)}\cdot\nabla^{\perp}w_{R}(x-y)b_{y}b^*(k_t(x,\cdot)) + \hc \\
		&\quad + 2 \alpha \int\!\dx\dy\,b(k_t(x,\cdot))b^{\dagger}(\partial_t \varphi_t)(-\ii\nabla_{x}) \overline{\varphi_t(y)}\cdot\nabla^{\perp}w_{R}(x-y)b_{y}c_x + \hc \\
		&\quad - 2 \alpha \int\!\dx\dy\,b(k_t(x,\cdot))b^{\dagger}(\partial_t \varphi_t)(-\ii\nabla_{x}) \overline{\varphi_t(y)}\cdot\nabla^{\perp}w_{R}(x-y)b_{y}b^*(k_t(x,\cdot)) + \hc\\
		&=: Y_1 + Y_2 + Y_3 + Y_4.
	\end{align*}
	To bound the first term, we take a cutoff function $ 0\leq \zeta \leq 1$ such that $\zeta(x-y)=1$ for $|x-y|\leq 1$ and $\zeta(x-y) = 0$ for $|x-y|\geq 2$, and we denote $\zeta_\varepsilon=\zeta(x/\varepsilon)$ and insert $1=\zeta_\varepsilon + 1-\zeta_\varepsilon$ next to $\nabla^{\perp}w_{R}(x-y)$. By integration by part and the Cauchy--Schwarz inequality, we obtain for all $\delta_1,\delta_2>0$
	\begin{align*}
		\pm Y_1 
		&\lesssim \delta_1 \cK_\ren \|\partial_t \varphi_t\|_{L^2(\bR^2)}^2( \|\nabla^\perp w_{R} (1-\zeta_\varepsilon)\|_{L^{\infty}(\bR^2)}^2+\|w_R\nabla \zeta_\varepsilon\|_{L^\infty(\bR^2)}^2) + \delta_1^{-1} \cN_+ \\
		&\quad + \delta_2  \cK_\ren \|\partial_t \varphi_t\|_{L^2(\bR^2)}^2\||\varphi_t|^2 \ast (w_R \zeta_\varepsilon)^2\|_{L^\infty(\bR^2)} +\delta_2^{-1}\cK_\ren \\
		&\lesssim(\delta_1\varepsilon^{-3}+\delta_2\varepsilon)\cK_\ren
		+(\delta_1^{-1}\cN_++\delta_2^{-1}\cK_\ren)\\
		&\lesssim\eta\cK_\ren+C_\eta\cN_+,
	\end{align*}
	
	Here the squared cutoff norms are bounded by $C\varepsilon^{-2}(1+|\log\varepsilon|)^2\le C\varepsilon^{-3}$, and
	$\||\varphi_t|^2*(w_R\zeta_\varepsilon)^2\|_\infty\le C_{\varphi_t}\varepsilon$, uniformly in $R<1$.
	We take $\delta_2=\varepsilon^{-1/2}$ and $\delta_1=\varepsilon^{7/2}$, and then choose $\varepsilon$ small enough. The constant is polynomial in the Sobolev norm.
	We also used that $|\alpha|\cN_+\le|\beta|$ on $\cF^{\leq N}_+$.
	We now turn to $Y_2$ and $Y_3$ which are similar and therefore we only explain how to bound $Y_2$. First, we put it in normal order using the CCR \eqref{eq:CCR_b} to obtain, for all $\delta>0$
	\begin{align*}
		\pm Y_2 
		&=  \pm 2 \alpha \int\!\dx\dy\,c_{x}^{\dagger}b^{\dagger}(\partial_t \varphi_t)(-\ii\nabla_{x}) \overline{\varphi_t(y)}\cdot\nabla^{\perp}w_{R}(x-y)b^*(k_t(x,\cdot))b_{y} + \hc \\
		&\quad \pm 2 \alpha \int\!\dx\dy\,c_{x}^{\dagger}b^{\dagger}(\partial_t \varphi_t)(-\ii\nabla_{x}) \overline{\varphi_t(y)}\cdot\nabla^{\perp}w_{R}(x-y)k_t(x,y) + \hc \\
		&\lesssim \delta \|\partial_t \varphi_t\|_{L^2(\bR^2)}^2 \||\varphi_t|^2 \ast |\nabla^\perp w_R|^2 \|_{L^\infty(\bR^2)} \cK_\ren + \delta^{-1} \|k\|_{L^{2}(\bR^4)}^2 (\cN_++1) \\
		&\lesssim \eta \cK_\ren + \eta^{-1} |\log R| b^2 (\cN_++1),
	\end{align*}
	for all $\eta >0$, where we took $\delta \simeq \eta / |\log R| $ and used that $\||\varphi_t|^2 \ast |\nabla^\perp w_R|^2 \|_{L^\infty(\bR^2)} \lesssim |\log R|$.
	
	Finally, we turn to $Y_4$, which after normal ordering is estimated as
	\begin{align*}
		\pm Y_4
		&\lesssim\|\partial_t\varphi_t\|_2\|\nabla_1k_t\|_{\HS}\|k_t\|_{\HS}
		\big\||\varphi_t|^2*|\nabla^\perp w_R|^2\big\|_\infty^{1/2}(\cN_++1)\\
		&\lesssim|\log R|b(\cN_++1).
	\end{align*}
	where we used that $|\alpha|\cN_+\le|\beta|$ on $\cF_+^{\leq N}$, that $\|k\|_{L^2(\bR^4)}\lesssim b$, and that $\|\nabla_1k\|_{L^2(\bR^4)}^2$, $\||\varphi_t|^2*|\nabla^\perp w_R|^2\|_\infty\lesssim|\log R|$.
	Let us now deal with $\ii [\cW_{\nabla}^{(4)} ,\cN_\ren] = \ii [\cW_{\nabla}^{(4)} , B^*(k_t)+B(k_t)]$. We have,
	\begin{align*}
		&\ii [\cW_{\nabla}^{(4)} , B^*(k_t)+B(k_t)] \\
		&=  4\ii \alpha\int\!\dx\dy\,b_{x}^{\dagger}b_{y}^{\dagger}(-\ii\nabla_{x}) \cdot\nabla^{\perp}w_{R}(x-y) (k_t(x,y) + b^*(k_t(x,\cdot))b_y+b^*(k_t(y,\cdot))b_x) + \hc\\
		&= Z_1+Z_2+Z_3.
	\end{align*}
	
	To estimate $Z_1$, we first gather some estimates in the following lemma. 
	\begin{lemma}
		Assume $\varphi_t\in H^2(\bR^2)$ with $\|\varphi_t\|_2=1$. Then
		\begin{equation}
			\left\|\nabla^\perp w_R(x-y)\cdot(\nabla_1-\nabla_2) k_t(x,y)\right\|_{L^2(\bR^4)}
			\le C_{\varphi_t}N(\|\omega_N\|_2+\|\omega_N\|_1).
			\label{eq:sym-weighted-gradient-ktilde}
		\end{equation}
		Here $C_{\varphi_t}$ is polynomial in $\|\varphi_t\|_{H^2}$. In particular, if $R=\e^{-\kappa N}$ and $b=N^{-\gamma}$ with fixed $\kappa,\gamma>0$, and \eqref{eq:CSS-growth} holds, then for $j=0,1$
		\begin{equation}
			\left\|\nabla^\perp w_R(x-y)\cdot(\nabla_1-\nabla_2)\partial_t^jk_t(x,y)\right\|_{L^2(\bR^4)}
			\le C_{\varphi_t}b.
			\label{eq:sym-weighted-gradient-ktilde-scaling}
		\end{equation}
	\end{lemma} 
	
	\begin{proof}
		Recall that $k_t = Q^{\otimes 2} \widetilde{k}_t$ with $\widetilde{k}_t(x,y)= N\omega_N(x-y) \varphi_t(x)\varphi_t(y)$, that is $$k_t(x,y)= \widetilde{k}_t(x,y) + N\varphi_t(x)\varphi_t(y) p_t(x,y)$$ with $p_t(x,y)$ given by \eqref{eq:def_p}. Since both $w_R$ and $\omega_N$ are radial, $\nabla^\perp w_R(x-y)\cdot\nabla\omega_N(x-y)=0$, and therefore
		\[
		\nabla^\perp w_R(x-y)\cdot(\nabla_1-\nabla_2)\widetilde k_t(x,y)
		=N\omega_N(x-y)\nabla^\perp w_R(x-y)\cdot\left(\varphi_t(y)\nabla\varphi_t(x)-\varphi_t(x)\nabla\varphi_t(y)\right).
		\]
		For every $z\in\bR^2$,
		\begin{align*}
			\left\|\varphi_t(\cdot-z)\nabla\varphi_t-\varphi_t\nabla\varphi_t(\cdot-z)\right\|_2
			&\le \|\varphi_t\|_\infty\left\|\nabla\varphi_t-\nabla\varphi_t(\cdot-z)\right\|_2
			+\left\|\varphi_t(\cdot-z)-\varphi_t\right\|_4\|\nabla\varphi_t\|_4\\
			&\le C|z|\left(\|\varphi_t\|_\infty\|\nabla^2\varphi_t\|_2+\|\nabla\varphi_t\|_4^2\right),
		\end{align*}
		where we used $\|f(\cdot-z)-f\|_{L^p}\le |z|\|\nabla f\|_{L^p}$. Since $|z||\nabla^\perp w_R(z)|\le1$, changing variables $z=x-y$ gives
		\begin{align*}
			\left\|\nabla^\perp w_R(x-y)\cdot(\nabla_1-\nabla_2)\widetilde k_t(x,y)\right\|_{L^2(\bR^4)}^2
			&\le C N^2\int|\omega_N(z)|^2|\nabla^\perp w_R(z)|^2|z|^2\,\dd z \left(\|\varphi_t\|_\infty\|\nabla^2\varphi_t\|_2+\|\nabla\varphi_t\|_4^2\right)^2\\
			&\le C N^2\|\omega_N\|_2^2\left(\|\varphi_t\|_\infty\|\nabla^2\varphi_t\|_2+\|\nabla\varphi_t\|_4^2\right)^2.
		\end{align*}
		
		The product rule gives
		\begin{align*}
			(\nabla_x-\nabla_y)(\varphi_t(x)\varphi_t(y)p_t(x,y))
			&=p_t(x,y)\big(\varphi_t(y)\nabla\varphi_t(x)-\varphi_t(x)\nabla\varphi_t(y)\big)\\
			&\quad-\varphi_t(x)\varphi_t(y)\big(\nabla(\omega_N*|\varphi_t|^2)(x)-\nabla(\omega_N*|\varphi_t|^2)(y)\big).
		\end{align*}
		The translation estimate and the line-segment formula give
		\begin{align*}
			&\|\nabla^\perp w_R(x-y)\cdot(\nabla_x-\nabla_y)(\varphi_t(x)\varphi_t(y)p_t(x,y))\|_2\\
			&\qquad\le C_{\varphi_t}\big(\|p_t\|_\infty+\|\nabla^2(\omega_N*|\varphi_t|^2)\|_2\big)
			\le C_{\varphi_t}\|\omega_N\|_1.
		\end{align*}
		The same argument applies after one time derivative, since $\partial_t\varphi_t\in H^2$ and $H^2(\bR^2)$ is an algebra.
		
		Finally, if $R=\e^{-\kappa N}$ and $b=N^{-\gamma}$, Lemmas~\ref{lem:omega-kernel-bounds} and \ref{lem:scat} give
		\[
		N(\|\omega_N\|_2+\|\omega_N\|_1)\le Cb
		\]
		for $N$ sufficiently large, proving \eqref{eq:sym-weighted-gradient-ktilde-scaling}.
	\end{proof}
	
	\vspace{2em}
	
	To estimate $Z_1$, we first integrate by part, and using that $\nabla_x\cdot\nabla^\perp w_R(x-y)=0$ and that $b_x^*b_y^*=b_y^*b_x^*$ we rewrite it as
	\begin{align*}
		Z_1 &=4\alpha\int\!\dd x\dd y\,\nabla^\perp w_R(x-y)\cdot\nabla_1k_t(x,y)b_x^*b_y^*+\hc  \\
		&=2\alpha\int\!\dd x\dd y\,\nabla^\perp w_R(x-y)\cdot(\nabla_1-\nabla_2)k_t(x,y)b_x^*b_y^*+\hc 
	\end{align*}
	Hence, using \eqref{eq:sym-weighted-gradient-ktilde-scaling}, we obtain
	\begin{align*}
		\pm Z_1
		&\lesssim |\alpha|b(\cN_++1)\\
		&\lesssim \frac{b}{N}(\cN_++1).
	\end{align*}
	
	The two terms $Z_2$ and $Z_3$ are dealt in the same way, we therefore only explain how to bound $Z_2$.
	
	We integrate by parts, substitute $b_x^*=c_x^*-b(k_t(x,\cdot))$ and normal order.
	Cauchy--Schwarz and the bounds on $k_t$ give
	\begin{align*}
		\pm Z_2
		&\le\eta\cK_\ren+C_\eta\big((Nb)^2+Nb\big)(\cN_++1)\\
		&\le\eta\cK_\ren+C_\eta(\cN_++1),
	\end{align*}
	where we use $\sup_y\int|\nabla^\perp w_R(x-y)|^2\|k_t(x,\cdot)\|_2^2\dx\le C_{\varphi_t}(Nb)^2$.
	For $Q_{2,\ren}$, the same argument applies to $Q_t^{\otimes2}\partial_tk_t$.
	The contractions with a derivative on this kernel are bounded by the convolution estimate in the cubic argument.
	
\end{proof}

\subsection{Analysis of \texorpdfstring{$\mathcal{W}_{2B}$}{W2B}}

Recall from \eqref{eq:def:W2B} that 
\begin{equation*}
	\cW_{2B} =
	\alpha^{2}\int\!\dx\dy\,a_{x}^{\dagger}a_{y}^{\dagger}\left|\nabla^{\perp}w_{R}(x-y)\right|^{2}a_{y}a_{x}.
\end{equation*}
Using \eqref{eq:exc_1}--\eqref{eq:exc_3}, we write 
\begin{equation*}
	U \cW_{2B} U^* = \sum_{j=0}^{4} \cW_{2B}^{(j)}
\end{equation*}
with
\begin{align*}
	\cW_{2B}^{(0)}
	&= \alpha^2\,\cN_0(\cN_0-1)
	\!\int
	\big|\nabla^{\perp} w_{R}(x-y)\big|^{2}
	|\varphi_t(x)|^{2} |\varphi_t(y)|^{2}\,\dx\dy,\\[1em]
	\cW_{2B}^{(1)}
	&= 2 \alpha^2 \!\int\!\dx\dy\,
	\big|\nabla^{\perp} w_{R}(x-y)\big|^{2}
	|\varphi_t(x)|^{2}\varphi_t(y)b_{y}^{\dagger}(\cN_0-1)\sqrt{\cN_0}
	+\hc,
	\\[1em]
	\cW_{2B}^{(2)}
	&=2\alpha^2\,\cN_0
	\!\int\!\dx\dy\,
	\big|\nabla^{\perp} w_{R}(x-y)\big|^{2}
	|\varphi_t(x)|^{2}\, b_{y}^{\dagger} b_{y}\\
	&\quad+\alpha^2\,\cN_0
	\!\int\!\dx\dy\,
	\big|\nabla^{\perp} w_{R}(x-y)\big|^{2}
	\varphi_t(x)\overline{\varphi_t(y)}\, b_{x}^{\dagger} b_{y}
	+\hc\\
	&\quad+\alpha^2 \!\int\!\dx\dy\,
	\big|\nabla^{\perp} w_{R}(x-y)\big|^{2}
	\varphi_t(x)\varphi_t(y)b_{x}^{\dagger}b_{y}^{\dagger}\sqrt{\cN_0(\cN_0-1)}
	+\hc\\
	&=:\cW_{2B,\mathrm{Dir}}^{(2)}
	+\cW_{2B,\mathrm{Exch}}^{(2)}
	+\cW_{2B,\mathrm{Pair}}^{(2)}\\[1em]
	\cW_{2B}^{(3)}
	&= 2 \alpha^2\,\sqrt{\cN_0}
	\!\int\!\dx\dy\,
	\big|\nabla^{\perp} w_{R}(x-y)\big|^{2}
	\overline{\varphi_t(x)}\, b_{y}^{\dagger} b_{x} b_{y} +\hc,\\[1em]
	\cW_{2B}^{(4)}
	&= \alpha^2
	\!\int\!\dx\dy\,
	b_{x}^{\dagger} b_{y}^{\dagger}\,
	\big|\nabla^{\perp} w_{R}(x-y)\big|^{2}\,
	b_{x} b_{y}.
\end{align*}

\begin{lemma}\label{lem:W_2b}
	Let $R=\e^{-\kappa N}$,  $b = N^{-\gamma}$ for $\kappa >0$ and $\gamma \geq 1$, assume and $0<2R<b<1$, then we have on $\cF^{\leq N}_+$
	\begin{align}
		\mathcal K_+ + \cW^{(0)}_{2B} + \cW_{2B, \rm Pair}^{(2)} + \cW_{2B}^{(4)} &=
		\alpha^2 N^2  \int  \bigg(\Big(|\nabla^\perp w_R |^2 (1-\omega_N)\Big)  \ast |\varphi_t|^{2} \bigg)|\varphi_t|^2\,\dx + \mathcal K_\ren +\cW_{2B}^{(4),\ren} 
		+ \cE, \label{eq:apriori_W2B_quad1}
	\end{align}
	and
	\begin{equation}
		\cW_{2B}^{(1)}+\cW_{2B}^{(3)}
		=2\alpha^2 N\int\!\dy\,
		\Big(\big|\nabla^\perp w_R\big|^2(1-\omega_N)*|\varphi_t|^2\Big)(y)
		\varphi_t(y)b_y^\dagger\sqrt{\cN_0}+\hc+\mathcal E.
		\label{eq:apriori_W2B_lin1}
	\end{equation}
	where $\mathcal E$ is such that for all $\eta>0$
	\begin{align}\label{eq:error:2bb}
		\pm\mathcal E,\quad
		\pm\big(\partial_t\mathcal E+\ii[\mathcal E,Q_{2,\ren}]\big), \quad
		\pm\ii[\mathcal E,\cN_\ren]
		\leq\eta\left(\cK_\ren+\cW_{2B}^{(4),\ren}\right)+C_{\eta}(\cN_++|\log b|).
	\end{align}
	Moreover,
	\begin{align}
		\pm\Big[\partial_t+\ii[\cdot,Q_{2,\ren}]\Big]
		(\mathcal K_\ren+\cW_{2B}^{(4),\ren})
		&\le\eta(\cK_\ren+\cW_{2B}^{(4),\ren})+C_\eta(\cN_++1),\label{eq:apriori_W2B_quad2}\\
		\pm\ii\Big[\cK_\ren+\cW_{2B}^{(4),\ren},\cN_\ren\Big]
		&\le\eta(\cK_\ren+\cW_{2B}^{(4),\ren})+C_\eta(\cN_++1).\label{eq:comm_KW_Nren}
	\end{align}
	\begin{align}
		\cW_{2B,\mathrm{Dir}}^{(2)},\cW_{2B,\mathrm{Exch}}^{(2)} = \cE \label{eq:est_W_dir_exc}
	\end{align}
	where $\cE$ satisfies \eqref{eq:error:2bb}.
\end{lemma}

\begin{proof}
	
	First note that $\||\nabla^\perp w_R|^2*|\varphi_t|^2\|_\infty\lesssim |\log R|\lesssim N$.
	Together with the regularity estimates on $\varphi_t$, this gives \eqref{eq:est_W_dir_exc}.

	\medskip
	\noindent$\bullet$ \emph{Analysis of the quadratic parts: verifying \eqref{eq:apriori_W2B_quad1}.}
	Recall the definitions of $\mathcal K_\ren$ and
	$\cW_{2B}^{(4),\ren}$ in \eqref{def:K+ren} and
	\eqref{eq:def:W_2b_ren}, from which we obtain
	\begin{align}
		\mathcal K_+ + \cW_{2B}^{(4)}
		&= \mathcal K_\ren+\cW_{2B}^{(4),\ren}
		+\int\!\dd x\dd y\,N
		\left(\Delta\omega_N-\alpha^2|\nabla^\perp w_R|^2\omega_N\right)(x-y)
		\varphi_t(x)\varphi_t(y)b_x^*b_y^*+\hc \nonumber\\
		&\quad+\int N^2
		\left((\Delta\omega_N)\omega_N
		-\alpha^2|\nabla^\perp w_R|^2\omega_N^2\right)(x-y)
		|\varphi_t(x)|^2|\varphi_t(y)|^2\,\dx\dy
		+\mathcal E_{\mathcal K^\ren}
		+\mathcal E_{\cW_{2B}^{(4),\ren}}.
		\label{eq:K_+_W4ren}
	\end{align}
	where $\mathcal E_{\mathcal K^\ren}$ and
	$\mathcal E_{\cW_{2B}^{(4),\ren}}$ are defined in
	\eqref{eq:E_K_ren} and \eqref{eq:def_E_W4ren}.
	
	Using Lemma~\ref{lem:omega-kernel-bounds} and the Cauchy--Schwarz inequality, we obtain
	\begin{align*}
		\pm\mathcal E_{\mathcal K^\ren}
		&\lesssim\big(N^2\|\nabla\omega_N\|_1^2+b\big)(\cN_++1)
		+\frac{\eta}{N}\iint\!\dx\dy\,\frac{b_x^*b_y^*b_xb_y}{|x-y|}\\
		&\quad+\eta^{-1}N\iint\frac{\mathds{1}_{|x-y|\le2b}}{|x-y|}
		|\nabla\varphi_t(x)|^2|\varphi_t(y)|^2\,\dx\dy\\
		&\lesssim\cN_++1+\eta\left(\cK_\ren+\frac{|\log R|}{N}\cN_+\right)+\eta^{-1}Nb\\
		&\lesssim\eta\cK_\ren+(1+\eta^{-1})(\cN_++1),
	\end{align*}
	where we used $|x-y|^{-1}\lesssim(-\Delta_x+1)$ and \eqref{eq:apriori_2}.
	Similarly, using \eqref{eq:est_p_Linfty} and \eqref{eq:apriori_1}, we find
	\begin{align*}
		\pm\mathcal E_{\cW_{2B}^{(4),\ren}}
		&\lesssim\varepsilon\cW_{2B}^{(4)}
		+\alpha^2N^2\iint|\nabla^\perp w_R(x-y)|^2|\varphi_t(x)|^2|\varphi_t(y)|^2\\
		&\qquad\times\big((\varepsilon^{-1}+1)|p_t(x,y)|^2+|p_t(x,y)|\big)\,\dx\dy\\
		&\lesssim\varepsilon\big(\cK_\ren+\cW_{2B}^{(4),\ren}+|\log R|\big)
		+|\log R|\big((\varepsilon^{-1}+1)b^4+b^2\big).
	\end{align*}
	This is of the desired form with $\varepsilon=\eta b^2$.
	The time derivatives and pair commutators are bounded similarly.

	Let us now deal with the off-diagonal quadratic terms in
	\eqref{eq:K_+_W4ren}. Using that $\omega_N$ solves the modified scattering
	equation \eqref{eq:scat_eq_modif}, we obtain that
	\begin{align*}
		&\cW_{2B,\mathrm{Pair}}^{(2)}
		+\int\!\dx\dy\,N
		\Big((\Delta\omega_N)-\alpha^2|\nabla^\perp w_R|^2\omega_N\Big)(x-y)
		\varphi_t(x)\varphi_t(y)b_x^*b_y^*+\hc\\
		&=\alpha^2\int\!\dx\dy\,|\nabla^\perp w_R|^2(x-y)
		\varphi_t(x)\varphi_t(y)b_x^*b_y^*
		\left(\sqrt{\cN_0(\cN_0-1)}-N\right)+\hc\\
		&\quad+\int\!\dx\dy\,N
		\bigg(\alpha^2\big(|\nabla^\perp w_R|^2(1-\omega_N)\big)(x-y)
		\mathds{1}_{|x-y|>b/2}-E_b(x-y)\bigg)
		\varphi_t(x)\varphi_t(y)b_x^*b_y^*+\hc\\
		&=X_1+X_2+X_3,
	\end{align*}
	where $E_b$ is defined in \eqref{eq:def_Eb}.
	
	To bound $X_1$, we make appear $d^*_{xy}$ in place of $b^*_{x}b^*_{y}$ using \eqref{eq:def_d_xy}, we find
	\[
	\pm X_1\lesssim\eta\cW_{2B}^{(4),\ren}+(1+\eta^{-1})(\cN_++1).
	\]
	
	Here $\left|\sqrt{\cN_0(\cN_0-1)}-N\right|\le\cN_++1$.
	The scalar contraction is bounded using \eqref{eq:projected-k-pointwise},
	\[
	\alpha^2\iint|\nabla^\perp w_R(x-y)|^2
	|\varphi_t(x)\varphi_t(y)k_t(x,y)|\,\dx\dy\le C_{\varphi_t}.
	\]
	
	The term $X_2$ is also bounded by making appear $d^*_{xy}$ and using the Cauchy--Schwarz inequality
	\[
	\pm X_2\lesssim\eta\cW_{2B}^{(4),\ren}+(\eta^{-1}+1)|\log b|,
	\]
	
	where we use \eqref{eq:projected-k-pointwise} and integrate $|\nabla^\perp w_R|^2$ outside $B_{b/2}$.
	
	Finally, we deal with $X_3$. We insert $c^*_x$ in place of $b^*_x$ and find
	
	\[
	\pm X_3\le\eta\cK_\ren+C_\eta(\cN_++1)
	+C\eta^{-1}\|(1-\Delta)^{-1/2}e\|_{\HS}^2,
	\]
	where $e(x,y)=NE_b(x-y)\varphi_t(x)\varphi_t(y)$.
	Here $\|e_t\|_{\op}\le C_{\varphi_t}$ since $N\|E_b\|_1\le C$.
	The other terms from normal ordering are bounded by $C_{\varphi_t}(\cN_++1)$ using
	$\|k_t\|_{\op}\le C_{\varphi_t}b^2$ and \eqref{eq:projected-k-pointwise}.
	The kernel of $(1-\Delta)^{-1}$ is bounded in absolute value by
	$C(1+|\log|z||)$ for $|z|\le4$.
	Since $N|E_b(z)|\le Cb^{-2}\mathds{1}_{b/2\le|z|\le2b}$, we obtain
	\begin{align*}
		\|(1-\Delta)^{-1/2}e_t\|_{\HS}^2
		&\le C_{\varphi_t}b^{-4}\iint_{|u|,|v|\le2b}(1+|\log|u-v||)\,\dd u\dd v\\
		&\le C_{\varphi_t} |\log b|.
	\end{align*}
	
	We just controlled $X_j$ for $1\leq j\leq3$, the quantities
	$\partial_tX_j$, $\ii[X_j,\cN_\ren]$ and $\ii[X_j,Q_{2,\ren}]$
	are controlled in a similar way.
	For the scalar pair contraction in $X_3$, we use
	$\|e_t\|_{\HS}\le C_{\varphi_t}b^{-1}$ and
	$\|k_t\|_{\HS}+\|\partial_tk_t\|_{\HS}\le C_{\varphi_t}b$.
	
	We come back to the scalar contribution in \eqref{eq:K_+_W4ren}. Since $\omega_N=\omega\chi(\cdot/b)$ and $\omega_N=\omega$ on $|x|\le b/2$, the modified scattering equation \eqref{eq:scat_eq_modif} gives
	\begin{align}
		&N^2\iint \left((\Delta\omega_N)\omega_N -\alpha^2|\nabla^\perp w_R|^2\omega_N^2\right)(x-y) |\varphi_t(x)|^2|\varphi_t(y)|^2\,\dd x\dd y \nn\\
		&\quad=-\alpha^2N^2\iint |\nabla^\perp w_R(x-y)|^2\omega_N(x-y) |\varphi_t(x)|^2|\varphi_t(y)|^2\,\dd x\dd y \nn\\
		&\qquad-N^2\iint (E_b\omega_N)(x-y) |\varphi_t(x)|^2|\varphi_t(y)|^2\,\dd x\dd y \nn\\
		&\qquad+\alpha^2N^2\iint |\nabla^\perp w_R(x-y)|^2 \mathds{1}_{\{|x-y|>b/2\}} \omega_N(x-y)(1-\omega_N(x-y)) |\varphi_t(x)|^2|\varphi_t(y)|^2\,\dd x\dd y.
		\label{eq:est_scalar_W2}
	\end{align}
	The kernels in the last two lines are supported in
	$\{b/2\le|x-y|\le2b\}$. On this annulus,
	\[
	|\omega_N|\le\frac{C}{\log(2b/\mathfrak a)} \le\frac{C}{N},
	\qquad
	\|E_b\|_1\le\frac{C}{N}.
	\]
	Consequently,
	\[
	N^2\|E_b\omega_N\|_1 +\alpha^2N^2 \left\| |\nabla^\perp w_R|^2 \mathds{1}_{\{|x|>b/2\}} \omega_N(1-\omega_N) \right\|_1
	\le C.
	\]
	Thus the last two lines of \eqref{eq:est_scalar_W2} are bounded by $C(\|\varphi_0\|_{H^1})$. Their time derivatives are bounded by $C_{\varphi_t}$ by \eqref{eq:CSS-growth}, and their commutators vanish because they are scalar operators.
	
	Moreover,
	\[
	0\le N^2-\cN_0(\cN_0-1)\le CN(\cN_++1).
	\]
	Using Lemma~\ref{lem:KR2-Linfty} and $|\log R|=\kappa N$, we obtain
	\begin{align}
		\cW_{2B}^{(0)}
		&=\alpha^2N^2\iint |\nabla^\perp w_R(x-y)|^2 |\varphi_t(x)|^2|\varphi_t(y)|^2\,\dd x\dd y +\cE \nn\\
		&=2\pi\beta^2\kappa N\int|\varphi_t|^4\,\dx+\cE.
		\label{eq:W0_2B_est}
	\end{align}
	The remainders in these two lines may differ. They satisfy
	\[
	\pm\cE,\qquad
	\pm\partial_t\cE,\qquad
	\pm\ii[\cE,\cN_{\ren}],\qquad
	\pm\ii[\cE,Q_{2,\ren}] \lesssim (\cN_++1).
	\]
	For $\mathcal E$, splitting at $|x-y|=1$ and using the translation estimate for $|\varphi_t|^2$ gives
	\[
	\left| \iint|\nabla^\perp w_R(x-y)|^2 |\varphi_t(x)|^2|\varphi_t(y)|^2\,\dd x\dd y -2\pi|\log R|\int|\varphi_t|^4\,\dx \right|
	\lesssim 1
	\]
	The same argument applies also to $\partial_t \mathcal E$. 
	
	For the commutators, the occupation factor in the first remainder changes by at most $CN$ when the excitation number changes by two. The pairing-kernel bounds therefore give the stated estimates.
	
	Combining the first equality in \eqref{eq:W0_2B_est} with \eqref{eq:est_scalar_W2}, we find
	\begin{align*}
		&\cW_{2B}^{(0)} +N^2\iint \left((\Delta\omega_N)\omega_N -\alpha^2|\nabla^\perp w_R|^2\omega_N^2\right)(x-y) |\varphi_t(x)|^2|\varphi_t(y)|^2\,\dd x\dd y \\
		&\quad=\alpha^2N^2\iint |\nabla^\perp w_R(x-y)|^2(1-\omega_N(x-y)) |\varphi_t(x)|^2|\varphi_t(y)|^2\,\dd x\dd y+\cE.
	\end{align*}
	This gives the scalar contribution in \eqref{eq:apriori_W2B_quad1}. In particular, the scattering coefficient arises from this combined expression, not from $\cW_{2B}^{(0)}$ alone.
	
	After this scattering correction, splitting the combined integral at $|x-y|=b/2$ and using \eqref{eq:scat-integral}, we obtain
	\begin{multline}\label{eq:W2B-correlated-scalar-limit}
		\Bigg| \alpha^2N^2\iint |\nabla^\perp w_R(x-y)|^2(1-\omega_N(x-y)) |\varphi_t(x)|^2|\varphi_t(y)|^2\,\dd x\dd y-2\pi\beta\tanh(\beta\kappa) N\int|\varphi_t|^4\,\dx \Bigg|\\
		\lesssim |\log b|.
	\end{multline}

	\medskip

	\medskip
	\noindent$\bullet$ \emph{Analysis of the quadratic parts: verifying \eqref{eq:apriori_W2B_quad2}.}
	Here we want to show that
	\begin{equation}\label{eq:apriori_W2B_quad2-errorbound}
		\pm\big[\partial_t+\ii[\cdot,Q_{2,\ren}]\big](\cK_\ren+\cW_{2B}^{(4),\ren})
		\le\eta(\cK_\ren+\cW_{2B}^{(4),\ren})+C_{\eta,\varphi_t}(\cN_++1)
	\end{equation}
	for every $\eta>0$.
	
	Differentiating $k_t-Q_t^{\otimes2}k_t=0$ with respect to $t$, we find
	\[
	\big((1-Q_t^{\otimes2})\partial_t k_t\big)(x,y)
	=-\varphi_t(x)\int\!\dz\,\overline{\partial_t\varphi_t(z)}k_t(z,y)
	-\varphi_t(y)\int\!\dz\,\overline{\partial_t\varphi_t(z)}k_t(x,z).
	\]
	From the definition of $c_x$ in (\ref{eq:def_cx}), we have as forms on the excitation space
	\begin{align*}
		\partial_t c_x=-\varphi_t(x) \int\!\dz\,\overline{\partial_t\varphi_t(z)}c_z
		+b^\dagger\big((Q_t^{\otimes2}\partial_t k_t)(x,\cdot)\big).
	\end{align*}
	Moreover,
	\begin{align*}
		\ii[c_x,Q_{2,\ren}]=-b^\dagger\big((Q_t^{\otimes2}\partial_t k_t)(x,\cdot)\big)
		-\iint\!\dy\dz\,k_t(x,y)\overline{(Q_t^{\otimes2}\partial_t k_t)(y,z)}b_z.
	\end{align*}
	Therefore, we obtain for all $\eta>0$
	\begin{align*}
		&\pm\big(\partial_t+\ii[\cdot,Q_{2,\ren}]\big)\cK_\ren\\
		&=\mp\int\!\dx\,(\nabla_x c^\dagger_x) \cdot\bigg((\nabla\varphi_t)(x) \int\!\dz\,\overline{\partial_t\varphi_t(z)}c_z
		+\iint\!\dy\dz\,(\nabla_1 k_t)(x,y)\overline{(Q_t^{\otimes2}\partial_t k_t)(y,z)}b_z\bigg)+\hc\\
		&\lesssim\eta\cK_\ren+\eta^{-1}\big(\|\nabla\varphi_t\|_2\|\partial_t\varphi_t\|_2(1+\|k_t\|_{\op})
		+\|\partial_t k_t\|_{L^2}\|\nabla_1 k_t\|_{L^2}\big)^{2}(\cN_++1),
	\end{align*}
	which is an admissible error term since $\|\partial_t\varphi_t\|_2\le C_{\varphi_t}$, $\|\partial_t k_t\|_{L^2}\lesssim b$ and $\|\nabla_1 k_t\|_{L^2}\lesssim N^{1/2}$ by \eqref{eq:CSS-growth} and Lemma~\ref{lem:pair-kernel-time-regularity}, with $b\le N^{-1}$.
	
	We now move to estimating $\big[\partial_t+\ii[\cdot,Q_{2,\ren}]\big]\cW_{2B}^{(4),\ren}$. Using \eqref{eq:CCR_b} and \eqref{eq:pt_bx}, we obtain
	\begin{align}\label{eq:d_xy_pt}
		\partial_t d_{xy}=-(\varphi_t(x)b_y+\varphi_t(y)b_x)b(\partial_t\varphi_t)+\partial_t k_t(x,y)
	\end{align}
	and
	\begin{align}\label{eq:d_xy:comm}
		\ii[d_{xy},Q_{2,\ren}]
		=-(Q_t^{\otimes2}\partial_t k_t)(x,y)
		-b^\dagger\big((Q_t^{\otimes2}\partial_t k_t)(x,\cdot)\big)b_y
		-b^\dagger\big((Q_t^{\otimes2}\partial_t k_t)(y,\cdot)\big)b_x .
	\end{align}
	Therefore, we obtain for all $\eta>0$
	\begin{align*}
		&\pm\big[\partial_t+\ii[\cdot,Q_{2,\ren}]\big]\cW_{2B}^{(4),\ren}\\
		&=\mp2\alpha^2\int\!\dx\dy\,|\nabla^\perp w_R(x-y)|^2d^\dagger_{xy}
		\bigg(\varphi_t(x) \int\!\dz\,\overline{\partial_t\varphi_t(z)}d_{zy}+b^\dagger\big((Q_{t}^{\otimes2}\partial_t k_t)(x,\cdot)\big)b_y\bigg)+\hc\\
		&\lesssim\eta\cW_{2B}^{(4),\ren}+\eta^{-1}\alpha^2
		\big(\||\nabla^\perp w_R|^2\ast|\varphi_t|^2\|_{L^\infty}
		+\||\nabla^\perp w_R|^2\ast h_t\|_{L^\infty}\big)(\cN_++1)^2,
	\end{align*}
	where we have denoted $h_t(x)=\|(Q_t^{\otimes2}\partial_t k_t)(x,\cdot)\|_{L^2(\bR^2)}^2$. In the last estimate we used
	\[
	\int\!\dz\,\overline{\partial_t\varphi_t(z)}d_{zy}
	=b(\partial_t\varphi_t)b_y+\int\!\dz\,\overline{\partial_t\varphi_t(z)}k_t(z,y),
	\]
	where the last term has $L^2_y$ norm bounded by $\|k_t\|_{\op}\|\partial_t\varphi_t\|_2$.
	Using that $\|h_t\|_{L^\infty}+\|h_t\|_{L^1}\lesssim b$ from Lemma~\ref{lem:pair-kernel-time-regularity}, we obtain that $\||\nabla^\perp w_R|^2\ast h_t\|_{L^\infty}\lesssim C|\log R|b\lesssim1$, and that the second term on the right-hand side above is bounded by $\alpha^2|\log R|(1+b)(\cN_++1)^2\lesssim(\cN_++1)$, which proves the claim.

	\medskip
	
	\medskip
	\noindent$\bullet$ \emph{Analysis of the quadratic parts: verifying \eqref{eq:comm_KW_Nren}.} 
	We now estimate $\ii[\cK_\ren+\cW_{2B}^{(4),\ren},\cN_\ren]$. Let us start by computing the commutator of $\cN_\ren$ with the renormalized variables. A direct computation gives
	\begin{align}
		[c_x,\cN_\ren] &= c_x-2 \int\!\dz\,(k_t\overline{k_t})(x,z)b_z ,\\
		[d_{x,y},\cN_\ren] &= 2d_{xy}+2b^\dagger(k_{t}(x,\cdot))b_y+2b^\dagger(k_{t}(y,\cdot))b_x,
	\end{align}
	where we denoted $(k_t\overline{k_t})(x,y)=\int\!\dz\,k_t(x,z)\overline{k_t}(z,y)$, the kernel of the operator product. From this we obtain
	\begin{align*}
		\pm\ii[\cK_\ren,\cN_\ren] &=\pm\ii\int\!\dx\,\nabla c^\dagger_x \cdot
		\bigg(\nabla c_x-2 \int\!\dz\,(\nabla_1 k_t\overline{k_t})(x,z)b_z \bigg)+\hc\\
		&\lesssim\eta\cK_\ren+\eta^{-1}\|\nabla k_t\overline{k_t}\|_{\HS}^2(\cN_++1),
	\end{align*}
	which is an admissible error term, since from the bounds from Lemma~\ref{lem:pair-kernel-time-regularity}, we find $\|\nabla k_t\overline{k_t}\|_{\HS}^2\le C\|\nabla k_t\|_{\op}^2\|k_t\|_{\HS}^2\le Cb^4$. Note that we used that $\ii A + \hc = \Re(\ii A) = 0$ for self-adjoint operators $A$. Similarly, we have for all $\eta>0$
	\begin{align*}
		\pm\ii[\cW_{2B}^{(4),\ren},\cN_\ren]
		&=\pm2\ii\alpha^2\int\!\dx\dy\,|\nabla^\perp w_R(x-y)|^2d^\dagger_{xy}
		\big(d_{xy}+2b^\dagger(k_{t}(x,\cdot))b_y\big)+\hc\\
		&\lesssim\eta\cW_{2B}^{(4),\ren}+\eta^{-1}\alpha^2\int\!\dy\,
		\big(|\nabla^\perp w_R|^2\ast j_t\big)(y)b_y^\dagger b_y(\cN_++1)\\
		&\lesssim\eta\cW_{2B}^{(4),\ren}+\eta^{-1}\alpha^2|\log R|b(\cN_++1)^2\\
		&\lesssim\eta\cW_{2B}^{(4),\ren}+\eta^{-1}(\cN_++1),
	\end{align*}
	where we have denoted $j_t(x)=\|k_t(x,\cdot)\|_{L^2}^2$ and used that $\|j_t\|_{L^\infty}+\|j_t\|_{L^1}\lesssim b$ from Lemma~\ref{lem:pair-kernel-bounds}, so that $\||\nabla^\perp w_R|^2\ast j_t\|_{L^\infty}\lesssim|\log R|b\lesssim1$. We also used that $|\alpha|\cN_+\le|\beta|$ on $\cF^{\leq N}_+$.

	\medskip
	\noindent$\bullet$ \emph{Analysis of the linear and cubic parts.}
	We now verify that
	\begin{align*}
		\cW_{2B}^{(1)}+\cW_{2B}^{(3)}
		&=2\alpha^2N\int\!\dy\,
		\Big((|\nabla^\perp w_R|^2(1-\omega_N))*|\varphi_t|^2\Big)(y)
		\varphi_t(y)b_y^*\sqrt{\cN_0}+\hc+\cE,
	\end{align*}
	where $\cE$ satisfies \eqref{eq:error:2bb}.
	Indeed, substituting $b_xb_y$ with $d_{xy}-k_t(x,y)$
	using \eqref{eq:def_d_xy}, we obtain
	\begin{align*}
		\cW_{2B}^{(3)}
		&=2\alpha^2\sqrt{\cN_0}\iint\!\dx\dy\,|\nabla^\perp w_R(x-y)|^2
		\overline{\varphi_t(x)}b_y^*d_{xy}+\hc\\
		&\quad-2\alpha^2\sqrt{\cN_0}\iint\!\dx\dy\,|\nabla^\perp w_R(x-y)|^2
		\overline{\varphi_t(x)}b_y^*k_t(x,y)+\hc
		=:X_1+X_2.
	\end{align*}
	Using the Cauchy--Schwarz inequality, we find that for all $\eta>0$
	\begin{align*}
		\pm X_1
		&\lesssim\eta\cW_{2B}^{(4),\ren}
		+\eta^{-1}\alpha^2\cN_0
		\iint\!\dx\dy\,|\nabla^\perp w_R(x-y)|^2
		|\varphi_t(x)|^2b_y^*b_y\\
		&\lesssim\eta\cW_{2B}^{(4),\ren}
		+\eta^{-1}\alpha^2N|\log R|\cN_+.
	\end{align*}
	We used that
	$\||\nabla^\perp w_R|^2*|\varphi_t|^2\|_\infty
	\lesssim|\log R|\lesssim N$.
	Let us now look at $X_2$.
	
	Using \eqref{eq:pointwisebound-k} to keep both projections in $k_t$,
	
	we find
	\begin{align*}
		X_2
		&=-2\alpha^2\sqrt{\cN_0}N\int\!\dy\,
		\Big((|\nabla^\perp w_R|^2\omega_N)*|\varphi_t|^2\Big)(y)
		\varphi_t(y)b_y^*+\hc\\
		&\quad
		-2\alpha^2\sqrt{\cN_0}N\iint\!\dx\dy\,
		|\nabla^\perp w_R(x-y)|^2|\varphi_t(x)|^2
		\varphi_t(y)p_t(x,y)b_y^*+\hc\\
		&=:Y_1+Y_2.
	\end{align*}
	The second term is an error term.
	Using $\|p_t\|_\infty\lesssim b^2/N$, we find
	\begin{align*}
		\pm Y_2
		&\lesssim\alpha^2N^{3/2}
		\||\nabla^\perp w_R|^2*|\varphi_t|^2\|_\infty
		\|p_t\|_\infty(\cN_++1)\\
		&\lesssim b^2N^{-1/2}(\cN_++1)
		\lesssim\cN_++1.
	\end{align*}
	The first term $Y_1$ will combine with $\cW_{2B}^{(1)}$
	to give the linear term in \eqref{eq:apriori_W2B_lin1}.
	To see this, we rewrite $\cW_{2B}^{(1)}$ using $\cN_0=N-\cN_+$.
	
	We also use $\sqrt{\cN_0}b_y^*=b_y^*\sqrt{(\cN_0-1)_+}$,
	so that $\|\sqrt{(\cN_0-1)_+}-\sqrt{\cN_0}\|_{\op}\le1$.
	
	We find
	\begin{align*}
		Y_1+\cW_{2B}^{(1)}
		&=2\alpha^2N\int\!\dy\,
		\Big((|\nabla^\perp w_R|^2(1-\omega_N))*|\varphi_t|^2\Big)(y)
		\varphi_t(y)b_y^*\sqrt{\cN_0}+\hc+Z,
		\intertext{where}
		Z&=
		-2\alpha^2\int\!\dy\,
		(|\nabla^\perp w_R|^2*|\varphi_t|^2)(y)
		\varphi_t(y)b_y^*(\cN_++1)\sqrt{\cN_0}+\hc\\
		&\quad
		-2\alpha^2N\int\!\dy\,
		\Big((|\nabla^\perp w_R|^2\omega_N)*|\varphi_t|^2\Big)(y)
		\varphi_t(y)b_y^*(\sqrt{(\cN_0-1)_+}-\sqrt{\cN_0})+\hc,\\
		\pm Z
		&\lesssim\alpha^2N
		\||\nabla^\perp w_R|^2*|\varphi_t|^2\|_\infty(\cN_++1)
		\lesssim\cN_++1.
	\end{align*}
	This proves the static estimate in \eqref{eq:apriori_W2B_lin1}.

	We now estimate $\partial_t\cE+\ii[\cE,Q_{2,\ren}]$ and $\ii[\cE,\cN_\ren]$.

	The terms containing $Q_t^{\otimes2}\partial_t k_t$ cancel in $\partial_t d_{xy}+\ii[d_{xy},Q_{2,\ren}]$. Using \eqref{eq:CCR_b} and \eqref{eq:pt_bx}, we obtain
	\begin{align*}
		\partial_td_{xy}+\ii[d_{xy},Q_{2,\ren}]
		&=-\varphi_t(x)\int\!\dz\,
		\overline{\partial_t\varphi_t(z)}d_{zy}
		-\varphi_t(y)\int\!\dz\,
		\overline{\partial_t\varphi_t(z)}d_{xz}\\
		&\quad-b^*((Q_t^{\otimes2}\partial_tk_t)(x,\cdot))b_y
		-b^*((Q_t^{\otimes2}\partial_tk_t)(y,\cdot))b_x,\\
		\ii[d_{xy},\cN_\ren]
		&=2\ii d_{xy}
		+2\ii b^*(k_t(x,\cdot))b_y
		+2\ii b^*(k_t(y,\cdot))b_x.
	\end{align*}
	For the terms in $\partial_tX_1+\ii[X_1,Q_{2,\ren}]$ coming from $d_{xy}$ or the condensate factors, we apply the Cauchy--Schwarz inequality as in the estimate of $X_1$, using Lemma~\ref{lem:pair-kernel-time-regularity}. For the derivative of $b_y^*$, we use
	\[
	\partial_tb_y^*
	=-\overline{\varphi_t(y)}b^*(\partial_t\varphi_t),
	\qquad
	\||\nabla^\perp w_R|^2*|\varphi_t|^2\|_\infty
	\le C_{\varphi_t}N.
	\]
	The commutator with $Q_{2,\ren}$ gives
	\[
	\ii[b_y^*,Q_{2,\ren}]
	=-b((Q_t^{\otimes2}\partial_tk_t)(y,\cdot)).
	\]
	To estimate this contribution, we use, on the $n$-particle sector,
	\[
	\alpha^2N\iint\!\dx\dy\,
	|\nabla^\perp w_R(x-y)|^2|\varphi_t(x)|^2
	\|b^*((Q_t^{\otimes2}\partial_tk_t)(y,\cdot))\Psi_n\|^2
	\le C_{\varphi_t}b^2(n+1)\|\Psi_n\|^2.
	\]
	For the commutators acting on $\sqrt{\cN_0}$, we use $|\sqrt{(m+2)_+}-\sqrt{m_+}|\le\sqrt2$ and the bound for pair creation operators. The squared norm in the Cauchy--Schwarz estimate is bounded by
	\[
	C_{\varphi_t}\alpha^2Nb^2(n+1)^3\|\Psi_n\|^2
	\le C_{\varphi_t}Nb^2(n+1)\|\Psi_n\|^2.
	\]
	Since $Nb^2\le1$, these estimates give the required bounds for $\partial_tX_1+\ii[X_1,Q_{2,\ren}]$ and $\ii[X_1,\cN_\ren]$.
	
	For $Y_2$, we differentiate $p_t$ and the condensate factors, using $\|\partial_tp_t\|_\infty\lesssim b^2/N$. For $Z$, we differentiate the condensate factors and use \eqref{eq:pt_bx}. The convolution estimates then give
	\[
	\pm\partial_tY_2,\quad \pm\partial_tZ
	\le C_{\varphi_t}(\cN_++1).
	\]
	Their commutators with $Q_{2,\ren}$ and $\cN_\ren$ satisfy the same bound, using the occupation shifts, $\|k_t\|_{\HS}+\|Q_t^{\otimes2}\partial_tk_t\|_{\HS}\lesssim b$, and $Nb\le1$. This proves \eqref{eq:error:2bb}.\qedhere
	
\end{proof}

\subsection{Analysis of \texorpdfstring{$\mathcal{W}_{3B}$}{W3B}}

Recall that
\begin{equation*}
	\cW_{3B} = \alpha^{2}\int\!\dx\dy\dz\,a_{x}^{\dagger}a_{y}^{\dagger}a_{z}^{\dagger} W_{3,R}^{\rm sym}(x,y,z)a_{z}a_{y}a_{x},
\end{equation*}
where
\begin{align*}
	W_{3,R}^{\rm sym}(x,y,z)
	=\frac13 \bigg( \nabla^{\perp}w_{R}(x-y)\cdot\nabla^{\perp}w_{R}(x-z) &+ \nabla^{\perp}w_{R}(y-x)\cdot\nabla^{\perp}w_{R}(y-z) \nn\\
	& +\nabla^{\perp}w_{R}(z-x)\cdot\nabla^{\perp}w_{R}(z-y)\bigg),
\end{align*}
Using the rules \eqref{eq:exc_1}--\eqref{eq:exc_3} for the action of $U$ on creation and annihilation operators, we find
\begin{equation}\label{eq:W3B-excitation-exact}
	U_t\cW_{3B}U_t^*=\sum_{j=0}^6\cW_{3B}^{(j)},
\end{equation}
where
\begin{align}
	\cW_{3B}^{(0)}
	&=\alpha^2\cN_0(\cN_0-1)(\cN_0-2) \int W_{3,R}^{\rm sym}(x,y,z)|\varphi_t(x)\varphi_t(y)\varphi_t(z)|^2 \, \dx\dy\dz, \label{eq:W3B-degree-zero}\\
	\cW_{3B}^{(1)}
	&=3\alpha^2\int\! \dx\dy\dz\, W_{3,R}^{\rm sym}(x,y,z) \varphi_t(x)|\varphi_t(y)\varphi_t(z)|^2b_x^* (\cN_0-1)(\cN_0-2)\sqrt{\cN_0}+\hc, \label{eq:W3B-degree-one}\\
	\cW_{3B}^{(2)}
	&=3\alpha^2\int\! \dx\dy\dz\, W_{3,R}^{\rm sym}(x,y,z) |\varphi_t(y)\varphi_t(z)|^2b_x^*b_x\cN_0(\cN_0-1)\nn\\
	&\quad +6\alpha^2\int\! \dx\dy\dz\, W_{3,R}^{\rm sym}(x,y,z) \varphi_t(x)\overline{\varphi_t(y)}|\varphi_t(z)|^2 b_x^*b_y\cN_0(\cN_0-1)\nn\\
	&\quad+\left(3\alpha^2\int\! \dx\dy\dz\, W_{3,R}^{\rm sym}(x,y,z) \varphi_t(x)\varphi_t(y)|\varphi_t(z)|^2b_x^*b_y^* (\cN_0-2)\sqrt{\cN_0(\cN_0-1)}+\hc\right), \label{eq:W3B-degree-two-exact}\\
	\cW_{3B}^{(3)}
	&=\left(\alpha^2\int\! \dx\dy\dz\, W_{3,R}^{\rm sym}(x,y,z) \varphi_t(x)\varphi_t(y)\varphi_t(z)b_x^*b_y^*b_z^* \sqrt{\cN_0(\cN_0-1)(\cN_0-2)}+\hc\right)\nn\\
	&\quad+\left(3\alpha^2\int\! \dx\dy\dz\, W_{3,R}^{\rm sym}(x,y,z) \varphi_t(x)\varphi_t(y)\overline{\varphi_t(z)}b_x^*b_y^*b_z (\cN_0-1)\sqrt{\cN_0}+\hc\right)\nn\\
	&\quad+\left(6\alpha^2\int\! \dx\dy\dz\, W_{3,R}^{\rm sym}(x,y,z) \varphi_t(y)|\varphi_t(z)|^2b_x^*b_y^*b_x (\cN_0-1)\sqrt{\cN_0}+\hc\right), \label{eq:W3B-degree-three-hard}\\
	&=:\cW_{3B,1}^{(3)} + \cW_{3B,2}^{(3)} + \cW_{3B,3}^{(3)} \nn \\
	\cW_{3B}^{(4)}
	&=3\alpha^2\int\! \dx\dy\dz\, W_{3,R}^{\rm sym}(x,y,z) |\varphi_t(z)|^2b_x^*b_y^*b_yb_x\cN_0\nn\\
	&\quad+6\alpha^2\int\! \dx\dy\dz\, W_{3,R}^{\rm sym}(x,y,z) \varphi_t(y)\overline{\varphi_t(z)}b_x^*b_y^*b_zb_x\cN_0\nn\\
	&\quad+\left(3\alpha^2\int\! \dx\dy\dz\, W_{3,R}^{\rm sym}(x,y,z) \varphi_t(x)\varphi_t(y)b_x^*b_y^*b_z^*b_z \sqrt{\cN_0(\cN_0-1)}+\hc\right), \label{eq:W3B-degree-four-hard}\\
	\cW_{3B}^{(5)}
	&=3\alpha^2\int\! \dx\dy\dz\, W_{3,R}^{\rm sym}(x,y,z) \varphi_t(x)b_x^*b_y^*b_z^*b_zb_y\sqrt{\cN_0}+\hc, \label{eq:W3B-degree-five-hard}\\
	\cW_{3B}^{(6)}
	&=\alpha^2\int\! \dx\dy\dz\, W_{3,R}^{\rm sym}(x,y,z) b_x^*b_y^*b_z^*b_zb_yb_x. \label{eq:W3B-degree-six}
\end{align}
Let 
\begin{align}\label{eq:W3B-h}
	h_{3,t}(x) &:=3\iint W_{3,R}^{\rm sym}(x,y,z)|\varphi_t(y)\varphi_t(z)|^2\,\dd y\dd z\nn\\
	&=|\nabla^\perp w_R[|\varphi_t|^2](x)|^2-2\int\nabla^\perp w_R(x-y)\cdot\nabla^\perp w_R[|\varphi_t|^2](y)|\varphi_t(y)|^2\,\dd y.
\end{align}

Note that
\[
\langle\varphi_t,h_{3,t}\varphi_t\rangle =3\int|\nabla^\perp w_R[|\varphi_t|^2]|^2|\varphi_t|^2\,\dx.
\]

\begin{lemma}\label{lem:W3b}
	Let $R=\e^{-\kappa N}$,  $b = N^{-\gamma}$ for $\kappa >0$ and $\gamma \geq 1$, assume and $0<2R<b<1$, then we have on $\cF^{\leq N}_+$\begin{align*}
		U\cW_{3B}U^* = \beta^2 N \int|\nabla^\perp w_R[|\varphi_t|^2]|^2|\varphi_t|^2\,\dx + \beta^2 b^*(h_{3,t}\varphi_t) \sqrt{\cN_0} + \hc + \cE ,
	\end{align*}
	where, for every $\eta>0$ and all sufficiently large $N$,
	\begin{align}\label{eq:error:3bb}
		\cE &\geq -\eta\cK_\ren-C_{\eta, \varphi_t}(\cN_++1), \nn\\
		\cE &\leq (C\beta^2+\eta)\cK_\ren+C_{\eta, \varphi_t}(\cN_++1).
	\end{align}
	Here $C$ is independent of $N$. For fixed $\eta$, $C_{\eta,\varphi_t}$ is independent of $N$ and depends polynomially on $\|\varphi_t\|_{H^4}$. Moreover,
	\begin{align}\label{eq:error:3bb-time}
		\pm\partial_t\cE,\qquad \pm\ii[\cE,\cN_\ren],\qquad \pm\ii[\cE,Q_{2,\ren}]
		\leq C_{\varphi_t}(\cK_\ren+\cN_++1).
	\end{align}
\end{lemma}

Before proving Lemma~\ref{lem:W3b}, we collect some estimates on the symmetrized potential. The pointwise estimate below is given in \cite[Lemma 2.4]{LunRou-15}. The form estimates follow from Hardy's inequality in four dimensions.

\begin{lemma}\label{lem:W3B-Hardy}
	There exists $C>0$ such that for all $R>0$,
	\begin{equation}\label{eq:W3B-triple-collision-bound}
		0\le W_{3,R}^{\rm sym}(x,y,z) \le\frac{C}{|x-y|^2+|y-z|^2+|z-x|^2}.
	\end{equation}
	Consequently,
	\begin{equation}\label{eq:W3B-uniform-Hardy-form}
		\int W_{3,R}^{\rm sym}(x,y,z)|F(x,y,z)|^2 \dx\dy\dz\le C\int \big(|\nabla_xF|^2+|\nabla_yF|^2+|\nabla_zF|^2\big)\dx\dy\dz,
	\end{equation}
	and, for all $f\in L^2(\bR^2)$ and $G\in H^1(\bR^4)$, it holds
	\begin{equation}\label{eq:W3B-anisotropic-time-Hardy}
		\int W_{3,R}^{\rm sym}(x,y,z)|f(x)G(y,z)|^2\dx\dy\dz \le C\|f\|_{L^2(\bR^2)}^2 \|\nabla G\|_{L^2(\bR^4)}^2.
	\end{equation}
\end{lemma}

Using \eqref{eq:W3B-triple-collision-bound}, one easily obtains, for all $f\in H^2(\bR^2)$ and $\epsilon>0$,
\begin{align}
	\int W_{3,R}^{\rm sym}(x,y,z)|f(z)|^2\,\dz
	&\le C\big(\|f\|_{L^2(\bR^2)}^2+\|f\|_{L^\infty(\bR^2)}^2\log_+|x-y|^{-1}\big),\nn\\
	\intertext{The integral is also bounded by $C\|f\|_2^2|x-y|^{-2}$.
		Combining the two pointwise bounds gives $C\|f\|_{H^2}^2|x-y|^{-1}$.
		Using $|x-y|^{-1}\le\epsilon(-\Delta_x)+C\epsilon^{-1}$ as quadratic forms, we obtain}
	\int W_{3,R}^{\rm sym}(x,y,z)|f(z)|^2\,\dz
	&\le C\|f\|_{H^2(\bR^2)}^2
	\big(\epsilon(-\Delta_{x})+\epsilon^{-1}\big).
	\label{eq:W3B-condensate-integrals_0}
\end{align}
and
\begin{align}
	\sup_{x\in \bR^2}\iint W_{3,R}^{\rm sym}(x,y,z) |f(y)f(z)|^2\,\dd y\dd z&\le C \|f\|_{H^1(\bR^2)}^4. \label{eq:W3B-condensate-integrals}
\end{align}

In particular, the operator with kernel $\varphi_t(x)\varphi_t(y)\int W_{3,R}^{\rm sym}(x,y,z)|\varphi_t(z)|^2\,\dd z$, and its time derivative have bounded Hilbert--Schmidt norm uniformly in $R$, and also $\|h_{3,t}\|_{\op}, \|\partial_t h_{3,t}\|_{\op} \leq C_{\varphi_t}$.

\begin{proof}[Proof of Lemma~\ref{lem:W3b}]
	Recall that
	\[
	\alpha=\frac{\beta}{N},\qquad 
	R=\e^{-\kappa N},\qquad
	b=N^{-\gamma},
	\]
	
	where $\beta$ is fixed, $\kappa>0$ and $\gamma\ge1$.

	\medskip
	\noindent$\bullet$ \emph{Scalar and linear terms.}
	Noting that $\cN_0=N-\cN_+$ and expanding, we easily find that
	\begin{align}
		\cW_{3B}^{(0)} &= \alpha^2 \bigg( N(N-1)(N-2) - (3N^2-6N+2)\cN_+ + (3N-3)\cN_+^2 - \cN_+^3 \bigg) \int|\nabla^\perp w_R[|\varphi_t|^2]|^2|\varphi_t|^2\,\dx \nn \\
		&= \beta^2 N \int|\nabla^\perp w_R[|\varphi_t|^2]|^2|\varphi_t|^2\,\dx + \cE , \label{eq:W3B0}
	\end{align}
	where $\cE$ satisfies \eqref{eq:error:3bb}. Similarly, we find
	\begin{align}
		\cW_{3B}^{(1)} 
		&=\alpha^2b^*(h_{3,t}\varphi_t)\big[N^2+\cN_+^2-(2N-3)\cN_+-3N+2\big]\sqrt{\cN_0}+\hc\nn\\
		&= \beta^2  b^*(h_{3,t}\varphi_t) \sqrt{\cN_0} + \hc + \cE
		\label{eq:W3B-linear-cancellation}
	\end{align}
	where $\cE$ satisfies \eqref{eq:error:3bb}.

	\medskip
	\noindent$\bullet$ \emph{Quadratic terms.}
	By Lemma~\ref{lem:W3B-Hardy} and the estimates on $k_t$ of Lemma~\ref{lem:pair-kernel-bounds}, we easily see that $\cW_{3B}^{(2)}$ is an admissible error term, that is satisfying \eqref{eq:error:3bb}.
	Using $Nb\le1$, the same estimates give \eqref{eq:error:3bb-time} for the scalar, linear and quadratic terms.
	
	\medskip
	\noindent$\bullet$ \emph{Cubic terms.}
	Recall from \eqref{eq:W3B-degree-three-hard} that $\cW_{3B}^{(3)}= \cW_{3B,1}^{(3)} + \cW_{3B,2}^{(3)} + \cW_{3B,3}^{(3)}$.
	From the Cauchy--Schwarz inequality, we obtain
	\begin{align*}
		\pm \cW_{3B,1}^{(3)}
		&\lesssim \eta \frac{N}{\cN_++1} \cW_{3B}^{(6)} + \eta^{-1} \frac{\cN_++1}{N} \alpha^2 \cN_0^3 \int W_{3,R}^{\rm sym}(x,y,z)|\varphi_t(x)|^2 |\varphi_t(y)|^2 |\varphi_t(z)|^2 \dx\dy\dz\\
		&\lesssim \eta\frac{\cN_++1}{N}\cK_+ + (\eta+\eta^{-1})(\cN_++1)\\
		&\lesssim \eta \cK_{\ren} + \bigg(\eta \frac{|\log R|}{N} + \eta + \eta^{-1}\bigg)(\cN_++1),
	\end{align*}
	where we used the apriori estimate \eqref{eq:apriori_2} and \eqref{eq:kinetic-over-N} to obtain the last inequality. Similar estimates show that $\partial_t\cW_{3B,1}^{(3)}$ and $\ii[\cW_{3B,1}^{(3)},\cN_+]$ are admissible error term and satisfies \eqref{eq:error:3bb-time}. It remains to estimate $[\cW_{3B,1}^{(3)},B^*(k_t)+B(k_t)]$ and $[\cW_{3B,1}^{(3)},Q_{2,\ren}]$. As usual, we only control the first one, the other is bounded similarly. We have
	\begin{align*}
		&\ii[\cW_{3B,1}^{(3)},B^*(k_t)+B(k_t)]\\
		&=-6\ii\alpha^2\int\!\dx\dy\dz\,W_{3,R}^{\rm sym}(x,y,z)\varphi_t(x)\varphi_t(y)\varphi_t(z)b_x^*\overline{k_t(y,z)}\sqrt{\cN_0(\cN_0-1)(\cN_0-2)}+\hc\\
		&\quad-6\ii\alpha^2\int\!\dx\dy\dz\,W_{3,R}^{\rm sym}(x,y,z)\varphi_t(x)\varphi_t(y)\varphi_t(z)b_x^*b_y^*b(k_t(z,\cdot))\sqrt{\cN_0(\cN_0-1)(\cN_0-2)}+\hc\\
		&\quad+\ii\alpha^2\int\!\dx\dy\dz\,W_{3,R}^{\rm sym}(x,y,z)\varphi_t(x)\varphi_t(y)\varphi_t(z)b_x^*b_y^*b_z^*\\
		&\qquad\times[\sqrt{\cN_0(\cN_0-1)(\cN_0-2)},B^*(k_t)+B(k_t)]+\hc.
	\end{align*}
	The two-step differences of $\sqrt{m_+(m-1)_+(m-2)_+}$ are bounded by $C\sqrt N$ on the relevant sectors. Thus
	\[
	\alpha^2\big|[\sqrt{\cN_0(\cN_0-1)(\cN_0-2)},B^*(k_t)+B(k_t)]\big|^2
	\lesssim b^2(\cN_++1).
	\]
	Using the Hardy bounds, the kernel estimates, \eqref{eq:apriori_2} and \eqref{eq:kinetic-over-N}, we obtain
	\begin{align*}
		\pm\ii[\cW_{3B,1}^{(3)},B^*(k_t)+B(k_t)]
		&\lesssim\frac{\cN_++1}{N}\cK_++\cW_{3B}^{(6)}+\cN_++1\\
		&\lesssim\cK_\ren+\cN_++1.
	\end{align*}
	
	We now turn to $\cW_{3B,2}^{(3)}$ and $\cW_{3B,3}^{(3)}$. They can be estimated in a similar way, and we therefore focus only on $\cW_{3B,2}^{(3)}$. By the Cauchy--Schwarz inequality, we have for all $\eta>0$
	\begin{align*}
		\pm\cW_{3B,2}^{(3)}
		&\lesssim\eta\alpha^2\cN_0\int\!\dx\dy\dz\, W_{3,R}^{\rm sym}(x,y,z)|\varphi_t(z)|^2b_x^*b_y^*b_xb_y\\
		&\quad+\eta^{-1}\alpha^2\cN_0^2\int\!\dx\dy\dz\, W_{3,R}^{\rm sym}(x,y,z)|\varphi_t(x)\varphi_t(y)|^2b_z^*b_z\\
		&\lesssim \eta\frac{\cN_+}{N}\cK_++\eta^{-1}\cN_+\\
		&\lesssim\eta\cK_\ren+\bigg(\eta \frac{|\log R|}{N}+\eta^{-1}\bigg)(\cN_++1).
	\end{align*}
	Here, we used the apriori estimate \eqref{eq:apriori_2}. The terms $\partial_t \cW_{3B,2}^{(3)}$ and $[\cW_{3B,2}^{(3)},\cN_+]$ are estimated similarly. The terms $[\cW_{3B,2}^{(3)},B^*(k_t)]$ and $[\cW_{3B,2}^{(3)},Q_{2,\ren}]$ are controlled as the corresponding ones for $\cW_{3B,1}^{(3)}$.
	
	\medskip
	\noindent$\bullet$ \emph{Quartic terms.}
	Using the estimates on $W_{3,R}^{\rm sym}$ of Lemma~\ref{lem:W3B-Hardy} and the regularity of $\varphi_t$, we obtain that for all $\eta>0$
	\begin{align*}
		\pm\cW_{3B}^{(4)}
		&\lesssim\alpha^2\cN_0\int\!\dx\dy\dz\, W_{3,R}^{\rm sym}(x,y,z)|\varphi_t(z)|^2b_x^*b_y^*b_xb_y\\
		&\quad+\eta\cW_{3B}^{(6)}+\eta^{-1}\alpha^2\cN_0^2\int\!\dx\dy\dz\, W_{3,R}^{\rm sym}(x,y,z)|\varphi_t(x)\varphi_t(y)|^2b_z^*b_z\\
		&\lesssim\eta\cK_\ren+\bigg(\eta \frac{|\log R|}{N}+\eta^{-1}\bigg)(\cN_++1).
	\end{align*}
	Here we used again the estimates in Lemmas~\ref{lem:W3B-Hardy}, \ref{lem:pair-kernel-bounds} and \ref{lem:apriori}.
	
	\medskip
	\noindent$\bullet$ \emph{Quintic and sextic terms.}
	As before, by the Cauchy--Schwarz inequality, we obtain
	\begin{align*}
		\pm \cW_{3B}^{(5)} 
		&\lesssim \eta \cW_{3B}^{(6)} + \eta^{-1} \cN_0 \alpha^2\int\!\dx\dy\dz\, W_{3,R}^{\rm sym}(x,y,z) |\varphi_t(x)|^2b_y^*b_z^*b_zb_y \\
		&\lesssim \eta \bigg(\cK_{\ren} + \frac{|\log R|}{N}+ (\cN_++1)\bigg) + \eta^{-1} \bigg( \epsilon \frac{\cN_+}{N} \cK_+  + \epsilon^{-1} \cN_+\bigg) \\
		& \lesssim \eta \bigg(\cK_{\ren} + \frac{|\log R|}{N}+ (\cN_++1)\bigg) + C_{\eta} (\cN_++1).
	\end{align*}
	We take $\epsilon=\eta^2$ and rescale $\eta$ using \eqref{eq:apriori_2} and \eqref{eq:kinetic-over-N}. The resulting constant depends polynomially on $\|\varphi_t\|_{H^4}$ for fixed $\eta$.
	
	The time derivative and commutators of $\cW_{3B}^{(4)}$ and $\cW_{3B}^{(5)}$ satisfy \eqref{eq:error:3bb-time} by the same estimates.
	
	For the sextic term, positivity and Lemma~\ref{lem:W3B-Hardy} give
	\begin{align*}
		0\leq\cW_{3B}^{(6)}
		&\lesssim \alpha^2(\cN_+-1)(\cN_+-2)\cK_+\\
		&\lesssim \beta^2\frac{\cN_+-1}{N}\cK_+\\
		&\lesssim \beta^2\cK_\ren + \beta^2(\cN_++1),
	\end{align*}
	where $C$ is independent of $T_0$ and $N$. The estimates on the lower degree terms give
	\begin{align*}
		\pm(\cE-\cW_{3B}^{(6)})\lesssim \eta\cK_\ren+C_{\eta}(\cN_++1),
	\end{align*}
	which proves \eqref{eq:error:3bb}.
	
	For the commutators of the sextic term, we use the row bounds
	\begin{align*}
		\int\left(|k_t(x,y)|^2+|(Q^{\otimes2}\partial_tk_t)(x,y)|^2\right)\,\dy
		&\lesssim b^2\left(|\varphi_t(x)|^2+|\partial_t\varphi_t(x)|^2\right),\\
		\sup_z\iint W_{3,R}^{\rm sym}(x,y,z)\left(|k_t(x,y)|^2+|(Q^{\otimes2}\partial_tk_t)(x,y)|^2\right)\,\dx\dy
		&\lesssim N.
	\end{align*}
	The second estimate follows from the anisotropic Hardy inequality and the gradient bounds on the two kernels. The terms with one contraction are bounded using the first estimate. The terms with two contractions are bounded using the second estimate. By the Cauchy--Schwarz inequality, we obtain
	\begin{align*}
		\pm\ii[\cW_{3B}^{(6)},\cN_\ren],\quad\pm\ii[\cW_{3B}^{(6)},Q_{2,\ren}]
		&\lesssim\left(\frac{\cN_++1}{N}\cK_++\cN_++1\right)\\
		&\lesssim(\cK_\ren+\cN_++1).
	\end{align*}
	Finally, $\partial_tb_x=-\varphi_t(x)b(\partial_t\varphi_t)$. By \eqref{eq:W3B-anisotropic-time-Hardy} and the Cauchy--Schwarz inequality, the same bound holds for $\pm\partial_t\cW_{3B}^{(6)}$. This proves \eqref{eq:error:3bb-time}.

\end{proof}

\subsection{Proof of Proposition~\ref{prop:global_estimates}}
\label{sec:proof_prop_global}

We need to prove the main estimate \eqref{eq:main:prop} on $\cH_N$, as well as the commutator cancellation estimates \eqref{eq:prop:comm1} and \eqref{eq:prop:comm2}.
These estimates follow collecting the results of the main lemmas of this section, that is Lemmas~\ref{lem:W_nab}, \ref{lem:W_2b} and \ref{lem:W3b}.
We only need to check that the scalar terms add up to $N\cE_{\beta,\kappa}[\varphi_t]-N\braket{\ii\partial_t\varphi_t,\varphi_t}$ (up to admissible error terms) and that the linear contribution in $\cH_N$ cancel out.

Recall from \eqref{eq:def_cHN} that $\mathcal H_N=(\ii\partial_tU)U^*+UH_NU^*$ with
\begin{equation*}
	(\ii\partial_tU)U^*
	=a^*(\varphi_t)b(\ii\partial_t\varphi_t)
	-\sqrt{\cN_0}\,b(\ii\partial_t\varphi_t)
	-b^*(\ii\partial_t\varphi_t)\sqrt{\cN_0}
	-\braket{\ii\partial_t\varphi_t,\varphi_t}\cN_0.
\end{equation*}
The first term vanishes when tested on both sides on $\cF_+$.
Since $\cN_0=N-\cN_+$, we have
\[
-\braket{\ii\partial_t\varphi_t,\varphi_t}\cN_0
=-N\braket{\ii\partial_t\varphi_t,\varphi_t}
+\braket{\ii\partial_t\varphi_t,\varphi_t}\cN_+.
\]
By Cauchy--Schwarz and \eqref{eq:CSS-growth},
\[
\left|\braket{\ii\partial_t\varphi_t,\varphi_t}\right|
+\left|\partial_t\braket{\ii\partial_t\varphi_t,\varphi_t}\right|
\le\|\partial_t\varphi_t\|_2
+\|\partial_t^2\varphi_t\|_2
+\|\partial_t\varphi_t\|_2^2
\le C_{\varphi_t}.
\]
By \eqref{eq:pt_bx} and Lemmas~\ref{lem:Nren} and \ref{lem:pair-kernel-time-regularity}, when tested on both sides on $\cF_+$, we obtain
\begin{align*}
	\pm\partial_t\big(\braket{\ii\partial_t\varphi_t,\varphi_t}\cN_+\big)
	&\le C_{\varphi_t}\cN_+,\\
	\pm\ii\big[\braket{\ii\partial_t\varphi_t,\varphi_t}\cN_+,Q_{2,\ren}\big]
	&\le C_{\varphi_t}b(\cN_++1),\\
	\pm\ii\big[\braket{\ii\partial_t\varphi_t,\varphi_t}\cN_+,\cN_\ren\big]
	&\le C_{\varphi_t}b(\cN_++1).
\end{align*}

Recall that we denote $H_N=\cK+\cW_\nabla+\cW_{3B}+\cW_{2B}$, where the terms are defined in \eqref{eq:def_K}--\eqref{eq:def:W3B}.
The action of $U_N$ on these terms has been analyzed in this section.
From \eqref{eq:exc_1}--\eqref{eq:exc_3}, we obtain
\begin{align*}
	U\cK U^*
	&=\cK_+
	+\sqrt{\cN_0}\,b(-\Delta\varphi_t)
	+b^*(-\Delta\varphi_t)\sqrt{\cN_0}
	+\cN_0\|\nabla\varphi_t\|_2^2\\
	&=\cK_+
	+\sqrt{\cN_0}\,b(-\Delta\varphi_t)
	+b^*(-\Delta\varphi_t)\sqrt{\cN_0}
	+N\|\nabla\varphi_t\|_2^2-\cN_+\|\nabla\varphi_t\|_2^2.
\end{align*}
By \eqref{eq:CSS-growth},
\[
\|\nabla\varphi_t\|_2^2
+\left|\partial_t\|\nabla\varphi_t\|_2^2\right|
\le\|\nabla\varphi_t\|_2^2
+2\|\nabla\varphi_t\|_2\|\nabla\partial_t\varphi_t\|_2
\le C_{\varphi_t}.
\]
Using \eqref{eq:pt_bx} and Lemma~\ref{lem:Nren} as above, we include $-\cN_+\|\nabla\varphi_t\|_2^2$ in $\cE$ satisfying \eqref{eq:error:global}.

Collecting the estimates of Lemmas~\ref{lem:W_nab}, \ref{lem:W_2b} and \ref{lem:W3b}, we obtain that the main linear term in $UH_NU^*$ is given by
\begin{align}
	&\quad b^*(-\Delta\varphi_t)\sqrt{\cN_0}+\hc
	\nn\\
	&+2\alpha\int\!\dx\dy\,\Big(
	(-\ii\nabla\varphi_t(x))\overline{\varphi_t(x)}\varphi_t(y)
	-|\varphi_t(x)|^2(-\ii\nabla\varphi_t(y))
	\Big)\cdot\nabla^\perp w_R(x-y)b_y^*(\cN_0-1)\sqrt{\cN_0}+\hc
	\nn\\
	&+2\alpha^2N\int\!\dy\,
	\Big(\big|\nabla^\perp w_R\big|^2(1-\omega_N)*|\varphi_t|^2\Big)(y)
	\varphi_t(y)b_y^\dagger\sqrt{\cN_0}+\hc
	\nn\\
	&+\alpha^2\int\!\dy\,
	|\nabla^\perp w_R[|\varphi_t|^2](y)|^2\varphi_t(y)
	b_y^*(\cN_0-1)(\cN_0-2)\sqrt{\cN_0}+\hc
	\nn\\
	&+2\alpha^2\int\!\dx\dy\,
	\nabla^\perp w_R(x-y)\cdot\nabla^\perp w_R[|\varphi_t|^2](x)
	|\varphi_t(x)|^2\varphi_t(y)
	b_y^*(\cN_0-1)(\cN_0-2)\sqrt{\cN_0}+\hc
	\nn\\
	&=b^*(\ii\partial_t\varphi_t)\sqrt{\cN_0}+\hc+\cE,
	\label{eq:global-linear-before-CSS}
\end{align}
where we used Proposition~\ref{prop:CSS-growth} and Lemma~\ref{lem:scat}, to replace $w_R$ with $w$, and also the convolution term $N\alpha^2|\nabla^\perp w_R|^2\mathds{1}_{\{|x|\le b/2\}}(1-\omega)*|\varphi_t|^2$ with $2\pi\beta\tanh(\beta\kappa)|\varphi_t|^2$ up to contributions absorbed in the error term $\cE$ that satisfies \eqref{eq:error:global}.
The same bounds hold with $\partial_t$ applied inside each $L^2$ norm, by \eqref{eq:CSS-growth}.
We use these bounds for $\partial_t\cE$ in \eqref{eq:error:global}, and hence for \eqref{eq:prop:comm1}.
The prefactors $\cN_0$ were also approximated by $N$ when necessary.
Using
\[
N\left(R+b^2+\frac{|\log b|}{N}\right)^2\le C_\gamma,
\qquad Nb\le1,
\]
and
\[
\|k_t\|_{\mathrm{\HS}}\le C_{\varphi_t}b,
\qquad
\|Q_t^{\otimes2}\partial_tk_t\|_{\mathrm{\HS}}\le C_{\varphi_t}b,
\]
Cauchy--Schwarz and the CCR give \eqref{eq:error:global} for $\cE$ in \eqref{eq:global-linear-before-CSS}.

This means that the linear term in $\cH_N$ cancels out up to an admissible error since $\varphi_t$ solves the CSS equation \eqref{eq:CSSR}.
Similarly, collecting the estimates of Lemmas~\ref{lem:W_nab}, \ref{lem:W_2b} and \ref{lem:W3b}, one obtains
\begin{align*}
	&N\|\nabla\varphi_t\|_2^2
	+2\alpha\cN_0(\cN_0-1)
	\int(-\ii\nabla\varphi_t(x))\overline{\varphi_t(x)}
	|\varphi_t(y)|^2\cdot\nabla^\perp w_R(x-y)\,\dx\dy\\
	&+\alpha^2N^2\int
	\Big(\big(|\nabla^\perp w_R|^2(1-\omega_N)\big)*|\varphi_t|^2\Big)
	|\varphi_t|^2\,\dx\\
	&+\beta^2N\int|\nabla^\perp w_R[|\varphi_t|^2]|^2|\varphi_t|^2\,\dx\\
	&=N\cE_{\beta,\kappa}[\varphi_t]+\cE,
\end{align*}
where again $\cE$ is an admissible error term satisfying \eqref{eq:error:global}.
Here we use
\[
N\left(R+b^2+\frac{|\log b|}{N}\right) \le C_\gamma(1+\log N).
\]
Therefore, the scalar contribution of $\cH_N$ is given by $N\cE_{\beta,\kappa}[\varphi_t]-N\braket{\ii\partial_t\varphi_t,\varphi_t}$ up to an admissible error term.

The CSS energy $\cE_{\beta,\kappa}[\varphi_t]$ is conserved, but $\braket{\ii\partial_t\varphi_t,\varphi_t}$ need not be constant. We subtract $N\cE_{\beta,\kappa}[\varphi_t]-N\braket{\ii\partial_t\varphi_t,\varphi_t}$ from $\cH_N$ before differentiating, which removes the time derivative of this scalar term. Since scalar operators commute with $Q_{2,\ren}$, we obtain
\begin{align*}
	&\partial_t\big(
	\cH_N-N\cE_{\beta,\kappa}[\varphi_t]
	+N\braket{\ii\partial_t\varphi_t,\varphi_t}
	\big)+\ii[\cH_N,Q_{2,\ren}]\\
	&\quad=
	\partial_t(\cK_\ren+\cW_{2B}^{(4),\ren})
	+\ii[\cK_\ren+\cW_{2B}^{(4),\ren},Q_{2,\ren}]
	+\partial_t\cE+\ii[\cE,Q_{2,\ren}],
\end{align*}
Equation \eqref{eq:apriori_W2B_quad2} and the error bounds above give \eqref{eq:prop:comm1}.
Similarly, \eqref{eq:comm_KW_Nren} gives \eqref{eq:prop:comm2} since the scalar terms commute with $\cN_\ren$.
Since $[\cH_N,\cH_N]=0$, \eqref{eq:main-A} gives
\[
\ii[\cH_N,\cA(t)]
=\ii[\cH_N,Q_{2,\ren}]
+\mathcal C(t)\ii[\cH_N,\cN_\ren].
\]

\qed

\bigskip

\appendix
\section{Growth of the solution of Chern--Simons--Schr\"odinger equation}\label{sec:CSS-growth}

\medskip

\begin{proposition}\label{prop:CSS-H1}
	Let $\beta\in\bR$, $\kappa>0$ and $\varphi_0\in H^1(\bR^2)$ with $\|\varphi_0\|_2=1$.
	Then \eqref{eq:CSSR} has a unique global solution $\varphi\in C(\bR;H^1(\bR^2))$ with initial datum $\varphi_0$. We have
	\begin{equation}\label{eq:CSS-H1-uniform}
		\sup_{t\in\bR}\|\varphi_t\|_{H^1}\le C,
	\end{equation}
	where $C$ depends only on $\beta$, $\kappa$ and $\cE_{\beta,\kappa}[\varphi_0]$.
	In particular, $C$ can be chosen to depend only on $\beta$, $\kappa$ and $\|\varphi_0\|_{H^1}$.
\end{proposition}

\begin{proof}
	Without loss of generality, assume $\beta>0$, we use rescaling
	\[
	u(t,x)=\sqrt{4\pi\beta}\,\varphi_t(x_1,-x_2),
	\]
	to use \cite{Lim-18} directly.
	The spatial potential is $-(4\pi)^{-1}(\nabla^\perp w*|u|^2)$ and the coefficient of cubic nonlinearity is $\tanh(\beta\kappa)>0$.
	The mass and energy in \cite{Lim-18} are $2\pi\beta$ and $2\pi\beta\cE_{\beta,\kappa}[\varphi_0]$, respectively.
	Thus \cite[Theorem 1.1 and Corollary 1.2]{Lim-18} give global existence, uniqueness and \eqref{eq:CSS-H1-uniform}.
	The Sobolev and Hardy--Littlewood--Sobolev inequalities bound the initial energy in terms of $\beta$, $\kappa$ and $\|\varphi_0\|_{H^1}$.
\end{proof}

\begin{proposition}\label{prop:CSS-growth}
	Let $\beta\in\bR$, $\kappa>0$, $s\ge1$, and let $\varphi\in C(\bR;H^s(\bR^2))$ solve \eqref{eq:CSSR} with $\|\varphi_0\|_2=1$. There exist $C_s,c_s>0$, depending only on $s$, $\beta$, $\kappa$ and $\cE_{\beta,\kappa}[\varphi_0]$, such that
	\begin{equation}\label{eq:CSS-Sobolev-growth} \|\varphi_t\|_{H^s} \le C_s \e^{c_s|t|}\|\varphi_0\|_{H^s}, \qquad t\in\bR. \end{equation}
	In particular, if $\varphi_0\in H^4(\bR^2)$, then there exist $C,c>0$, depending only on $\beta$, $\kappa$ and $\|\varphi_0\|_{H^4}$, such that
	\begin{equation}\label{eq:CSS-growth} \|\varphi_t\|_{H^4}+\|\partial_t\varphi_t\|_{H^2}+\|\partial_t^2\varphi_t\|_2 \le C \e^{c|t|}, \qquad t\in\bR. \end{equation}
\end{proposition}

\begin{proof}
	By \cite[Theorem 1.1, estimate (4)]{Lim-18}, there exist $\tau>0$ and $K\ge2$, both depend only on $s$, $\beta$, $\kappa$ and $\cE_{\beta,\kappa}[\varphi_0]$, such that
	\begin{equation*} \sup_{|t-t_0|\le\tau}\|\varphi_t\|_{H^s} \le K\|\varphi_{t_0}\|_{H^s} \qquad\text{for all }t_0\in\bR. \end{equation*}
	Iteration in time gives
	\begin{equation*} \|\varphi_t\|_{H^s} \le K^{1+|t|/\tau}\|\varphi_0\|_{H^s},
	\end{equation*}
	which proves \eqref{eq:CSS-Sobolev-growth}.
	
	\medskip
	
	We now prove \eqref{eq:CSS-growth}, let $\varphi_0\in H^4(\bR^2)$, recall the notations $A = (A_1,A_2)= \beta \nabla^\perp w \ast |\varphi_t|^2$,  $A_0=-2\beta\nabla^\perp w*\mathbf \Re\big(\overline{\varphi_t}(-\ii\nabla+A)\varphi_t\big)$ which are used to define the covariant derivatives $\mathbf D_t:=\partial_t+\ii A_0$ and $\mathbf D_j:=\partial_j+\ii A_j$. The covariant formulation of the CSS equation is as follows
	\begin{equation*}
		\ii\mathbf D_t\varphi_t=-\sum_{j=1}^2\mathbf D_j\mathbf D_j\varphi_t+4\pi\beta\tanh(\beta\kappa)|\varphi_t|^2\varphi_t.
	\end{equation*}
	To estimate $A$ and $A_0$, we use $\nabla^\perp w\,\mathds{1}_{|x|\le1}\in L^{4/3}$ and $|\nabla^\perp w|\le1$ for $|x|>1$. Young's inequality bounds each convolution by the $L^4$ and $L^1$ norms of its coefficient. Sobolev product estimates give
	\begin{equation*} \|A\|_{W^{2,\infty}} \le C\|\varphi_t\|_{H^4}^2, \qquad \|A_0\|_{W^{2,\infty}} \le C\left(\|\varphi_t\|_{H^4}^2+\|\varphi_t\|_{H^4}^4\right), \end{equation*}
	where $C$ depends only on $\beta$ and $\kappa$. Then we have
	\begin{equation*} \|\partial_t\varphi_t\|_{H^2} \le C\left(1+\|\varphi_t\|_{H^4}\right)^5. \end{equation*}
	Differentiating the potentials in time and using the same estimates, we obtain
	\begin{equation*} \|\partial_tA\|_\infty+\|\partial_tA_0\|_\infty \le C\left(1+\|\varphi_t\|_{H^4}\right)^3\|\partial_t\varphi_t\|_{H^2}. \end{equation*}
	Differentiating the equation \eqref{eq:CSSR} in time gives
	\begin{equation*} \|\partial_t^2\varphi_t\|_2 \le C\left(1+\|\varphi_t\|_{H^4}\right)^4\|\partial_t\varphi_t\|_{H^2}. \end{equation*}
	Combining them with \eqref{eq:CSS-Sobolev-growth} and putting $s=4$ shows \eqref{eq:CSS-growth}.
\end{proof}

\bigskip

\section{Useful inequalities}

In this section, we provide useful lemmas to bound the interactions.

\begin{lemma}[Kato-type bound in $d=2$]
	For every $\varepsilon>0$ there exists $C_\varepsilon<\infty$ such that
	\[
	|\nabla^\perp w_R(x-y)| \leq |x-y|^{-1}\ \leq \ \varepsilon(-\Delta)+C_\varepsilon.
	\]
\end{lemma}

\begin{lemma}[{\cite[Lemma 2.5]{GirLee-24}}]
	Let $0<R<\e^{-1}$. On $L^2(\bR^2)^{\otimes 2}$ and $L^2(\bR^2)^{\otimes_s 2}$, we have the operator bound
	\[
	|\nabla^\perp w_R(x-y)|^2 \leq C |\log R|^2 (1-\Delta_x).
	\]
\end{lemma}

\begin{lemma}[{\cite[Lemma 2.7]{GirLee-24}}]
	Let $0<R<\e^{-1}$. On $L^2(\bR^2)^{\otimes_s2}$, we have the quadratic-form bounds
	\[
	(\ii\nabla_{x}\cdot\nabla^\perp w_R(x-y)+\nabla^\perp w_R(x-y)\cdot\ii\nabla_{x})^2
	\le\begin{cases}
		C|\log R|^2(1-\Delta_x)^2,\\
		C|\log R|^2(1-\Delta_x)(1-\Delta_y).
	\end{cases}
	\]
\end{lemma}
\begin{proof}
	The quadratic form on the left is $4\|\nabla^\perp w_R(x-y)\cdot\nabla_xf\|_2^2$.
	We apply the preceding multiplier bound to each component of $\nabla_xf$. Applying it in $x$ gives the first bound. Applying it in $y$ gives the second bound. We then use density.
\end{proof}

\begin{lemma}[{\cite[Lemma 2.4]{LunRou-15}}]
	For any $0<R<1$, set
	$\rho(x,y,z)^2=|x-y|^2+|y-z|^2+|z-x|^2$. For the disk-smeared regularization $\nabla^\perp w_R(u)=u^\perp/\max\{R,|u|\}^2$, one has pointwise
	\[
	0\leq W_{3,R}^{\rm sym}(x,y,z)\leq \frac{C}{\rho(x,y,z)^2}.
	\]
	Thus, as quadratic forms on $L^2(\bR^2)^{\otimes_s3}$,
	\[
	0\leq P_{\rm sym} \big(\nabla^\perp w_R(x-y)\cdot \nabla^\perp w_R(x-z)\big)P_{\rm sym}=W_{3,R}^{\rm sym}\leq C(1-\Delta_x).
	\]
	The first anchored multiplier is not asserted to be pointwise nonnegative.
	The equality is its compression to the symmetric three-particle space.
\end{lemma}

\begin{lemma}\label{lem:KRLinfty}
	Let $R\in(0,1]$. 
	Then for every $f\in L^1(\bR^2)\cap L^\infty(\bR^2)$,
	\begin{equation}\label{eq:KR-Linfty}
		\|\nabla^\perp w_R * f\|_{L^\infty(\bR^2)}
		\;\le\;
		2\pi\,\|f\|_{L^\infty(\bR^2)} \;+\; \|f\|_{L^1(\bR^2)}.
	\end{equation}
\end{lemma}

\begin{proof}
	Since $|\nabla^\perp w_R(z)|\le|z|^{-1}$, for every $x\in\bR^2$ we have
	\begin{align*}
		|(\nabla^\perp w_R*f)(x)|
		&\le\int |\nabla^\perp w_R(z)||f(x-z)|\,\dz\\
		&\le\|f\|_\infty\int_{|z|\le1}|z|^{-1}\,\dz
		+\int_{|z|>1}|f(x-z)|\,\dz\\
		&\le2\pi\|f\|_\infty+\|f\|_1.
	\end{align*}
	Taking the supremum over $x$ proves \eqref{eq:KR-Linfty}.
\end{proof}

\begin{corollary}\label{cor:KRphi}
	Let $\varphi\in H^{1+}(\bR^2)$. Then
	\[
	\|\nabla^\perp w_R * |\varphi|^2\|_{L^\infty}
	\;\le\; 2\pi\,\|\varphi\|_{L^\infty}^2 + \|\varphi\|_{L^2}^2
	\;\lesssim\; \|\varphi\|_{H^{1+}}^2 + \|\varphi\|_{L^2}^2.
	\]
\end{corollary}

\begin{lemma}[Magnetic-square convolution bound]\label{lem:KR2-Linfty}
	Let $R\in(0,1]$ and $\varphi\in L^2(\bR^2)\cap L^\infty(\bR^2)$. Then
	\begin{equation}\label{eq:KR2-Linfty}
		\sup_{x\in\bR^2} \int |\nabla^\perp w_R(x-y)|^2|\varphi(y)|^2\,\dd y
		\le C(1+|\log R|)\|\varphi\|_\infty^2 + \|\varphi\|_2^2.
	\end{equation}
	Consequently,
	\[
	\alpha^2 \sup_{x\in\bR^2} \int |\nabla^\perp w_R(x-y)|^2|\varphi(y)|^2\,\dd y
	\le C\alpha^2(1+|\log R|) \left(\|\varphi\|_\infty^2+\|\varphi\|_2^2\right).
	\]
	In particular, if $\alpha=\beta/N$ and $R=\e^{-\kappa N}$, the left-hand side is bounded by $C_{\beta,\kappa}N^{-1}$ for $\varphi$ bounded in $H^2(\bR^2)$.
\end{lemma}

\begin{proof}
	For fixed $x$, split the integral into $|x-y|\le1$ and $|x-y|>1$. Since
	\[
	|\nabla^\perp w_R(z)|^2 \le \frac{1}{\max\{|z|,R\}^2},
	\]
	we have
	\[
	\int_{|z|\le1}|\nabla^\perp w_R(z)|^2\,\dd z
	\le \pi+2\pi\log\frac1R
	\le C(1+|\log R|).
	\]
	Hence the contribution of $|x-y|\le1$ is bounded by
	\[
	C(1+|\log R|)\|\varphi\|_\infty^2.
	\]
	On $|x-y|>1$, one has $|\nabla^\perp w_R(x-y)|^2\le1$, so the remaining contribution is bounded by $\|\varphi\|_2^2$.
\end{proof}

\bigskip

\section{Proof of Lemma~\ref{lem:scat}}
\label{app:scattering}

\begin{proof}[Proof of Lemma~\ref{lem:scat}]
	We solve the radial scattering equation in the three regions separated by $R$ and $b/2$. For the disk regularization used in \eqref{eq:def_HN},
	\begin{equation}\label{eq:appendix-magnetic-square}
		|\nabla^\perp w_R(x)|^2=\frac{|x|^2}{\max\{|x|,R\}^4}=\begin{cases}|x|^2/R^4,& |x|\le R,\\ |x|^{-2},& |x|\ge R.\end{cases}
	\end{equation}
	Set $f=1-\omega$. Equation \eqref{eq:scattering-omega} becomes
	\begin{equation}\label{eq:appendix-f}
		f''(r)+\frac1r f'(r)=\alpha^2\frac{r^2}{\max\{r,R\}^4}\mathds{1}_{\{r\le b/2\}}f(r),\qquad f'(0)=0,\qquad f(2b)=1.
	\end{equation}
	The maximum principle gives $0<f\le1$. Moreover, $(rf')'\ge0$ and $rf'(r)\to0$ as $r\to 0^+$, so $f$ is nondecreasing. Both $f$ and $f'$ are continuous at $R$ and $b/2$: the coefficient in \eqref{eq:appendix-f} is bounded for each fixed $R$, and integration of the equation for $rf'$ gives continuity of the derivative across the interfaces.
	
	On $b/2\le r\le2b$, the function $f$ is harmonic. The definition of the scattering length and the normalization at $2b$ give
	\begin{equation}\label{eq:appendix-f-outside}
		f(r)=\frac{\log(r/\mathfrak a)}{\log(2b/\mathfrak a)},\qquad \frac b2\le r\le2b.
	\end{equation}
	In particular,
	\begin{equation}\label{eq:appendix-log-derivative}
		\frac{b f'(b/2)}{2f(b/2)}=\frac1{\log(b/(2\mathfrak a))}.
	\end{equation}
	This ratio determines $\mathfrak a$ without requiring the multiplicative constant of the interior solution. Notice that $f$ is normalized at $2b$, not at $b/2$.
	
	\medskip
	\noindent\emph{The solution on $0\le r\le R$.}
	Here the equation is
	\[
	f''(r)+\frac1r f'(r)-\alpha^2\frac{r^2}{R^4}f(r)=0.
	\]
	With $s=|\alpha|r^2/(2R^2)$ and $f(r)=g(s)$, the chain rule gives
	\[
	f''(r)+\frac1r f'(r)=\frac{2|\alpha|}{R^2}g'(s)+\frac{\alpha^2r^2}{R^4}g''(s).
	\]
	The equation therefore reduces to
	\[
	s^2g''(s)+sg'(s)-s^2g(s)=0,
	\]
	which is the modified Bessel equation of order zero. Its regular solution is the modified Bessel function $I_0$. The other independent solution, $K_0$, has a logarithmic singularity at the origin and is excluded by regularity of $f$. For the computations below, it is enough to recall the series and derivative identity
	\begin{equation}\label{eq:appendix-bessel-series}
		I_0(s)=\sum_{m=0}^{\infty}\frac{(s^2/4)^m}{(m!)^2},\qquad I_0'(s)=I_1(s)=\sum_{m=0}^{\infty}\frac{(s/2)^{2m+1}}{m!(m+1)!};
	\end{equation}
	see \cite[Sections~10.25, 10.29 and 10.30]{NISTmodifiedBessel}. Hence, for some $c>0$,
	\[
	f(r)=cI_0\!\left(\frac{|\alpha|r^2}{2R^2}\right),\qquad f'(r)=c\frac{|\alpha|r}{R^2}I_1\!\left(\frac{|\alpha|r^2}{2R^2}\right).
	\]
	At the interface this gives
	\begin{equation}\label{eq:appendix-bessel-log-derivative}
		\frac{Rf'(R)}{f(R)}=|\alpha|\frac{I_1(|\alpha|/2)}{I_0(|\alpha|/2)}.
	\end{equation}
	
	\medskip
	\noindent\emph{Matching on $R\le r\le b/2$.}
	On this annulus, \eqref{eq:appendix-f} reads
	\[
	f''(r)+\frac1r f'(r)-\frac{\alpha^2}{r^2}f(r)=0.
	\]
	Substitution of $r^q$ gives $q^2=\alpha^2$, so its general solution is
	\[
	f(r)=Ar^{|\alpha|}+Br^{-|\alpha|}.
	\]
	Continuity of $f$ and $f'$ at $R$, together with \eqref{eq:appendix-bessel-log-derivative}, yields
	\[
	AR^{|\alpha|}+BR^{-|\alpha|}=f(R),\qquad AR^{|\alpha|}-BR^{-|\alpha|}=f(R)\frac{I_1(|\alpha|/2)}{I_0(|\alpha|/2)}.
	\]
	Adding and subtracting these equations gives
	\[
	\frac{BR^{-|\alpha|}}{AR^{|\alpha|}}=\frac{I_0(|\alpha|/2)-I_1(|\alpha|/2)}{I_0(|\alpha|/2)+I_1(|\alpha|/2)}.
	\]
	Consequently,
	\begin{equation}\label{eq:appendix-log-derivative-bhalf}
		\frac{b f'(b/2)}{2f(b/2)}=|\alpha|\frac{1-\eta_R}{1+\eta_R},
	\end{equation}
	where
	\begin{equation}\label{eq:appendix-etaR}
		\eta_R=\frac{I_0(|\alpha|/2)-I_1(|\alpha|/2)}{I_0(|\alpha|/2)+I_1(|\alpha|/2)}\left(\frac{2R}{b}\right)^{2|\alpha|}.
	\end{equation}
	Comparing \eqref{eq:appendix-log-derivative-bhalf} with \eqref{eq:appendix-log-derivative}, we obtain the following identity
	\begin{equation}\label{eq:appendix-scattering-length-exact}
		\log\frac{2b}{\mathfrak a}=\log4+\frac1{|\alpha|}\frac{1+\eta_R}{1-\eta_R}.
	\end{equation}
	The term $\log4$ comes from passing from the matching radius $b/2$ to the normalization radius $2b$.
	
	\medskip
	\noindent\emph{The asymptotic formula and scattering integral.}
	The series in \eqref{eq:appendix-bessel-series} give $I_0(s)=1+s^2/4+O(s^4)$ and $I_1(s)=s/2+O(s^3)$. With $|\alpha|=\beta/N$, it follows that
	\[
	\frac{I_0(|\alpha|/2)-I_1(|\alpha|/2)}{I_0(|\alpha|/2)+I_1(|\alpha|/2)}=1-\frac{\beta}{2N}+O(N^{-2}).
	\]
	Moreover, since $R=\e^{-\kappa N}$ and $|\log b|=o(N)$,
	\[
	\left(\frac{2R}{b}\right)^{2|\alpha|}=\exp\!\left(-2\beta\kappa+\frac{2\beta}{N}\log\frac2b\right)=\e^{-2\beta\kappa}\left(1+O\!\left(\frac{|\log b|}{N}\right)\right).
	\]
	Thus
	\begin{equation}\label{eq:appendix-eta-asymptotic}
		\eta_R=\e^{-2\beta\kappa}+o(1).
	\end{equation}
	Because $\beta\kappa>0$, the denominator $1-\eta_R$ is bounded away from zero for all sufficiently large $N$, with a bound depending only on $\beta$ and $\kappa$. Inserting \eqref{eq:appendix-eta-asymptotic} into \eqref{eq:appendix-scattering-length-exact} and using $(1+\e^{-2x})/(1-\e^{-2x})=\coth x$, we obtain
	\begin{equation}\label{eq:scat-log-asymptotics}
		\log\frac{2b}{\mathfrak a}=\frac N\beta\coth(\beta\kappa)+O(|\log b|).
	\end{equation}
	This proves the first assertion of the lemma.
	
	Integrating \eqref{eq:scattering-omega} over $B_{b/2}$ and using \eqref{eq:appendix-f-outside}, we find
	\[
	\alpha^2\int_{|x|\le b/2}|\nabla^\perp w_R(x)|^2(1-\omega(x))\,\dd x=-2\pi\frac b2\omega'(b/2)=\frac{2\pi}{\log(2b/\mathfrak a)}.
	\]
	In view of \eqref{eq:scat-log-asymptotics}, this gives
	\begin{equation}\label{eq:scat-integral}
		N\alpha^2\int_{|x|\le b/2}|\nabla^\perp w_R(x)|^2(1-\omega(x))\,\dd x=2\pi\beta\tanh(\beta\kappa)+O\!\left(\frac{|\log b|}{N}\right).
	\end{equation}
	In particular, the integral on the left is bounded uniformly in $N$.
	
	\medskip
	\noindent\emph{The convolution estimates.}
	For $h\in W^{1,p}(\bR^2)$ and $1\le p\le\infty$, the fundamental theorem of calculus along line segments gives
	\[
	\|h(\cdot-y)-h\|_{L^p}\le |y|\|\nabla h\|_{L^p}.
	\]
	Since $1-\omega\ge0$, Minkowski's inequality and \eqref{eq:scat-integral} imply
	\begin{equation}\label{eq:scat-convolution-first}
		\begin{aligned}
			&\left\|N\alpha^2\int_{|y|\le b/2}|\nabla^\perp w_R(y)|^2(1-\omega(y))\big(h(\cdot-y)-h\big)\,\dd y\right\|_{L^p}\\
			&\qquad\le N\alpha^2\int_{|y|\le b/2}|y|\,|\nabla^\perp w_R(y)|^2(1-\omega(y))\,\dd y\,\|\nabla h\|_{L^p}\le Cb\|\nabla h\|_{L^p}.
		\end{aligned}
	\end{equation}
	Adding the difference between the coefficient in \eqref{eq:scat-integral} and $2\pi\beta\tanh(\beta\kappa)$ proves the first convolution estimate.
	
	For the second estimate, radiality gives
	\[
	\int_{|y|\le b/2}y\,|\nabla^\perp w_R(y)|^2(1-\omega(y))\,\dd y=0.
	\]
	If $h\in W^{2,p}(\bR^2)$, Taylor's formula with integral remainder gives
	\[
	\|h(\cdot-y)-h+y\cdot\nabla h\|_{L^p}\le C|y|^2\|\nabla^2h\|_{L^p}.
	\]
	The linear term integrates to zero, and the same argument as in \eqref{eq:scat-convolution-first} yields
	\begin{equation}\label{eq:scat-convolution-second}
		\left\|N\alpha^2\int_{|y|\le b/2}|\nabla^\perp w_R(y)|^2(1-\omega(y))\big(h(\cdot-y)-h\big)\,\dd y\right\|_{L^p}\le Cb^2\|\nabla^2h\|_{L^p}.
	\end{equation}
	Combining this with \eqref{eq:scat-integral} proves the second convolution estimate. All constants above depend only on $\beta$ and $\kappa$.
\end{proof}

\section{Analysis of the pair kernel}

This section is devoted to the proof of Lemma~\ref{lem:pair-kernel-time-regularity}. We first collect some estimates for general parameters $R$ and $b$ in the following lemmas.

\subsection{Estimates for general \texorpdfstring{$R$}{R} and \texorpdfstring{$b$}{b}}

\begin{lemma}[Pairing kernel bounds]\label{lem:pair-kernel-bounds}
	Assume $\|\varphi_t\|_2=1$ and $\varphi_t\in H^2(\bR^2)$. Then there exists some $C>0$ such that for all $t\in\bR$, $b>2R>0$, and $N\geq2$,
	\begin{align}
		\|k_t\|_{\HS}+\|\widetilde k_t\|_{\HS}
		&\le C N\|\varphi_t\|_\infty\left(\frac{b}{\log(2b/\mathfrak a)}+R\right),\label{eq:k-HS-bound}\\
		\|k_t\|_{\mathrm{\op}}+\|\widetilde k_t\|_{\mathrm{\op}}
		&\le C N\|\varphi_t\|_\infty^2\left(\frac{b^2}{\log(2b/\mathfrak a)}+R^2\right),\label{eq:k-op-bound}\\
		\sup_x\int|\widetilde k_t(x,y)|^2\,\dd y
		&\le C N^2\|\varphi_t\|_\infty^4\left(\frac{b}{\log(2b/\mathfrak a)}+R\right)^2,\label{eq:ktilde-row-bound}\\
		\sup_x\int|k_t(x,y)|^2\,\dd y
		&\le C N^2\left(\|\varphi_t\|_\infty^4\left(\frac{b}{\log(2b/\mathfrak a)}+R\right)^2+\|\varphi_t\|_\infty^6\left(\frac{b^2}{\log(2b/\mathfrak a)}+R^2\right)^2\right).\label{eq:k-row-bound}
	\end{align}
	If, in addition, $\varphi_t$ is differentiable as an $L^2$-valued map, then
	\begin{equation}\label{eq:k-time-bound}
		\|\partial_tk_t\|_{\HS}+\|\partial_t\widetilde k_t\|_{\HS}
		\le C N\|\varphi_t\|_\infty\left(\frac{b}{\log(2b/\mathfrak a)}+R\right)\|\partial_t\varphi_t\|_2.
	\end{equation}
\end{lemma}

\begin{proof}
	For the unprojected kernel $\widetilde k_t=N\omega_N\varphi_t\otimes\varphi_t$, we have
	\begin{align*}
		\|\widetilde k_t\|_{\HS}
		&\le N\|\varphi_t\|_\infty\|\omega_N\|_2,\\
		\|\widetilde k_t\|_{\mathrm{\op}}
		&\le N\|\varphi_t\|_\infty^2\|\omega_N\|_1,\\
		\sup_x\int|\widetilde k_t(x,y)|^2\,\dd y
		&\le N^2\|\varphi_t\|_\infty^4\|\omega_N\|_2^2.
	\end{align*}
	The bounds \eqref{eq:k-HS-bound}, \eqref{eq:k-op-bound}, and \eqref{eq:ktilde-row-bound} therefore follow from Lemma~\ref{lem:omega-kernel-bounds}, since $k_t=Q_t^{\otimes2}\widetilde k_t$ and the projection is contractive in Hilbert--Schmidt and operator norm.
	
	For the projected row bound, the expansion in \eqref{eq:pointwisebound-k} and
	\[
	\|\omega_N*|\varphi_t|^2\|_\infty + \left|\int\omega_N(x-y)|\varphi_t(x)|^2|\varphi_t(y)|^2\,\dd x \dd y \right|
	\le C\|\varphi_t\|_\infty^2\|\omega_N\|_1
	\]
	give
	\[
	\sup_x\int|k_t(x,y)|^2\,\dd y
	\le C N^2\left(\|\varphi_t\|_\infty^4\|\omega_N\|_2^2+\|\varphi_t\|_\infty^6\|\omega_N\|_1^2\right),
	\]
	which yields \eqref{eq:k-row-bound}.

	Finally,
	\[
	\partial_t\widetilde k_t
	= N\omega_N \left( (\partial_t\varphi_t)\otimes\varphi_t+\varphi_t\otimes(\partial_t\varphi_t)\right),
	\qquad
	\|\partial_tQ_t\|_{\mathrm{\op}} \le2\|\partial_t\varphi_t\|_2,
	\]
	while
	\[
	\partial_t k_t
	=(\partial_tQ_t\otimes Q_t+Q_t\otimes\partial_tQ_t)\widetilde k_t+Q_t^{\otimes2}\partial_t\widetilde k_t.
	\]
	Using \eqref{eq:omega-Lp-bounds} proves \eqref{eq:k-time-bound}.
\end{proof}

\begin{lemma}[Gradient of pair-kernel bounds]\label{lem:pair-kernel-gradient-mixed}
	Assume $\|\varphi_t\|_2=1$ and $\varphi_t\in H^2(\bR^2)$. Then there exists some $C>0$ such that for all $t\in\bR$, $b>2R>0$, and $N\geq2$,
	\begin{align}
		\left(\sup_{x} \int |\nabla_2\widetilde k_t(x,y)|^2 \mathrm d y\right)^{1/2}
		&\le C N\|\varphi_t\|_\infty\Bigg(
		\|\varphi_t\|_\infty \left( \alpha^2+\frac{\sqrt{1+\log(b/R)}}{\log(2b/\mathfrak a)} \right)
		+\|\nabla\varphi_t\|_4 \left( \frac{b^{1/2}}{\log(2b/\mathfrak a)}+R^{1/2} \right)
		\Bigg),\label{eq:ktilde-gradient-mixed}\\
		\left(\sup_{x} \int | \nabla_2 k_t (x,y) |^2 \mathrm d y\right)^{1/2}
		&\le C N\|\varphi_t\|_\infty\Bigg(
		\|\varphi_t\|_\infty \left(
		\alpha^2+\frac{\sqrt{1+\log(b/R)}}{\log(2b/\mathfrak a)} \right)
		+\|\nabla\varphi_t\|_4 \left( \frac{b^{1/2}}{\log(2b/\mathfrak a)}+R^{1/2} \right)\nonumber\\
		&\hspace{2.5cm}
		+\|\varphi_t\|_\infty^2\frac{b}{\log(2b/\mathfrak a)}
		+\|\varphi_t\|_\infty^2\|\nabla\varphi_t\|_2 \left(\frac{b^2}{\log(2b/\mathfrak a)}+R^2 \right)
		\Bigg),\label{eq:k-gradient-mixed}\\
		\|\nabla_1\widetilde k_t\|_{\HS}=\|\nabla_2\widetilde k_t\|_{\HS}
		&\le C N\|\varphi_t\|_\infty\left(\alpha^2+\frac{\sqrt{1+\log(b/R)}}{\log(2b/\mathfrak a)}+\|\nabla\varphi_t\|_2\left(\frac{b}{\log(2b/\mathfrak a)}+R\right)\right),\label{eq:ktilde-gradient-bound}\\
		\|\nabla_1k_t\|_{\HS}=\|\nabla_2k_t\|_{\HS}
		&\le C N\|\varphi_t\|_\infty\left(\alpha^2+\frac{\sqrt{1+\log(b/R)}}{\log(2b/\mathfrak a)}+\|\nabla\varphi_t\|_2\left(\frac{b}{\log(2b/\mathfrak a)}+R\right)\right).\label{eq:k-gradient-bound}
	\end{align}
	Moreover, for $j=1,2$,
	\begin{align}
		\|\nabla_j\widetilde k_t\|_{\rm op} +\|\nabla_j k_t\|_{\rm op}
		\le C N\Bigg( \|\varphi_t\|_\infty^2\frac{b}{\log(2b/\mathfrak a)} &+\|\varphi_t\|_\infty\|\nabla\varphi_t\|_2 \left( \frac{b}{\log(2b/\mathfrak a)}+R \right)\nn\\
		&+\|\varphi_t\|_\infty^2\|\nabla\varphi_t\|_2 \left( \frac{b^2}{\log(2b/\mathfrak a)}+R^2 \right)\Bigg).
		\label{eq:k-gradient-op}
	\end{align}
\end{lemma}

\begin{proof}[Proof of Lemma~\ref{lem:pair-kernel-gradient-mixed}]
	The same polar-coordinate computation used in the proof of Lemma~\ref{lem:omega-kernel-bounds} gives
	\begin{equation}\label{eq:omega-L4-bound}
		\|\omega_N\|_{L^4}
		\le C\left( \frac{b^{1/2}}{\log(2b/\mathfrak a)}+R^{1/2} \right).
	\end{equation}
	Since
	\[
	\nabla_2\widetilde k_t(x,y)
	= -N(\nabla\omega_N)(x-y)\varphi_t(x)\varphi_t(y) + N\omega_N(x-y)\varphi_t(x)\nabla\varphi_t(y),
	\]
	we obtain, for every fixed $x$,
	\[
	\|\nabla_2\widetilde k_t(x,\cdot)\|_2
	\le N|\varphi_t(x)|\left( \|\varphi_t\|_\infty\|\nabla\omega_N\|_2 + \|\nabla\varphi_t\|_4\|\omega_N\|_4 \right).
	\]
	Taking the supremum over $x$ and using \eqref{eq:omega-gradient-bounds} and \eqref{eq:omega-L4-bound} proves \eqref{eq:ktilde-gradient-mixed}.
	
	For the projected kernel, we have
	\[
	k_t(x,y)
	= N\varphi_t(x)\varphi_t(y) \bigg( \omega_N(x-y)-(\omega_N*|\varphi_t|^2)(x)-(\omega_N*|\varphi_t|^2)(y)+\int \omega_N(x-y)|\varphi_t(x)|^2|\varphi_t(y)|^2 \mathrm d x \mathrm d y \bigg).
	\]
	Moreover,
	\begin{align*}
		\|\omega_N*|\varphi_t|^2\|_\infty+\bigg|\int \omega_N(x-y)|\varphi_t(x)|^2|\varphi_t(y)|^2 \mathrm d x \mathrm d y\bigg|
		&\le C\|\varphi_t\|_\infty^2\|\omega_N\|_1,\\
		\|\nabla(\omega_N*|\varphi_t|^2)\|_\infty
		&\le \|\varphi_t\|_\infty^2\|\nabla\omega_N\|_1.
	\end{align*}
	Differentiating in the second variable and using Hölder's inequality gives
	\begin{align*}
		\|\nabla_2k_t(x,\cdot)\|_2 \le C N|\varphi_t(x)|\Big(
		&\|\varphi_t\|_\infty\|\nabla\omega_N\|_2 +\|\nabla\varphi_t\|_4\|\omega_N\|_4\\
		&+\|\varphi_t\|_\infty^2\|\nabla\omega_N\|_1 +\|\varphi_t\|_\infty^2\|\nabla\varphi_t\|_2\|\omega_N\|_1 \Big).
	\end{align*}
	Taking the supremum over $x$ and applying Lemma~\ref{lem:omega-kernel-bounds} together with \eqref{eq:omega-L4-bound} proves \eqref{eq:k-gradient-mixed}.
	
	Differentiating the unprojected kernel gives
	\[
	\nabla_1\widetilde k_t(x,y)
	=N(\nabla\omega_N)(x-y)\varphi_t(x)\varphi_t(y)+N\omega_N(x-y)(\nabla\varphi_t)(x)\varphi_t(y).
	\]
	Hence
	\[
	\|\nabla_1\widetilde k_t\|_{\HS}
	\le N\|\varphi_t\|_\infty\left(\|\nabla\omega_N\|_2+\|\nabla\varphi_t\|_2\|\omega_N\|_2\right),
	\]
	and \eqref{eq:ktilde-gradient-bound} follows from Lemma~\ref{lem:omega-kernel-bounds}. The same argument applies to the second variable. Since $k_t=Q_t^{\otimes2}\widetilde k_t$,
	\[
	\|\nabla_jk_t\|_{\HS}
	\le\|\nabla_j\widetilde k_t\|_{\HS}+2\|\nabla\varphi_t\|_2\|\widetilde k_t\|_{\HS},
	\]
	which gives \eqref{eq:k-gradient-bound}.
	
	For the operator norm, the term in which the derivative falls on $\omega_N$ is bounded by Schur's test:
	\[
	\left\| N\varphi_t(x)(\nabla\omega_N)(x-y)\varphi_t(y) \right\|_{\rm op}
	\le N\|\varphi_t\|_\infty^2\|\nabla\omega_N\|_1.
	\]
	For the term in which the derivative falls on the condensate, Young's inequality gives
	\[
	\left\| N(\nabla\varphi_t)(x)\omega_N(x-y)\varphi_t(y) \right\|_{\rm op}
	\le N\|\nabla\varphi_t\|_2\|\varphi_t\|_\infty\|\omega_N\|_2.
	\]
	The projection terms are finite-rank operators and are bounded by
	\[
	C N\left(\|\varphi_t\|_\infty^2\|\nabla\omega_N\|_1+\|\varphi_t\|_\infty^2\|\nabla\varphi_t\|_2\|\omega_N\|_1\right).
	\]
	Using \eqref{eq:omega-Lp-bounds} and \eqref{eq:omega-gradient-bounds} proves \eqref{eq:k-gradient-op}.
\end{proof}

\subsection{Proof of Lemma~\ref{lem:pair-kernel-time-regularity}}
Recall that $R=\e^{-\kappa N}$ and $b=N^{-\gamma}$, where $\beta\in \bR$ 
$\kappa,\gamma>0$ are fixed.

The estimates for $j=0$ follow from Lemmas~\ref{lem:pair-kernel-bounds} and \ref{lem:pair-kernel-gradient-mixed}. For $j=1$, differentiating \eqref{eq:def-k-and-ktilde} gives kernels of the form $N\omega_N(x-y)f(x)g(y)$, where $f,g$ are either $\varphi_t$ or $\partial_t\varphi_t$, together with the finite-rank terms coming from the projectors. By \eqref{eq:CSS-growth}, both $\varphi_t$ and $\partial_t\varphi_t$ have $H^2(\bR^2)$ norms bounded by $C_{\varphi_t}$. Applying the estimates in the proofs of Lemmas \ref{lem:pair-kernel-bounds} and \ref{lem:pair-kernel-gradient-mixed} to these terms, we obtain \eqref{eq:time-k-HS}--\eqref{eq:time-k-gradient-row}. Expanding $Q_t^{\otimes2}$ gives finite-rank terms of the same form, so the estimates also hold for $Q_t^{\otimes2}\partial_tk_t$.

For the second time derivative, we have
\begin{equation*}
	\partial_t^2\widetilde k_t =N\omega_N\left((\partial_t^2\varphi_t)\otimes\varphi_t+2(\partial_t\varphi_t)\otimes(\partial_t\varphi_t)+\varphi_t\otimes(\partial_t^2\varphi_t)\right).
\end{equation*}
In each term, one factor is bounded in $L^\infty$ and the other in $L^2$. By \eqref{eq:CSS-growth} and $N\|\omega_N\|_2\le Cb$, we therefore obtain $\|\partial_t^2\widetilde k_t\|_{\HS}\le C_{\varphi_t}b$. Moreover,
\begin{align*}
	\|\partial_tQ_t\|_{\op}&\le2\|\partial_t\varphi_t\|_2,\\
	\|\partial_t^2Q_t\|_{\op}&\le2\|\partial_t^2\varphi_t\|_2+2\|\partial_t\varphi_t\|_2^2.
\end{align*}
Differentiating $k_t=Q_t^{\otimes2}\widetilde k_t$ twice and using these bounds together with \eqref{eq:time-k-HS} proves \eqref{eq:time-k-second-HS}.
\qed

\bigskip

\section*{Acknowledgment}
J. L. was partially supported by the Global-Learning \& Academic research institution for Master's-PhD students, and Postdocs (G-LAMP) Program of the National Research Foundation of Korea (NRF) grant funded by the Ministry of Education (No. RS-2025-25442355) and the NRF grant funded by the Korea government (MSIT) (No. RS-2026-25589357). This work was partly funded by the Deutsche Forschungsgemeinschaft (DFG, German Research Foundation) through the TRR 352 Project ID	470903074.

\section*{AI Declaration}

We used ChatGPT (GPT-6.2 Astra) to proofread the manuscript and to help
check individual steps in the proofs. Our original proof required $|\beta|<2$. During the final preparation of the manuscript, ChatGPT suggested the kinetic energy estimate in Proposition~\ref{prop:uniform-bare}, which allowed us to remove this restriction. The idea is to adapt a nearest-neighbor decomposition, as used for interaction potentials for example in \cite{LieYng-01}, to the magnetic kinetic energy.

\bibliographystyle{abbrv}
\bibliography{refs}

\end{document}